\documentclass[10pt]{article}
\usepackage[margin=1in]{geometry} 
\usepackage{amsmath,amsthm,amssymb, color}
\usepackage{enumerate} 
\usepackage[colorlinks=true, linkcolor=blue]{hyperref}
\usepackage{color}
\usepackage{multirow}
\usepackage{enumitem}
\usepackage{mathtools}
\usepackage{braket}
\usepackage{booktabs}
\usepackage{tabularx}
\usepackage{threeparttable}
\usepackage{tikz}
\usetikzlibrary{positioning}
\usepackage{caption}
\usepackage{subcaption}
\usepackage[compat=0.4]{yquant}
\usetikzlibrary{quotes}
\usepackage{graphicx} 
\RequirePackage{algorithm}
\RequirePackage{algorithmic}

\usepackage{dsfont}
\usepackage{amsfonts}
\usepackage{tablefootnote}
\usepackage{adjustbox}
\usepackage{float}
\usepackage[capitalize]{cleveref}
\usepackage{bbold}
\usepackage{tcolorbox}
\usepackage{thmtools}
\usepackage{thm-restate}
\usepackage{authblk}

\allowdisplaybreaks

\theoremstyle{plain}
\newtheorem{theorem}{Theorem}[section]
\newtheorem{proposition}[theorem]{Proposition}
\newtheorem{lemma}[theorem]{Lemma}
\newtheorem{corollary}[theorem]{Corollary}
\theoremstyle{definition}

\theoremstyle{remark}
\newtheorem{remark}[theorem]{Remark}
\theoremstyle{plain}

\DeclareMathOperator{\Tr}{Tr}

\crefname{assumption}{Assumption}{Assumptions}
\crefname{theorem}{Theorem}{Theorems}
\crefname{lemma}{Lemma}{Lemmas}
\crefname{proposition}{Proposition}{Propositions}

\title{Stochastic Optimization via Quantum Lindbladian Descent}
\author[1]{Zecheng Li}
\author[1]{Guneykan Ozgul}
\author[1]{Chunhao Wang}

\affil[1]{Department of Computer Science and Engineering, Pennsylvania State University, University Park, PA, USA}

\affil[]{\texttt{zxl5523@psu.edu}, \texttt{guneykanozgul@gmail.com}, \texttt{cwang@psu.edu}}

\date{}

\begin{document}

\maketitle
\begin{abstract}
We introduce quantum Lindbladian descent, an open-system quantum algorithm for continuous non-convex optimization with stochastic access to the objective function. The algorithm combines Hamiltonian dynamics, which can facilitate transitions between local minima, with dissipation, which drives the system toward a distribution concentrated near global minimizers. We construct a discretization that preserves the target Gibbs distribution exactly on every grid point and prove convergence of the measured distribution from any initial state.
We establish explicit conditions under which the algorithm returns an $\varepsilon$-approximate global minimizer with high probability. We also establish query complexity bounds for implementing the dissipative evolution using exact function values, mini-batches of a finite-sum objective, or noisy function evaluations.
Numerical experiments on low-dimensional non-convex landscapes demonstrate that gradually switching off the Hamiltonian can substantially improve the probability of finding a global minimizer within a fixed evolution time. We further benchmark the method against quantum Hamiltonian descent and its gradient-based and stochastic variants.
\end{abstract}

\section{Introduction}
\subsection{Motivation}
Optimization problems are ubiquitous across many scientific and engineering fields. In machine learning, training a statistical model requires minimizing a non-convex empirical loss~\cite{jain2017nonconvex,bottou2018optimization}. In operations research, non-convex objective functions appear in various tasks such as resource allocation, scheduling, and hyperparameter tuning.
In computational physics and chemistry, determining the lowest-energy configuration of a molecule or an atomic cluster is equivalent to solving global minimization of a certain energy function~\cite{wales2003energy,frenkel2002understanding}.

Given a continuously differentiable objective function $V:\Omega\to\mathbb R$ on a box $\Omega\subset\mathbb R^d$ and a tolerance $\varepsilon>0$, we consider the problem of finding an $\varepsilon$-approximate global minimizer, that is, a point in the set
\begin{align}
    A_\varepsilon:=\{x\in\Omega:V(x)-V^\star\leq\varepsilon\},
    \qquad
    V^\star:=\min_{x\in\Omega}V(x).
\end{align}

When $V$ is convex, first-order methods solve this problem with complexity polynomial in the dimension and in $1/\varepsilon$~\cite{nemirovski1983problem,nesterov2018lectures}. In the non-convex case, however, minimizing a non-convex quadratic function over a box is already NP-hard~\cite{murty1987some,vavasis1995complexity}, and a typical non-convex objective function can have exponentially many stationary points, each of which can trap local methods such as gradient descent. Provable guarantees for local methods in the non-convex setting therefore concern stationary points or local minimizers, and global guarantees are typically obtained under surrogates of convexity such as the Polyak--{\L}ojasiewicz condition~\cite{karimi2016linear} or for objective functions with special structure~\cite{ozgul2026learningratedecayexponentially}.

One way to obtain global guarantees, typically in terms of landscape-dependent parameters, is to replace optimization by sampling. The Langevin diffusion
\begin{align}
    \mathrm dX_t=-\nabla V(X_t)\,\mathrm dt+\sqrt{2/\beta}\,\mathrm dW_t,
\end{align}
driven by a standard Brownian motion $W_t$ and reflected at the boundary of $\Omega$, has as its stationary distribution the Gibbs distribution $\pi_\beta(x)=e^{-\beta V(x)}/Z_\beta$ commonly encountered in statistical mechanics~\cite{chandler1987introduction}, where $Z_\beta=\int_\Omega e^{-\beta V(x)}\,\mathrm dx$ and $\beta>0$ is the inverse temperature. Then the probability of sampling a point in $A_{\varepsilon}$, given by $\pi_\beta(A_\varepsilon)$, tends to one as $\beta\to\infty$, so a sample from $\pi_\beta$ at a sufficiently large $\beta$ is an $\varepsilon$-approximate global minimizer with high probability. On a box of side length $\ell$ on which $\|\nabla V\|\leq G_V$, it suffices to take $\beta=O\big((d/\varepsilon)\log(G_V\ell\sqrt d/\varepsilon)\big)$(See Theorem~\ref{thm:intro-convergence}). For some non-convex objective functions, sampling can be provably faster than optimization~\cite{ma2019sampling}, and non-asymptotic analyses of Langevin algorithms, including stochastic gradient Langevin dynamics~\cite{welling2011sgld}, give global optimization and hitting-time guarantees for non-convex objective functions~\cite{raginsky2017nonconvex,xu2018global,zhang2017hitting,chen2020stationary}. These guarantees depend on the spectral gap of the Langevin diffusion, which is the central obstacle proving runtimes in the non-convex setting. When $V$ has several local minimizers, every path from a local minimizer to one with a smaller value passes through points with larger objective values, and the spectral gap decays exponentially in $\beta$~\cite{bovier2005metastability}. Since the inverse temperature above grows linearly in $d$, the gap decays exponentially in $d$ whenever the barriers between local minimizers are bounded below by a constant. The diffusion equilibrates quickly within the domain of attraction of each local minimizer, but the probabilities of the different domains of attraction reach their stationary values only on the exponentially longer time scale set by the spectral gap, a phenomenon known as \emph{metastability}.

The importance of optimization and the difficulty of the non-convex case have also led to extensive research on quantum algorithms for optimization~\cite{abbas2024challenges}. For continuous optimization, this research mainly follows two lines. The first line accelerates expensive subroutines of classical algorithms. In the zeroth-order setting, where only function values are available, quantum gradient estimation computes the gradient with fewer function-value queries~\cite{jordan2005gradient,gilyen2019gradient}. In the stochastic setting, quantum mean estimation computes the expectation of noisy quantities with a quadratically better dependence on the precision than classical sampling~\cite{cornelissen2022mean}. These subroutines give speedups for convex optimization~\cite{vanapeldoorn2020convex,chakrabarti2020convex,sidford2023stochastic,kim2025fast,ozgul2026stochastic}. The second line, which this work follows, uses quantum dynamics directly. Quantum Hamiltonian Descent (QHD) and its variants~\cite{leng2023qhd,leng2025gradientqhd,chakrabarti_et_al:LIPIcs.TQC.2026.4} evolve a wave function under a time-dependent Hamiltonian that combines a kinetic-energy operator with the potential $V$, so as to exploit interference and tunneling. Quantum tunneling walks~\cite{liu2023tunneling} identify objective functions for which tunneling between local minimizers yields provably faster algorithms. The quantum tunneling behavior also inspires classical algorithms for solving non-convex optimization problems~\cite{shen2026quantumtunnelingclassicaloptimization}. Real-space adiabatic optimization~\cite{herman2025mechanisms} exploits mechanisms beyond tunneling and achieves polynomial running times for families of non-convex objective functions on which known off-the-shelf classical algorithms require exponential time.

These dynamics-based algorithms have shortcomings that stem from the closed-system nature of their evolution. First, a unitary evolution preserves the trace distance between any two states, so it cannot drive different initial states to the same output. These algorithms therefore depend on a specific initial state, such as the ground state of the initial Hamiltonian in adiabatic algorithms, on a carefully designed schedule, and on a stopping time at which the success probability is large. Quantum Hamiltonian Descent, for instance, emulates accelerated gradient methods through time-dependent coefficients in its Hamiltonian rather than through dissipation~\cite{leng2023qhd}. Second, because a unitary evolution does not contract, errors accumulate: a perturbation of the Hamiltonian of size $\delta$, caused for example by an inexact oracle, can displace the state after an evolution of duration $T$ by an amount proportional to $\delta T$, so the precision required from the oracles grows with the evolution time. Third, coherent tunneling is effective only between nearly degenerate wells. If the lowest localized states of two wells are described by the two-level Hamiltonian $-\frac{\Delta_0}{2}\sigma_x+\frac{\epsilon_0}{2}\sigma_z$, with tunnel splitting $\Delta_0$ and energy offset $\epsilon_0$, the probability that tunnels from one well to the other oscillates in time and never exceeds $\Delta_0^2/(\Delta_0^2+\epsilon_0^2)$. Consistent with this limitation, quantum tunneling walks are analyzed for objective functions whose local minimum values are approximately equal~\cite{liu2023tunneling}, and adiabatic algorithms slow down at avoided crossings between states localized in different wells, where the spectral gap is set by such tunneling amplitudes~\cite{farhi2000adiabatic}. In practice, however, the local minimum values may differ significantly.

In an open quantum system, by contrast, the density matrix evolves under a Lindblad equation~\cite{lindblad1976}, in which jump operators model an environment that removes energy and coherence from the system. Such an evolution need not preserve distances between states. When it has a unique stationary state and relaxes to it within a mixing time $t_{\mathrm{mix}}$, every initial state is driven to that state, so the output depends neither on the initial state nor, after time $t_{\mathrm{mix}}$, on the stopping time. Relaxation also limits the effect of errors: a perturbation of size $\delta$ of the generator moves the stationary state by $O(\delta\,t_{\mathrm{mix}})$, however long the evolution runs. Dissipation alone does not overcome metastability. Once the Hamiltonian of our dynamics is switched off, its measured distribution evolves as a discretization of the Langevin diffusion run at half speed (Section~\ref{sec:intro-overview}). Dissipation can, however, complement tunneling. In the spin-boson model, the environment absorbs the energy difference between wells of different depth and destroys the coherence that would bring the amplitude back, so tunneling into the deeper well becomes one directional~\cite{leggett1987dynamics}. Our dissipator is not a thermal bath for the Hamiltonian, but it drives the measured distribution toward the Gibbs distribution, which concentrates in the deepest well. We study numerically whether dissipation helps keep probability concentrated in the deeper well after the Hamiltonian transfers amplitude there.

We therefore separate the two roles. A Hamiltonian stage is meant to facilitate transitions between local minima through tunneling, while a subsequent dissipative stage provides a convergence guarantee. A key technical challenge is to preserve the intended equilibrium distribution when discretizing the dynamics. We show that a direct centered-difference discretization of the continuum jump operators can introduce a persistent bias: even on arbitrarily fine grids, the measured distribution can remain a constant distance away from the target Gibbs distribution in total variation. To overcome this problem, we construct jump operators fitted to the objective values on the grid, so that the pure state encoding the grid Gibbs distribution is an exact stationary state of the dissipative dynamics. Moreover, by pairing the fitted jump operators appropriately, we obtain a closed evolution of the measured distribution governed by a reversible Markov chain. This structure allows us to derive an explicit lower bound on its spectral gap and establish convergence from every initial state.

Motivated by this, we introduce \emph{quantum Lindbladian descent}, an optimization algorithm based on the simulation of an open quantum system, and we study four questions about it: (i) whether a discretization of the dynamics preserves the intended Gibbs distribution, and how fast its measured distribution converges; (ii) how stochastic information about the objective function, from mini-batches of a finite sum or from noisy function values, affects the success probability; (iii) how many oracle queries suffice to implement the dynamics to a prescribed accuracy; and (iv) whether a decreasing Hamiltonian improves the finite-time performance. We answer the first three questions with proofs and the last numerically, and we identify settings in which a decreasing Hamiltonian reaches $A_\varepsilon$ significantly faster than the purely dissipative evolution. Without the Hamiltonian, the measured distribution of our dynamics follows a classical reversible Markov chain, so we claim no speedup from the dissipative stage alone. Its role is to supply a convergence guarantee that holds after any Hamiltonian stage and remains valid under stochastic access to the objective function.

\subsection{Overview of quantum Lindbladian descent}
\label{sec:intro-overview}

\paragraph{Continuum dynamics.}
Let $\psi_\beta(x)=\sqrt{\pi_\beta(x)}=Z_\beta^{-1/2}e^{-\beta V(x)/2}$, and let $\rho_\beta=\lvert\psi_\beta\rangle\!\langle\psi_\beta\rvert$ be the density matrix of this pure state, so that measuring $\rho_\beta$ in the position basis returns a sample from $\pi_\beta$.

Our starting point is the dissipative dynamics studied by Leng et al.~\cite[Eqs.~(7) and~(17)]{leng2026operator} for preparing warm-start states for quantum Gibbs sampling. Their construction uses the first-order factors of the Witten Laplacian as Lindblad jump operators. We adopt these jump operators up to an overall phase and introduce a time-dependent Hamiltonian contribution to facilitate exploration of the optimization landscape. Specifically, we consider the jump operators and Hamiltonian
\begin{align}
    L_j=\frac{1}{\sqrt\beta}\partial_j+\frac{\sqrt\beta}{2}(\partial_jV)(X),
    \qquad
    H_0=\frac{1}{2m}\sum_{j=1}^dp_j^2+V(X),
    \qquad
    j=1,\ldots,d,
\end{align}
where $(\partial_jV)(X)$ and $V(X)$ multiply a wave function by $\partial_jV(x)$ and $V(x)$, $p_j=-i\partial_j$ is the momentum operator, and the mass $m>0$ sets the strength of the kinetic term. The density matrix evolves according to
\begin{align}
    \frac{\mathrm d\rho}{\mathrm dt}
    =-i\,a(t)[H_0,\rho]+\mathcal D_\beta(\rho),
    \qquad
    \mathcal D_\beta(\rho)=\sum_{j=1}^d\mathcal D_{L_j}(\rho),
    \qquad
    \mathcal D_L(\rho):=L\rho L^\dagger-\frac12\{L^\dagger L,\rho\},
\end{align}
where the schedule $a(t)\geq0$ vanishes for $t\geq\tau$, and the position is measured at a final time $T\geq\tau$. The jump operators satisfy $L_j\psi_\beta=0$: differentiating $\psi_\beta$ gives $\partial_j\psi_\beta=-\frac\beta2(\partial_jV)\psi_\beta$, which cancels the multiplication term. Consequently $\mathcal D_\beta(\rho_\beta)=0$, and once the Hamiltonian is switched off, the evolution leaves $\rho_\beta$ unchanged.

Leng et al.~\cite[SI Appendix, Lemma~24]{leng2026operator} showed that, in the absence of the Hamiltonian, the position distribution of the continuum Lindblad dynamics obeys the Fokker--Planck equation associated with overdamped Langevin diffusion. Under our normalization of the dissipator, the corresponding Langevin diffusion runs at half speed. This connection can also be understood through the Witten Laplacian
\begin{align}
    K:=\sum_{j=1}^dL_j^\dagger L_j=-\frac1\beta\Delta+\frac\beta4\|\nabla V\|^2-\frac12\Delta V,
\end{align}
where $\Delta$ is the Laplacian. Multiplication by $\sqrt{\pi_\beta}$ maps $L^2(\pi_\beta)$ unitarily onto $L^2(\Omega)$ and transforms the generator $\frac1\beta\Delta-\nabla V\cdot\nabla$ of the Langevin diffusion into $-K$~\cite{herman2025mechanisms,leng2026operator}, so the spectral gap $\lambda_1$ of $K$ equals that of the Langevin diffusion. This gap also limits the dissipative evolution. If $K\phi=\lambda_1\phi$, then $\langle\psi_\beta\rvert L_j^\dagger=0$ implies that the traceless Hermitian operator $Y=\lvert\phi\rangle\!\langle\psi_\beta\rvert+\lvert\psi_\beta\rangle\!\langle\phi\rvert$ satisfies $\mathcal D_\beta(Y)=-\frac{\lambda_1}{2}Y$. The evolution therefore has a mode that decays at rate $\lambda_1/2$, and it inherits the metastability described above.

\paragraph{Gibbs-fitted jump operators.}
We take $V$ to be $\ell$-periodic in each coordinate, that is, a function on the torus $\Omega=[0,\ell)^d$; a function on a box reduces to this case by even reflection, which doubles the side length and preserves the minimum value and the Lipschitz constant (Remark~\ref{rem:box-reflection}). To simulate the evolution, we represent positions on the midpoint grid $\Omega_h$ of $\Omega$, with $N$ points per coordinate, spacing $h=\ell/N$, and periodic indexing, and we write $e_j$ for the $j$-th unit vector. For $x\in\Omega_h$, the grid versions of the target are
\begin{align}
    \pi_{\beta,h}(x)=\frac{e^{-\beta V(x)}}{Z_{\beta,h}},
    \qquad
    Z_{\beta,h}=\sum_{y\in\Omega_h}e^{-\beta V(y)},
    \qquad
    \psi_{\beta,h}(x)=\sqrt{\pi_{\beta,h}(x)},
    \qquad
    \rho_{\beta,h}=\lvert\psi_{\beta,h}\rangle\!\langle\psi_{\beta,h}\rvert.
\end{align}
When we replace $\partial_j$ in $L_j$ by a centered difference, the resulting operators need not annihilate $\psi_{\beta,h}$. The sampling bias can persist under grid refinement. For $V(x)=\cos x+\pi\sin x$ on the periodic interval $[0,2\pi)$, every even $N\geq8$, and every $\beta\geq2$, a symmetry of the centered-difference dynamics keeps half of the measured probability on the points where $V>0$. Started from the maximally mixed state, its measured distribution therefore stays at total-variation distance at least a positive constant from $\pi_{\beta,h}$ at all times, on every such grid (Proposition~\ref{prop:centered-bias}).

We therefore fit the jump operators to the grid values of $V$. For $x\in\Omega_h$ and $j=1,\ldots,d$, let
\begin{align}
    r_{x,j}=\exp\!\Big[-\frac\beta2\big(V(x+he_j)-V(x)\big)\Big],
    \qquad
    (L_{j,\mathrm f}u)_x=\frac{2}{\sqrt\beta\,h}\,\frac{u_{x+he_j}-r_{x,j}u_x}{1+r_{x,j}},
    \qquad
    L_{j,\mathrm b}=U_j^\dagger L_{j,\mathrm f},
    \label{eq:intro-fitted-jumps}
\end{align}
where $(U_ju)_x=u_{x+he_j}$ is the cyclic shift. Since $\psi_{\beta,h}(x+he_j)=r_{x,j}\psi_{\beta,h}(x)$, the forward operator $L_{j,\mathrm f}$ and the backward operator $L_{j,\mathrm b}$ annihilate $\psi_{\beta,h}$ exactly, for every grid and every objective function. A first-order expansion of $r_{x,j}$ in $h$ shows that $L_{j,\mathrm f}$ is a consistent discretization of $L_j$. The dissipative stage evolves under
\begin{align}
    \frac{\mathrm d\rho}{\mathrm dt}=\mathcal D_h(\rho):=\frac12\sum_{j=1}^d\Big[\mathcal D_{L_{j,\mathrm f}}(\rho)+\mathcal D_{L_{j,\mathrm b}}(\rho)\Big],
    \label{eq:intro-fitted-dissipator}
\end{align}
so that $\mathcal D_h(\rho_{\beta,h})=0$. For any positive target amplitude $\varphi$ on the grid, choosing $r_{x,j}=\varphi(x+he_j)/\varphi(x)$ ensures that every fitted jump operator annihilates $\varphi$ exactly.

\paragraph{Closed population dynamics.}
Pairing each forward operator with its shifted backward copy cancels the coherences in the equation for the populations $p_x(t)=\langle x\rvert\rho(t)\lvert x\rangle$. The populations evolve under the nearest-neighbor Markov chain with transition rates
\begin{align}
    w_{x\to x+he_j}=\frac{2}{\beta h^2}\,\frac{r_{x,j}^2}{(1+r_{x,j})^2},
    \qquad
    w_{x+he_j\to x}=\frac{2}{\beta h^2}\,\frac{1}{(1+r_{x,j})^2},
\end{align}
which satisfy detailed balance with respect to $\pi_{\beta,h}$. All rates are positive, so the chain is irreducible, and $p(t)\to\pi_{\beta,h}$ from every initial state: the stationary bias vanishes on every grid. Moreover, the generator of the chain is similar to $-\frac12K_h$, where
\begin{align}
    K_h:=\sum_{j=1}^dL_{j,\mathrm f}^\dagger L_{j,\mathrm f}
\end{align}
is the grid counterpart of $K$. The populations therefore converge at rate $g_h/2$, where $g_h$ is the smallest nonzero eigenvalue of $K_h$, and $g_h/2$ is exactly the decay rate of the slowest population mode. In this sense, the measured distribution of the dissipative stage is a discretization of the Langevin diffusion run at half speed. Our analysis does not need a spectral gap of the full Lindbladian, which, in our numerics for the centered-difference discretization, can shrink under grid refinement while the sampling time does not (Section~\ref{sec:numerical-experiments-notes}); 
the gap {$g_h/2$} of the populations admits an explicit lower bound (Theorem~\ref{thm:intro-convergence}). Finally, each row of $L_{j,\mathrm f}$ has two nonzero entries of total magnitude $2/(\sqrt\beta\,h)$, so $\|L_{j,\mathrm f}\|\leq2\sqrt2/(\sqrt\beta\,h)$ independently of $\nabla V$, and $L_{j,\mathrm f}$ has a block encoding with normalization $4/(\sqrt\beta\,h)$ (Lemma~\ref{lem:fitted-block-encoding}). This normalization determines the simulation cost.

\paragraph{Role of the Hamiltonian.}
On the grid, the Hamiltonian stage uses $a(t)H_{0,h}$, where $H_{0,h}$ replaces the Laplacian in $H_0$ by its periodic finite-difference counterpart. Its kinetic term transfers amplitude coherently between local minimizers by tunneling, as in Quantum Hamiltonian Descent. A Hamiltonian with a fixed nonzero coefficient generally does not commute with $\rho_{\beta,h}$, so it moves the stationary state away from the Gibbs encoding. Numerically, it speeds up convergence but lowers the stationary success probability (Section~\ref{sec:numerical-experiments-notes}). The schedule $a(t)$ separates the two effects: the Hamiltonian is meant to accelerate transitions between wells during $[0,\tau]$, and the purely dissipative evolution on $[\tau,T]$ restores convergence. Because the populations evolve autonomously once the Hamiltonian is switched off, the final guarantee depends on the Hamiltonian stage only through the populations $p(\tau)$, and it holds after any schedule (see the discussion after Theorem~\ref{thm:intro-convergence}). A Hamiltonian with $\psi_{\beta,h}$ as an eigenvector would keep $\rho_{\beta,h}$ stationary at all times. Finding such Hamiltonians that also accelerate convergence is an open problem.

\subsection{Overview of Results}
All results concern the fitted dynamics~\eqref{eq:intro-fitted-dissipator} on the grid $\Omega_h$ of the torus $\Omega=[0,\ell)^d$, and none of them assumes a spectral gap. We write $G_V$ for the Lipschitz constant of $V$, which equals $\sup_x\|\nabla V(x)\|$ for differentiable $V$, and $\Delta_V$ for a known bound on the range of $V$ on the grid,
\begin{align}
    \Delta_V\geq\max_{x\in\Omega_h}V(x)-\min_{x\in\Omega_h}V(x);
\end{align}
$\Delta_V=G_V\ell\sqrt d$ is always admissible. The algorithm succeeds if the measured point $\widehat x$ satisfies $V(\widehat x)-V^\star\leq\varepsilon$, where $V^\star$ is the minimum of $V$ over $\Omega$. Throughout, $\widetilde O$ hides polylogarithmic factors in the displayed quantities.

\paragraph{Convergence and success probability.}
With exact access, the fitted jump operators need only function values, which the algorithm obtains from the evaluation oracle
\begin{align*}
    O_V:\lvert x\rangle\lvert0\rangle\mapsto\lvert x\rangle\lvert V(x)\rangle.
\end{align*}

\begin{theorem}[Informal; see Theorems~\ref{thm:fitted-success} and~\ref{thm:exact-queries}]
\label{thm:intro-convergence}
Let $V$ be $\ell$-periodic in each coordinate with Lipschitz constant $G_V$, and choose the grid spacing $h=\ell/N$ and the inverse temperature $\beta$ such that
\begin{align}
    h\leq\frac{\varepsilon}{2G_V\sqrt d},
    \qquad
    \beta\geq\frac2\varepsilon\big(d\log N+\log6\big).
    \label{eq:intro-grid-temperature}
\end{align}
The population gap satisfies
\begin{align}
    g_h\geq\frac{4e^{-\beta\Delta_V}}{\beta h^2}\sin^2\!\Big(\frac\pi N\Big)\geq\frac{16e^{-\beta\Delta_V}}{\beta\ell^2}.
    \label{eq:intro-gap-bound}
\end{align}
Let
\begin{align}
    T\geq\frac{2}{g_h}\Big(\frac{\beta\Delta_V}{2}+\log6\Big);
    \qquad\text{in particular, }
    T=\frac{\beta\ell^2}{8}\,e^{\beta\Delta_V}\Big(\frac{\beta\Delta_V}{2}+\log6\Big)
    \text{ is admissible.}
    \label{eq:intro-time}
\end{align}
A quantum algorithm that implements the purely dissipative evolution~\eqref{eq:intro-fitted-dissipator} for time $T$, starting from the uniform superposition over $\Omega_h$, and then measures the position returns a point $\widehat x$ with $V(\widehat x)-V^\star\leq\varepsilon$ with probability at least $2/3$. It uses
\begin{align}
    O\!\left(1+\frac{dT}{\beta h^2}\right)
    \label{eq:intro-full-queries}
\end{align}
queries to $O_V$.
\end{theorem}

The proof combines three estimates. The grid condition guarantees a grid point whose objective value is within $\varepsilon/4$ of $V^\star$, so the inverse temperature in~\eqref{eq:intro-grid-temperature} makes the Gibbs failure probability $\pi_{\beta,h}(\Omega_h\setminus A_\varepsilon)$ at most $1/6$. The spectral gap of the reversible population chain gives
\begin{align}
    \|p(T)-\pi_{\beta,h}\|_{\mathrm{TV}}
    \leq\frac12\sqrt{\chi^2\big(p(0)\,\|\,\pi_{\beta,h}\big)}\,e^{-g_hT/2},
    \qquad
    \chi^2(p\,\|\,\pi):=\sum_x\frac{(p_x-\pi_x)^2}{\pi_x},
    \label{eq:intro-chi2-contraction}
\end{align}
and $\chi^2(p(0)\,\|\,\pi_{\beta,h})\leq e^{\beta\Delta_V}$ for uniform $p(0)$, so the mixing error is at most $1/12$. The Lindblad simulation algorithms~\cite{liwang2023, wang2026queryoptimalquantumsimulationlindblad} with the normalization above keep the implementation error below $1/12$.

Theorem~\ref{thm:intro-convergence} makes no assumption on the spectral gap. Its evolution time is set by $g_h/2$, the decay rate of the slowest population mode, so this dependence is intrinsic. The worst case enters mainly through the explicit bound~\eqref{eq:intro-gap-bound}, which replaces the barrier heights that govern $g_h$ on landscapes with several wells by the full range $\Delta_V$. 
On such landscapes $g_h$, like the spectral gap of the Langevin diffusion, is exponentially small in $\beta$, and hence in $d$ for the inverse temperature in~\eqref{eq:intro-grid-temperature}. The dissipative stage therefore yields a guarantee but no speedup; shortening the time to success is the purpose of the Hamiltonian stage. Conversely, whenever a better lower bound on $g_h$ is available, Theorem~\ref{thm:intro-convergence} applies with the corresponding shorter time, and for the largest grid spacing allowed by~\eqref{eq:intro-grid-temperature} the number of queries is polynomial in $d$, $1/\varepsilon$, $G_V\ell$, and $1/g_h$. If $V$ is twice differentiable with $\|\nabla^2V\|\leq M$, the grid condition in~\eqref{eq:intro-grid-temperature} can be replaced by $h\leq\sqrt{2\varepsilon/(Md)}$ (Remark~\ref{rem:success-variants}).

The guarantee extends to the scheduled dynamics, because the populations evolve autonomously once the Hamiltonian is switched off. Every distribution $p$ on $\Omega_h$ satisfies $\chi^2(p\,\|\,\pi_{\beta,h})\leq N^de^{\beta\Delta_V}$, so by~\eqref{eq:intro-chi2-contraction} a dissipative stage that is longer by $(d\log N)/g_h$ than in Theorem~\ref{thm:intro-convergence} gives the same success guarantee after any Hamiltonian stage. In particular, errors in implementing the Hamiltonian stage do not affect the guarantee. Our query bounds concern the dissipative stage; we do not analyze the circuit cost of the Hamiltonian stage.

\paragraph{Mini-batch evaluations.}
In the finite-sum setting, the objective function is an average $V=\frac1n\sum_{i=1}^nV_i$, and the algorithm evaluates averages over mini-batches $S\subseteq[n]$ of size $B$ through the oracle
\begin{align*}
    O_{\mathrm{mb}}:\lvert S\rangle\lvert x\rangle\lvert0\rangle\mapsto\lvert S\rangle\lvert x\rangle\lvert V_S(x)\rangle,
    \qquad
    V_S(x)=\frac1B\sum_{i\in S}V_i(x).
\end{align*}
Drawing $S$ uniformly without replacement and redrawing it during the evolution replaces $\mathcal D_h$ by the averaged generator $\overline{\mathcal D}_{h,B}:=\mathbb E_S\,\mathcal D_h^{(S)}$, where $\mathcal D_h^{(S)}$ is the fitted dissipator~\eqref{eq:intro-fitted-dissipator} built from $V_S$. Its deviation from the full-batch dynamics is controlled by
\begin{align}
    q_B:=\frac{n-B}{B(n-1)}\leq\frac1B,
    \qquad
    \Gamma_V^2:=\frac1n\sum_{i=1}^n\sum_{j=1}^d\sup_{x\in\Omega}\big|\partial_jV_i(x)-\partial_jV(x)\big|^2.
\end{align}

\begin{theorem}[Informal; see Theorems~\ref{thm:minibatch-error} and~\ref{thm:minibatch-queries}]
\label{thm:intro-minibatch}
For every $T\geq0$,
\begin{align}
    \frac12\big\|e^{T\overline{\mathcal D}_{h,B}}-e^{T\mathcal D_h}\big\|_\diamond
    \leq\Big(\frac14+\frac{\sqrt6}9\Big)\beta Tq_B\Gamma_V^2.
    \label{eq:intro-minibatch-error}
\end{align}
Consequently, let $h$, $\beta$, and $T$ be as in Theorem~\ref{thm:intro-convergence}. If $B=n$ or $B\geq13\beta T\Gamma_V^2$, then a quantum algorithm that implements the averaged mini-batch evolution for time $T$ and then measures the position returns a point $\widehat x$ with $V(\widehat x)-V^\star\leq\varepsilon$ with probability at least $2/3$, using
\begin{align}
     O\!\left(1+\frac{dT}{\beta h^2}\right)
    \label{eq:intro-minibatch-queries}
\end{align}
queries to $O_{\mathrm{mb}}$. Assembling $O_{\mathrm{mb}}$ from the component functions multiplies this count by $O(B)$.
\end{theorem}

The bound~\eqref{eq:intro-minibatch-error} has the same order as the corresponding bound for the centered-difference discretization of $L_j$ (Appendix~\ref{app:centered}), so fitting the jump operators does not make the dynamics more sensitive to mini-batch noise. Since the condition on $B$ grows linearly with $T$, mini-batches reduce the cost mainly when $T$ is moderate, for example when a good lower bound on $g_h$ is available.

\paragraph{Noisy function values.}
When only noisy function values are available, the algorithm queries the stochastic evaluation oracle
\begin{align*}
    O_{\mathrm{eval}}:\lvert x\rangle\lvert\xi\rangle\lvert0\rangle\mapsto\lvert x\rangle\lvert\xi\rangle\lvert V(x;\xi)\rangle,
    \qquad
    \mathbb E_\xi[V(x;\xi)]=V(x),
\end{align*}
which returns a noisy function value for a random seed $\xi$ stored in a quantum register. The fitted coefficients depend on $V$ only through the differences $V(x+he_j)-V(x)$, which we estimate from same-seed finite differences by quantum mean estimation~\cite{cornelissen2022mean,ozgul2026stochastic}.

\begin{theorem}[Informal; see Theorem~\ref{thm:noisy-queries}]
\label{thm:intro-implementation}
Suppose that the assumptions of Theorem~\ref{thm:intro-convergence} hold, with $h$, $\beta$, and $T$ chosen as there, and that every $V(\cdot\,;\xi)$ is $\ell$-periodic with bounded gradient:
\begin{align}
    \|\nabla V(x;\xi)\|\leq G_s
    \qquad\text{for every }x\text{ and }\xi.
\end{align}
Then a quantum algorithm with access only to $O_{\mathrm{eval}}$ implements the purely dissipative evolution and returns a point $\widehat x$ with $V(\widehat x)-V^\star\leq\varepsilon$ with probability at least $2/3$, using
\begin{align}
    \widetilde O\!\left[\left(1+\frac{dT}{\beta h^2}\right)\big(1+\beta hG_s\big)\right]
    \label{eq:intro-noisy-queries}
\end{align}
queries to $O_{\mathrm{eval}}$.
\end{theorem}

The first factor in~\eqref{eq:intro-noisy-queries} is the cost of Theorem~\ref{thm:intro-convergence}, and the second is the cost of estimating each fitted coefficient from noisy evaluations. For the largest grid spacing and the smallest inverse temperature allowed by~\eqref{eq:intro-grid-temperature}, $\beta hG_s=\widetilde O(\sqrt d\,G_s/G_V)$. For comparison, the centered-difference discretization (Appendix~\ref{app:centered}) has block-encoding normalization $\Lambda_h=1/(\sqrt\beta h)+\sqrt\beta G_V/2$ and needs $\widetilde O[(1+dT\Lambda_h^2)(1+\sqrt\beta\,\sigma/\Lambda_h)]$ queries when $\sigma^2$ bounds the variance of the stochastic gradients. That noise assumption is weaker, but the normalization contains gradient-dependent terms that the fitted operators avoid, and the stationary distribution is biased.

\paragraph{Numerical experiments.}
We simulate quantum Lindbladian descent on one- and two-dimensional objective functions (Section~\ref{sec:numerical-experiments-notes}), and we first compare discretizations. The stationary distribution of the fitted dynamics agrees with $\pi_{\beta,h}$ to machine precision on every tested grid. The stationary bias of the centered-difference discretization decreases only slowly under refinement and is still of order $10^{-3}$ to $10^{-2}$ in total-variation distance at $N=64$ on the two tested landscapes, whereas that of a Fourier discretization decreases rapidly with $N$. At a fixed evolution time, the fitted dynamics has the smallest error of the three discretizations, or an error comparable to the Fourier discretization, on eleven of twelve one-dimensional test landscapes at every tested grid size; on the remaining landscape, the tilted double well with a short evolution time, none of the three has mixed. For the centered-difference discretization on a periodic double well, the spectral gap of the full Lindbladian decreases from $3.6\times10^{-3}$ to $8.2\times10^{-5}$ between $N=21$ and $N=57$. Over the same refinement, the time at which the measured distribution first comes within total-variation distance $1/12$ of the Gibbs distribution decreases from $1.03$ to $0.81$, close to its continuum value $0.77$. The decay of the measured distribution, rather than a gap of the full dynamics, thus predicts the sampling time, as in our analysis. The population gap stays bounded away from zero as $\beta\to\infty$ for single-well landscapes with a nondegenerate minimizer. It decays polynomially in $\beta$ for degenerate minimizers, for example as $\Theta(\beta^{-1/2})$ for $V(x)=x^4/4$, and exponentially in $\beta$, at a rate set by the barrier height, for landscapes with several wells. Since Theorem~\ref{thm:intro-convergence} takes $\beta$ proportional to $d/\varepsilon$ up to a logarithm, for separable objective functions these three classes give relaxation times that are independent of $d$, polynomial in $d$, and exponential in $d$, respectively.

We then study the Hamiltonian stage on the tilted double well $V(x)=5x^4-10x^2+x$ with $\beta=5$. Started from the uniform distribution, the purely dissipative evolution reaches total-variation distance $0.0454$ from $\pi_\beta$ only at time $10^9$, in agreement with its slowest decay rate $2.26\times10^{-9}$. A constant Hamiltonian with mass $m=1$ raises the slowest decay rate to $1.15$ but lowers the stationary probability of the $0.1$-neighborhood of the global minimizer from $0.872$ to $0.140$. Started from a Gaussian wave packet in the higher well, with the same final time $T=1020$ and the same integrated Hamiltonian strength $\int_0^Ta(t)\,\mathrm dt=510$, a schedule that decreases $a(t)$ continuously to zero returns a point within distance $0.1$ of the global minimizer with probability $0.740$. A schedule that holds $a(t)$ at its mean value before switching it off reaches $0.535$, a schedule that switches off a larger constant value abruptly reaches $0.449$, and the purely dissipative evolution reaches $2.96\times10^{-6}$. Shortening a linear schedule from $T=1020$ to $T=110$ lowers this probability only from $0.848$ to $0.815$. For a finite-sum version of the same objective function with $n=64$ components, the stationary trace distance between the mini-batch and full-batch dynamics scales as $q_B^{0.9988}$, consistent with the linear dependence on $q_B$ in Theorem~\ref{thm:intro-minibatch}, and for $B=1$ the stationary probability of $V(x)-V^\star\leq1$ changes only from $0.7598$ to $0.7524$. On eight benchmark objective functions, quantum Lindbladian descent has the largest success probability on the tilted double well and on the rescaled Schwefel function, and it also has the largest success probability on three further objective functions in a finer-grid comparison with Quantum Hamiltonian Descent and its gradient-based variant. The Hamiltonian-descent methods have larger success probabilities on the remaining six benchmark functions, which include the convex quadratic and absolute-value objectives. Finally, stopping each run when its success probability first reaches about $10\%$ and repeating independent runs reduces the expected value of our resource measure, which accounts for both the evolution time and the Hamiltonian strength, by factors between $45.9$ and $1{,}469$ relative to running each to its final time. Section~\ref{sec:numerical-experiments-notes} specifies the discretization used in each experiment.

\subsection{Related work}

\paragraph{Hamiltonian dynamics for continuous optimization.}
Quantum Hamiltonian Descent is derived from the path integral of the continuous-time limit of gradient descent, and its time-dependent Hamiltonian lets the wave function first spread over the domain and then concentrate on points with small objective values~\cite{leng2023qhd}. It has been implemented on analog quantum hardware and tested on non-convex quadratic programs with up to $75$ variables. Gradient-based Quantum Hamiltonian Descent incorporates gradient information into this Hamiltonian, motivated by high-resolution differential equations for accelerated gradient methods, and reports faster convergence in numerical simulations~\cite{leng2025gradientqhd}. Quantum tunneling walks prove speedups over classical algorithms when two local minimizers are separated by a thin set of points with large objective values and the objective function is flat around the minimizers~\cite{liu2023tunneling}. Real-space adiabatic optimization proves polynomial running times for block-separable and related non-convex objective functions by relating the spectra of Schr\"odinger operators to the convergence rates of Langevin diffusions~\cite{herman2025mechanisms}. Quantum Lindbladian descent uses the same tunneling mechanism during its Hamiltonian stage, while its final dissipative stage replaces the dependence on the stopping time by convergence of the measured distribution to the Gibbs distribution. We use Quantum Hamiltonian Descent, its gradient-based variant, and Stochastic Quantum Hamiltonian Descent as baselines in our numerical experiments.

\paragraph{Open-system dynamics for optimization.}
Quantum Langevin Dynamics couples the optimization variable to an infinite heat bath, which induces both quantum noise and damping, and proves convergence for convex objective functions, with the average energy decaying exponentially in time in the low-temperature limit~\cite{chen2025qld}. It also introduces time-dependent temperature and Planck-constant schedules, which improve its convergence and its numerical performance on non-convex objective functions. Its jump operators are linear combinations of the position and momentum operators, and its stationary state is not the square-root Gibbs state $\rho_\beta$. Stochastic Quantum Hamiltonian Descent proposes a Lindblad evolution as the quantum analog of continuous-time stochastic gradient descent, approximates it by a gate-based discrete-time algorithm that avoids direct Lindblad simulation, and proves convergence for convex and smooth objective functions~\cite{peng2025sqhd}.

\paragraph{Quantum sampling.}
For log-concave distributions, Childs et al.~\cite{childs2022logconcave} accelerate underdamped Langevin algorithms with quantum gradient estimation from function values and combine quantum walks based on the Metropolis-adjusted Langevin algorithm with quantum simulated annealing, which also gives quantum algorithms for estimating normalizing constants. Ozgul et al.~\cite{ozgul2024nonlogconcave} apply quantum simulated annealing to Markov chains derived from unadjusted Langevin algorithms for non-log-concave distributions, implement the quantum walk operators inexactly with mini-batch gradients, and bound the total-variation distance to the Gibbs distribution through a reversible Metropolis-adjusted chain. The stochastic Langevin and Hamiltonian Monte Carlo samplers of Ozgul et al.~\cite{ozgul2026stochastic} combine quantum mean estimation with classical variance reduction in the finite-sum setting, obtain guarantees in Wasserstein distance and Kullback--Leibler divergence under strong log-concavity or a log-Sobolev inequality, and yield speedups for non-smooth and approximately convex optimization problems; their same-seed finite-difference estimators are the basis of our implementation with the stochastic evaluation oracle.

\paragraph{Operator-level quantum sampling.}
Our work is closely related to the operator-level quantum sampling framework of Leng et al.~\cite{leng2026operator}. They exploit the factorization of the Witten Laplacian into first-order differential operators and apply quantum singular value transformation to the stacked operator to prepare the square-root Gibbs state. Their algorithm achieves an inverse-square-root dependence on the spectral gap of the Langevin generator, assuming access to an initial state with constant overlap with the target state. To prepare such a warm start, they propose a purely dissipative Lindblad evolution using the same first-order operators as jump operators and establish its connection to the classical Fokker--Planck equation. Their analysis of the Fourier discretization assumes that the interpolated ground state approximates $\psi_\beta$ and that the two lowest eigenvalues of the discretized Witten Laplacian are sufficiently separated.

We build on their dissipative construction and investigate its direct use for stochastic global optimization. Our approach differs in three respects. First, we construct Gibbs-fitted jump operators that preserve the target Gibbs distribution exactly on every grid and yield autonomous population dynamics with an explicit convergence guarantee. Second, we analyze the implementation cost of the dissipative evolution under exact, mini-batch, and noisy function evaluations. Third, we introduce a scheduled Hamiltonian contribution and investigate numerically whether it can improve finite-time optimization performance.

\paragraph{Dissipative state preparation and Lindblad simulation.}
Verstraete, Wolf, and Cirac showed that dissipation can be engineered to prepare a chosen pure state as the unique stationary state of a Lindblad evolution~\cite{verstraete2009dissipation}. Quantum Gibbs samplers construct Lindblad evolutions that satisfy a Kubo--Martin--Schwinger detailed balance condition, so that the thermal state of a quantum Hamiltonian is stationary~\cite{ding2025gibbs}. Our stationary state differs from these thermal states: $\rho_{\beta,h}$ is pure, and its position-basis amplitudes are $\sqrt{\pi_{\beta,h}(x)}$, so the Gibbs distribution appears as its measurement distribution rather than as a mixture of energy eigenstates. To implement the evolution, we use the Lindblad simulation algorithms of Cleve and Wang~\cite{cleve2017lindblad}, of Li and Wang~\cite{liwang2023} and of Wang and Ye~\cite{wang2026queryoptimalquantumsimulationlindblad}, whose cost is linear in the simulated time added by the block-encoding normalizations and polylogarithmic in the inverse error, together with block-encoding techniques~\cite{gilyen2019qsvt} for the jump operators.

\subsection{Organization}
Section~\ref{sec:problem-setup} describes the problem and the oracle models. Section~\ref{sec:quantumlindbladian} constructs quantum Lindbladian descent, introduces the Gibbs-fitted jump operators, explains why the direct discretization is biased, and proves the convergence of the measured distribution and the resulting success guarantee. Section~\ref{sec:minibatch} analyzes mini-batch evaluations. Section~\ref{sec:implementation} constructs block encodings of the jump operators and bounds the number of queries needed to simulate the dissipative stage from exact, mini-batch, and noisy function values. Section~\ref{sec:numerical-experiments-notes} presents the numerical experiments, Section~\ref{sec:discussion} discusses the results and open problems, and Appendix~\ref{app:centered} analyzes the centered-difference discretization used for comparison.

\section{Problem Setup and Oracle Models}
\label{sec:problem-setup}

\paragraph{Objective function.}
Throughout the analysis, $V:\mathbb R^d\to\mathbb R$ is $\ell$-periodic in each coordinate, so that it is a function on the torus $\Omega:=[0,\ell)^d$ with periodic boundary conditions. We write $\operatorname{dist}(x,y)$ for the distance on $\Omega$, that is, the Euclidean distance after each coordinate difference is reduced modulo $\ell$ to $[-\ell/2,\ell/2]$, and we assume that $V$ is $G_V$-Lipschitz,
\begin{align}
    |V(x)-V(y)|\leq G_V\operatorname{dist}(x,y),
    \qquad x,y\in\Omega.
    \label{eq:lipschitz}
\end{align}
For a differentiable $V$, the smallest such constant is $G_V=\sup_x\|\nabla V(x)\|$. Let $V^\star:=\min_{x\in\Omega}V(x)$ and, for $\varepsilon>0$, let $A_\varepsilon:=\{x\in\Omega:V(x)-V^\star\leq\varepsilon\}$.

\begin{remark}[Objective functions on a box]
\label{rem:box-reflection}
An objective function $V_0$ on a box $[0,\ell_0]^d$ reduces to this setting by even reflection. Let $\varrho:\mathbb R\to[0,\ell_0]$ be the $2\ell_0$-periodic function with $\varrho(t)=|t|$ for $|t|\leq\ell_0$, and let $V(x):=V_0(\varrho(x_1),\ldots,\varrho(x_d))$. Then $V$ is $\ell$-periodic with $\ell=2\ell_0$, it has the same minimum value as $V_0$, and $\varrho$ maps $A_\varepsilon(V)$ into $A_\varepsilon(V_0)$. Since $\varrho$ is $1$-Lipschitz with respect to the distance on the circle $\mathbb R/2\ell_0\mathbb Z$, the function $V$ satisfies~\eqref{eq:lipschitz} with the Lipschitz constant of $V_0$. An evaluation of $V$ is an evaluation of $V_0$ at a reflected point, and the same reflection applies to the component functions and to the stochastic function values below. Boxes with unequal side lengths reduce to a cube by rescaling the coordinates.
\end{remark}

\paragraph{Grid and target state.}
For an integer $N\geq3$, let $h:=\ell/N$, and let
\begin{align}
    \Omega_h:=\Big\{\big((k_1+\tfrac12)h,\ldots,(k_d+\tfrac12)h\big):k\in\{0,\ldots,N-1\}^d\Big\}
\end{align}
be the midpoint grid of $\Omega$, with indices taken modulo $N$; thus $x+he_j\in\Omega_h$ for every $x\in\Omega_h$, where $e_j$ is the $j$-th unit vector. A grid point is stored in $d$ registers of $\lceil\log_2N\rceil$ qubits, and $\lvert x\rangle$ denotes the corresponding basis state. For $\beta>0$, the grid Gibbs distribution and its square-root encoding are
\begin{align}
    \pi_{\beta,h}(x):=\frac{e^{-\beta V(x)}}{Z_{\beta,h}},
    \qquad
    Z_{\beta,h}:=\sum_{y\in\Omega_h}e^{-\beta V(y)},
    \qquad
    \lvert\psi_{\beta,h}\rangle:=\sum_{x\in\Omega_h}\sqrt{\pi_{\beta,h}(x)}\,\lvert x\rangle,
    \qquad
    \rho_{\beta,h}:=\lvert\psi_{\beta,h}\rangle\!\langle\psi_{\beta,h}\rvert.
\end{align}
For a density matrix $\rho$ on $\mathbb C^{\Omega_h}$, $p_\rho(x):=\langle x\rvert\rho\lvert x\rangle$ is the distribution of a position measurement, and
\begin{align}
    p_\varepsilon(\rho):=\sum_{x\in\Omega_h\cap A_\varepsilon}p_\rho(x)=\Tr(\Pi_\varepsilon\rho),
    \qquad
    \Pi_\varepsilon:=\sum_{x\in\Omega_h\cap A_\varepsilon}\lvert x\rangle\!\langle x\rvert,
\end{align}
is the probability that the measured point is an $\varepsilon$-approximate global minimizer. Distributions on $\Omega_h$ are compared in total variation, $\|p-q\|_{\mathrm{TV}}:=\frac12\sum_x|p(x)-q(x)|$. Finally, let $\Delta_h:=\max_{x\in\Omega_h}V(x)-\min_{x\in\Omega_h}V(x)$, and let $\Delta_V\geq\Delta_h$ be a known upper bound; by~\eqref{eq:lipschitz}, $\Delta_V=G_V\ell\sqrt d/2$ is admissible, because any two points of $\Omega$ are at distance at most $\ell\sqrt d/2$.

\subsection{Oracle models}
All oracles below are unitary and are available in controlled and inverse form. They return function values in fixed-point registers. We treat reversible arithmetic on these registers as free in the query count and ignore round-off errors, which affect only logarithmic factors.

\paragraph{Exact evaluations.}
The evaluation oracle acts as
\begin{align}
    O_V:\lvert x\rangle\lvert0\rangle\longmapsto\lvert x\rangle\lvert V(x)\rangle,
    \qquad x\in\Omega_h.
\end{align}

\paragraph{Mini-batch evaluations.}
Suppose that $V=\frac1n\sum_{i=1}^nV_i$, where each component $V_i$ is $\ell$-periodic and Lipschitz. A mini-batch is a subset $S\subseteq[n]$ of size $B$, drawn uniformly, that is, with probability $p_S:=\binom nB^{-1}$, and $V_S:=\frac1B\sum_{i\in S}V_i$. We assume a unitary that prepares $\sum_S\sqrt{p_S}\lvert S\rangle$ and access to
\begin{align}
    O_{\mathrm{mb}}:\lvert S\rangle\lvert x\rangle\lvert0\rangle\longmapsto\lvert S\rangle\lvert x\rangle\lvert V_S(x)\rangle.
\end{align}
One call to $O_{\mathrm{mb}}$ can be assembled by reversible arithmetic from $O(B)$ calls to the component oracle $O_{V_i}:\lvert i\rangle\lvert x\rangle\lvert0\rangle\mapsto\lvert i\rangle\lvert x\rangle\lvert V_i(x)\rangle$. The spread of the components is measured by
\begin{align}
    \Gamma_V^2:=\frac1n\sum_{i=1}^n\sum_{j=1}^d\Gamma_{i,j}^2,
    \qquad
    \Gamma_{i,j}:=\sup_{x\in\Omega,\ t\neq0}\frac{|(V_i-V)(x+te_j)-(V_i-V)(x)|}{|t|},
    \label{eq:gamma-def}
\end{align}
where $\Gamma_{i,j}$ is the Lipschitz constant of $V_i-V$ along the $j$-th coordinate. For differentiable components, $\Gamma_{i,j}=\sup_x|\partial_jV_i(x)-\partial_jV(x)|$.

\paragraph{Stochastic evaluations.}
The stochastic evaluation oracle acts as
\begin{align}
    O_{\mathrm{eval}}:\lvert x\rangle\lvert\xi\rangle\lvert0\rangle\longmapsto\lvert x\rangle\lvert\xi\rangle\lvert V(x;\xi)\rangle,
\end{align}
where $\xi$ is a random seed with distribution $(p_\xi)$, and we assume a unitary that prepares $\sum_\xi\sqrt{p_\xi}\lvert\xi\rangle$. We assume that $\mathbb E_\xi V(x;\xi)=V(x)$ and that every $V(\cdot\,;\xi)$ is $\ell$-periodic and $G_s$-Lipschitz in the sense of~\eqref{eq:lipschitz}; for differentiable $V(\cdot\,;\xi)$, the latter means $\|\nabla V(x;\xi)\|\leq G_s$. Since $V=\mathbb E_\xi V(\cdot\,;\xi)$, we have $G_V\leq G_s$. The two evaluations in each finite difference use the same seed.

\section{Quantum Lindbladian Descent}
\label{sec:quantumlindbladian}
This section constructs the dissipative dynamics on the grid and proves that its measured distribution converges to $\pi_{\beta,h}$ at an explicit rate. The continuum construction that motivates it is described in Section~\ref{sec:intro-overview}; we recall only the facts that we use.

\subsection{Lindblad dynamics and stationary states}
A Lindblad generator with Hamiltonian $H$ and jump operators $J_1,\ldots,J_m$ acts on density matrices as
\begin{align}
    \mathcal L(\rho)=-i[H,\rho]+\sum_{k=1}^m\mathcal D_{J_k}(\rho),
    \qquad
    \mathcal D_J(\rho):=J\rho J^\dagger-\frac12\{J^\dagger J,\rho\},
    \label{eq:lindblad-generator}
\end{align}
and $e^{t\mathcal L}$ is a quantum channel for every $t\geq0$~\cite{lindblad1976,gorini1976}.

\begin{lemma}[A sufficient condition for stationarity]
\label{lem:stationarity-criterion}
If $J_k\psi=0$ for every $k$ and $H\psi=E\psi$ for some $E\in\mathbb R$, then $\mathcal L(\lvert\psi\rangle\!\langle\psi\rvert)=0$.
\end{lemma}

\begin{proof}
Let $P:=\lvert\psi\rangle\!\langle\psi\rvert$. Since $J_k\psi=0$, we have $J_kPJ_k^\dagger=0$ and $J_k^\dagger J_kP=0=PJ_k^\dagger J_k$, so $\mathcal D_{J_k}(P)=0$. Moreover, $[H,P]=EP-PE=0$.
\end{proof}

In the continuum, the jump operators $L_j=\beta^{-1/2}\partial_j+\frac{\sqrt\beta}{2}(\partial_jV)(X)$ annihilate $\psi_\beta\propto e^{-\beta V/2}$, so Lemma~\ref{lem:stationarity-criterion} makes $\rho_\beta$ stationary under $\mathcal D_\beta=\sum_j\mathcal D_{L_j}$, and $K=\sum_jL_j^\dagger L_j$ is unitarily equivalent to minus the generator of the Langevin diffusion. The Hamiltonian $H_0$ does not have $\psi_\beta$ as an eigenvector, so the lemma does not apply while $a(t)\neq0$; we return to this point in Section~\ref{sec:hamiltonian-role}.

\subsection{Discretization and the bias of centered differences}
\label{sec:centered-bias}
On $\Omega_h$, let $U_j$ be the cyclic shift $(U_ju)_x:=u_{x+he_j}$. The direct discretization of $L_j$ replaces $\partial_j$ by the centered difference $(U_j-U_j^\dagger)/(2h)$:
\begin{align}
    L^{\mathrm{cd}}_{j,h}:=\frac{U_j-U_j^\dagger}{2\sqrt\beta\,h}+\frac{\sqrt\beta}{2}G_j,
    \qquad
    G_j:=\operatorname{diag}_{x\in\Omega_h}\big(\partial_jV(x)\big).
    \label{eq:centered-jump}
\end{align}
In general, these operators do not annihilate $\psi_{\beta,h}$, so Lemma~\ref{lem:stationarity-criterion} no longer guarantees that $\rho_{\beta,h}$ is stationary. The following example shows that the sampling bias can persist as $h\to0$.

\begin{proposition}[Bias of the centered-difference discretization]
\label{prop:centered-bias}
Let $d=1$, $\ell=2\pi$, $V(x)=\cos x+\pi\sin x$, $\beta\geq2$, and let $N\geq8$ be even. Write $R:=\sqrt{1+\pi^2}$, and let $p_t$ be the measured distribution of $e^{t\mathcal D_{L^{\mathrm{cd}}_h}}(\rho_0)$.
\begin{enumerate}[label=(\roman*)]
    \item If $W\rho_0W^\dagger=\rho_0$ for the unitary $W$ defined in the proof, for instance if $\rho_0=I/N$, then for every $t\geq0$
    \begin{align}
        \|p_t-\pi_{\beta,h}\|_{\mathrm{TV}}\geq\frac12-3e^{-\beta R/2}\geq0.389.
        \label{eq:centered-bias}
    \end{align}
    \item If $\mathcal D_{L^{\mathrm{cd}}_h}$ has a unique stationary state, then its measured distribution satisfies~\eqref{eq:centered-bias}, and so does $\lim_{t\to\infty}p_t$ for every $\rho_0$ for which this limit exists.
\end{enumerate}
\end{proposition}

\begin{proof}
Write $x_k:=(k+\frac12)h$, let $J:=\operatorname{diag}((-1)^k)_{k=0}^{N-1}$, and let $T_\pi:=U^{N/2}$, which moves the amplitude at $x_k+\pi$ to $x_k$. Because $N$ is even, $J$ is consistent around the cycle and $J(U-U^\dagger)J=-(U-U^\dagger)$, while $T_\pi$ commutes with $U$. Because $V(x+\pi)=-V(x)$, also $V'(x+\pi)=-V'(x)$, and hence $T_\pi GT_\pi^\dagger=-G$ for $G:=\operatorname{diag}(V'(x_k))$. Consequently, $W:=JT_\pi$ satisfies $WL^{\mathrm{cd}}_hW^\dagger=-L^{\mathrm{cd}}_h$. Since $\mathcal D_{-L}=\mathcal D_L$ and $W\mathcal D_L(\rho)W^\dagger=\mathcal D_{WLW^\dagger}(W\rho W^\dagger)$, the generator, and hence the evolution, commutes with $\rho\mapsto W\rho W^\dagger$. Thus $e^{t\mathcal D_{L^{\mathrm{cd}}_h}}(\rho_0)$ is $W$-invariant whenever $\rho_0$ is, and a unique stationary state $\rho_\infty$ is $W$-invariant, because $W\rho_\infty W^\dagger$ is also stationary. As $J$ is diagonal with entries $\pm1$, $\langle x_k\rvert W\rho W^\dagger\lvert x_k\rangle=\langle x_k+\pi\rvert\rho\lvert x_k+\pi\rangle$, so the measured distribution $p$ of a $W$-invariant state satisfies $p(x+\pi)=p(x)$ for every $x\in\Omega_h$. In case~(ii), if $p_t$ converges, its limit equals the limit of its time averages, which is the measured distribution of $\rho_\infty$.

Now write $V(x)=R\sin(x+\theta)$ with $\tan\theta=1/\pi$. No grid point is a zero of $V$: $V(x_k)=0$ would force $\cos x_k\neq0$ and $\tan x_k=-1/\pi$, but $\tan x_k$ is algebraic, because $x_k$ is a rational multiple of $\pi$, whereas $1/\pi$ is transcendental. Hence $A_\pm:=\{x\in\Omega_h:\pm V(x)>0\}$ partition $\Omega_h$, and $x\mapsto x+\pi$ maps $A_-$ onto $A_+$. For the measured distribution $p$ of a $W$-invariant state, therefore, $p(A_-)=\frac12$ and
\begin{align}
    \|p-\pi_{\beta,h}\|_{\mathrm{TV}}\geq\pi_{\beta,h}(A_-)-p(A_-)=\frac12-\pi_{\beta,h}(A_+).
\end{align}
Every $x\in A_+$ has $e^{-\beta V(x)}<1$. The set $\{x\in\Omega_h:V(x)\leq-R/2\}$ consists of the grid points in an arc of length $2\pi/3$, so it contains at least $\lfloor N/3\rfloor\geq(N-2)/3$ points, each with $e^{-\beta V(x)}\geq e^{\beta R/2}$. Since $|A_+|=N/2$,
\begin{align}
    \pi_{\beta,h}(A_+)\leq\frac{N/2}{(N-2)/3}\,e^{-\beta R/2}\leq3e^{-\beta R/2}
\end{align}
for $N\geq4$. For $\beta\geq2$, $3e^{-\beta R/2}\leq3e^{-R}<0.111$, which proves~\eqref{eq:centered-bias}.
\end{proof}

\begin{remark}
Heuristically, the symmetry pairs each smooth mode $u_k$ with the checkerboard mode $(-1)^ku_k$, for which the centered difference changes sign; the checkerboard partner of the square-root Gibbs state resembles $e^{+\beta V/2}$ and concentrates near the maximizer of $V$. In our computations with $N\in\{8,16\}$ and $\beta\in\{2,3,4\}$, and with $N=32$ and $\beta\in\{3,4\}$, the stationary state is unique and its measured distribution is at total-variation distance between $0.4996$ and $0.5049$ from $\pi_{\beta,h}$. For larger $N$, the coupling between the two families of modes falls below double precision. For generic objective functions, the bias of the centered difference does decrease under refinement, but slowly (Section~\ref{sec:notes-discretization}).
\end{remark}

\subsection{Gibbs-fitted jump operators}
\label{sec:fitted}
We therefore fit the jump operators to the grid values of $V$. For $x\in\Omega_h$ and $j\in[d]$, let
\begin{align}
    z_{x,j}:=\frac\beta2\big(V(x+he_j)-V(x)\big),
    \qquad
    s(z):=\frac1{1+e^{-z}},
    \qquad
    c_h:=\frac{2}{\sqrt\beta\,h},
\end{align}
and $r_{x,j}:=e^{-z_{x,j}}$. Since $1/(1+r_{x,j})=s(z_{x,j})$ and $r_{x,j}/(1+r_{x,j})=s(-z_{x,j})$, the forward operator of~\eqref{eq:intro-fitted-jumps} and its backward copy are
\begin{align}
    L_{j,\mathrm f}=c_h\big(\Sigma_j^+U_j-\Sigma_j^-\big),
    \qquad
    L_{j,\mathrm b}=U_j^\dagger L_{j,\mathrm f},
    \qquad
    \Sigma_j^\pm:=\operatorname{diag}_{x\in\Omega_h}\big(s(\pm z_{x,j})\big).
    \label{eq:fitted-jumps-matrix}
\end{align}
Equivalently, $(L_{j,\mathrm f}u)_x=a_{x,j}u_{x+he_j}-b_{x,j}u_x$ with $a_{x,j}:=c_hs(z_{x,j})$ and $b_{x,j}:=c_hs(-z_{x,j})$. Note that $\Sigma_j^++\Sigma_j^-=I$ and $a_{x,j}+b_{x,j}=c_h$. The dissipative stage is generated by
\begin{align}
    \mathcal D_h:=\frac12\sum_{j=1}^d\big(\mathcal D_{L_{j,\mathrm f}}+\mathcal D_{L_{j,\mathrm b}}\big),
    \label{eq:fitted-dissipator}
\end{align}
that is, by the $2d$ jump operators $L_{j,\mathrm f}/\sqrt2$ and $L_{j,\mathrm b}/\sqrt2$.

\begin{lemma}[Properties of the fitted operators]
\label{lem:fitted-properties}
For every grid and every objective function:
\begin{enumerate}[label=(\roman*)]
    \item $L_{j,\mathrm f}\psi_{\beta,h}=L_{j,\mathrm b}\psi_{\beta,h}=0$ for all $j$, and hence $\mathcal D_h(\rho_{\beta,h})=0$;
    \item $\|L_{j,\mathrm b}\|=\|L_{j,\mathrm f}\|\leq\sqrt2\,c_h=2\sqrt2/(\sqrt\beta\,h)$;
    \item if $V$ is twice continuously differentiable and $u$ is a smooth $\ell$-periodic function, then $(L_{j,\mathrm f}u)(x)=(L_ju)(x)+O(h)$ uniformly in $x\in\Omega_h$, where the constant depends on $\beta$, $V$, and $u$.
\end{enumerate}
\end{lemma}

\begin{proof}
(i) Since $\psi_{\beta,h}(x+he_j)=e^{-z_{x,j}}\psi_{\beta,h}(x)$ and $s(z)e^{-z}=s(-z)$,
\begin{align}
    (L_{j,\mathrm f}\psi_{\beta,h})_x=c_h\big(s(z_{x,j})e^{-z_{x,j}}-s(-z_{x,j})\big)\psi_{\beta,h}(x)=0,
\end{align}
and $L_{j,\mathrm b}\psi_{\beta,h}=U_j^\dagger L_{j,\mathrm f}\psi_{\beta,h}=0$. Lemma~\ref{lem:stationarity-criterion} gives $\mathcal D_h(\rho_{\beta,h})=0$.

(ii) Each row of $L_{j,\mathrm f}$ has two nonzero entries whose absolute values sum to $a_{x,j}+b_{x,j}=c_h$, and each column has at most two nonzero entries, each of absolute value at most $c_h$. The Schur test gives $\|L_{j,\mathrm f}\|\leq\sqrt{c_h\cdot2c_h}$, and $U_j^\dagger$ is unitary.

(iii) For smooth $V$, $z_{x,j}=\frac{\beta h}{2}\partial_jV(x)+O(h^2)$, and $s(z)=\frac12+\frac z4+O(z^3)$. Evaluating all functions at $x$,
\begin{align}
    (L_{j,\mathrm f}u)(x)
    =c_h\Big[\Big(\frac12+\frac{z_{x,j}}4\Big)\big(u+h\partial_ju\big)-\Big(\frac12-\frac{z_{x,j}}4\Big)u\Big]+O(c_hh^2)
    =\frac1{\sqrt\beta}\partial_ju+\frac{\sqrt\beta}{2}(\partial_jV)u+O(h).
\end{align}
\end{proof}

\begin{remark}[General target amplitudes]
The construction uses $V$ only through the ratios $\psi_{\beta,h}(x+he_j)/\psi_{\beta,h}(x)=e^{-z_{x,j}}$. For any positive amplitude $\varphi$ on $\Omega_h$, replacing $e^{-z_{x,j}}$ by $\varphi(x+he_j)/\varphi(x)$ gives jump operators that annihilate $\varphi$ exactly. Fourier discretizations~\cite{leng2026operator} approximate the derivative in $L_j$ and generally recover the identity $L_j\psi_\beta=0$ only in the limit $h\to0$.
\end{remark}

\subsection{Closed population dynamics and an explicit spectral gap}
\label{sec:population}
In the continuum setting, Leng et al.~\cite[SI Appendix, Lemma~24]{leng2026operator} established that the position distribution evolves autonomously according to the Fokker--Planck equation. A discretization of the jump operators need not preserve this property, even when it preserves the target stationary state. We now show that pairing each Gibbs-fitted forward jump operator with its shifted backward copy restores this property exactly on the grid. The contributions of quantum coherences to the population dynamics cancel, yielding a classical reversible Markov chain whose convergence can be analyzed explicitly.

\begin{lemma}[Closed population dynamics]
\label{lem:population}
Let $\rho(t)$ solve $\dot\rho=\mathcal D_h(\rho)$, and let $p_x(t):=\langle x\rvert\rho(t)\lvert x\rangle$. Then $\dot p=Qp$, where $Q$ is the generator of the continuous-time Markov chain on $\Omega_h$ whose transitions connect $x$ and $x+he_j$ with rates
\begin{align}
    w_{x\to x+he_j}=\frac12b_{x,j}^2=\frac{2}{\beta h^2}\,\frac{r_{x,j}^2}{(1+r_{x,j})^2},
    \qquad
    w_{x+he_j\to x}=\frac12a_{x,j}^2=\frac{2}{\beta h^2}\,\frac1{(1+r_{x,j})^2}.
    \label{eq:rates}
\end{align}
In particular, the populations evolve autonomously: $\dot p$ depends on $\rho$ only through $p$.
\end{lemma}

\begin{proof}
Fix $j$, and write $L:=L_{j,\mathrm f}$, $a_x:=a_{x,j}$, $b_x:=b_{x,j}$, and $e:=e_j$. The nonzero entries of $L$ are $L_{x,x+he}=a_x$ and $L_{x,x}=-b_x$, so $(L^\dagger L)_{x,x}=a_{x-he}^2+b_x^2$, $(L^\dagger L)_{x,x+he}=-a_xb_x$, and $(L^\dagger L)_{x,x-he}=-a_{x-he}b_{x-he}$. For every density matrix $\rho$, therefore,
\begin{align}
    \langle x\rvert L\rho L^\dagger\lvert x\rangle&=a_x^2p_{x+he}+b_x^2p_x-2a_xb_x\operatorname{Re}\rho_{x+he,x},\\
    \langle x\rvert\{L^\dagger L,\rho\}\lvert x\rangle&=2\big(a_{x-he}^2+b_x^2\big)p_x-2a_xb_x\operatorname{Re}\rho_{x+he,x}-2a_{x-he}b_{x-he}\operatorname{Re}\rho_{x-he,x},
\end{align}
and hence
\begin{align}
    \langle x\rvert\mathcal D_L(\rho)\lvert x\rangle=a_x^2p_{x+he}-a_{x-he}^2p_x-a_xb_x\operatorname{Re}\rho_{x+he,x}+a_{x-he}b_{x-he}\operatorname{Re}\rho_{x-he,x}.
\end{align}
For $L_{j,\mathrm b}=U_j^\dagger L$, we have $L_{j,\mathrm b}^\dagger L_{j,\mathrm b}=L^\dagger L$ and $\langle x\rvert U_j^\dagger L\rho L^\dagger U_j\lvert x\rangle=\langle x-he\rvert L\rho L^\dagger\lvert x-he\rangle$, so the same computation gives
\begin{align}
    \langle x\rvert\mathcal D_{L_{j,\mathrm b}}(\rho)\lvert x\rangle=b_{x-he}^2p_{x-he}-b_x^2p_x-a_{x-he}b_{x-he}\operatorname{Re}\rho_{x,x-he}+a_xb_x\operatorname{Re}\rho_{x+he,x}.
\end{align}
Since $\operatorname{Re}\rho_{x,x-he}=\operatorname{Re}\rho_{x-he,x}$, the coherences cancel in the sum:
\begin{align}
    \frac12\langle x\rvert\big(\mathcal D_{L_{j,\mathrm f}}+\mathcal D_{L_{j,\mathrm b}}\big)(\rho)\lvert x\rangle
    =\frac12\Big(a_x^2p_{x+he}+b_{x-he}^2p_{x-he}-\big(a_{x-he}^2+b_x^2\big)p_x\Big).
\end{align}
Summing over $j$ gives $\dot p=Qp$ with the rates~\eqref{eq:rates}.
\end{proof}

Having established that the probability distribution evolves according to classical Markov Chain, we now investigate its stationary distribution and convergence rate.
\begin{lemma}[Reversibility and spectrum]
\label{lem:reversible}
Let $\Pi:=\operatorname{diag}(\pi_{\beta,h})$ and $K_h:=\sum_{j=1}^dL_{j,\mathrm f}^\dagger L_{j,\mathrm f}$.
\begin{enumerate}[label=(\roman*)]
    \item The rates~\eqref{eq:rates} satisfy detailed balance: $\pi_{\beta,h}(x)w_{x\to x+he_j}=\pi_{\beta,h}(x+he_j)w_{x+he_j\to x}$.
    \item $\Pi^{-1/2}Q\,\Pi^{1/2}=-\frac12K_h$.
    \item $\ker K_h=\operatorname{span}\{\psi_{\beta,h}\}$, and the chain is irreducible. The eigenvalues of $-Q$ are a simple eigenvalue $0$ and the nonzero eigenvalues of $K_h$ multiplied by $\frac12$. In particular, the spectral gap of the chain is $g_h/2$, where $g_h$ is the smallest nonzero eigenvalue of $K_h$, and the slowest mode of the populations decays exactly at rate $g_h/2$.
\end{enumerate}
\end{lemma}

\begin{proof}
(i) $\pi_{\beta,h}(x+he_j)/\pi_{\beta,h}(x)=e^{-2z_{x,j}}=r_{x,j}^2=b_{x,j}^2/a_{x,j}^2$.

(ii) Both sides are sums over $j$, so fix $j$. Using $\sqrt{\pi_{\beta,h}(x+he_j)/\pi_{\beta,h}(x)}=r_{x,j}=b_{x,j}/a_{x,j}$, the off-diagonal entries of $\Pi^{-1/2}Q\Pi^{1/2}$ are $\frac12a_{x,j}^2r_{x,j}=\frac12a_{x,j}b_{x,j}$ at $(x,x+he_j)$ and $\frac12b_{x-he_j,j}^2/r_{x-he_j,j}=\frac12a_{x-he_j,j}b_{x-he_j,j}$ at $(x,x-he_j)$, and the diagonal entry is $-\frac12(a_{x-he_j,j}^2+b_{x,j}^2)$. These are the entries of $-\frac12L_{j,\mathrm f}^\dagger L_{j,\mathrm f}$ computed in the proof of Lemma~\ref{lem:population}.

(iii) $K_hu=0$ if and only if $L_{j,\mathrm f}u=0$ for every $j$, that is, $u_{x+he_j}=e^{-z_{x,j}}u_x$ for all $x$ and $j$; since these relations connect all points of $\Omega_h$, they force $u\propto\psi_{\beta,h}$. All rates are positive, so the chain is irreducible. The remaining claims follow from (ii), since $Q$ is similar to $-\frac12K_h$ and $K_h$ is positive semidefinite.
\end{proof}

\begin{proposition}[Explicit spectral gap]
\label{prop:gap}
For every $N\geq3$,
\begin{align}
    g_h\geq\frac{4e^{-\beta\Delta_h}}{\beta h^2}\sin^2\!\Big(\frac\pi N\Big)\geq\frac{16e^{-\beta\Delta_h}}{\beta\ell^2}.
    \label{eq:gap-bound}
\end{align}
\end{proposition}

\begin{proof}
Write $\pi:=\pi_{\beta,h}$, and let $\pi_{\min}$ and $\pi_{\max}$ be its extreme values, so that $\pi_{\min}/\pi_{\max}=e^{-\beta\Delta_h}$. By Lemma~\ref{lem:reversible}, $g_h/2$ is the spectral gap of the reversible chain $Q$, so
\begin{align}
    \frac{g_h}2=\min_{f\ \mathrm{nonconstant}}\frac{\mathcal E(f)}{\operatorname{Var}_\pi(f)},
    \qquad
    \mathcal E(f):=\sum_{x\in\Omega_h}\sum_{j=1}^d\pi(x)w_{x\to x+he_j}\big(f(x+he_j)-f(x)\big)^2.
\end{align}
By~\eqref{eq:rates} and $r_{x,j}^2=\pi(x+he_j)/\pi(x)$,
\begin{align}
    \pi(x)w_{x\to x+he_j}=\frac{2}{\beta h^2}\Big(\frac{\sqrt{\pi(x)\pi(x+he_j)}}{\sqrt{\pi(x)}+\sqrt{\pi(x+he_j)}}\Big)^2\geq\frac{\pi_{\min}}{2\beta h^2},
\end{align}
so $\mathcal E(f)\geq\frac{\pi_{\min}}{2\beta h^2}\sum_{x,j}(f(x+he_j)-f(x))^2$. The last sum is the quadratic form of the graph Laplacian of the discrete torus $(\mathbb Z/N\mathbb Z)^d$, whose smallest nonzero eigenvalue is $4\sin^2(\pi/N)$; hence it is at least $4\sin^2(\pi/N)\sum_x(f(x)-\bar f)^2$, where $\bar f$ is the unweighted mean of $f$. Finally, $\operatorname{Var}_\pi(f)\leq\sum_x\pi(x)(f(x)-\bar f)^2\leq\pi_{\max}\sum_x(f(x)-\bar f)^2$. Combining the three bounds gives the first inequality in~\eqref{eq:gap-bound}, and the second follows from $\sin(\pi/N)\geq2/N$ and $hN=\ell$.
\end{proof}

\begin{lemma}[Convergence of the measured distribution]
\label{lem:chi2}
For every initial state and every $t\geq0$,
\begin{align}
    \|p(t)-\pi_{\beta,h}\|_{\mathrm{TV}}\leq\frac12\sqrt{\chi^2\big(p(0)\,\|\,\pi_{\beta,h}\big)}\;e^{-g_ht/2},
    \qquad
    \chi^2(p\,\|\,\pi):=\sum_x\frac{(p(x)-\pi(x))^2}{\pi(x)}.
    \label{eq:chi2-decay}
\end{align}
Moreover, $\chi^2(u\,\|\,\pi_{\beta,h})\leq e^{\beta\Delta_h}-1$ for the uniform distribution $u$, and $\chi^2(p\,\|\,\pi_{\beta,h})\leq N^de^{\beta\Delta_h}-1$ for every distribution $p$ on $\Omega_h$.
\end{lemma}

\begin{proof}
Write $\pi:=\pi_{\beta,h}$ and $\phi_t:=p(t)/\pi$. By detailed balance, $\phi_t$ evolves under the generator of the chain acting on functions, which is self-adjoint in $L^2(\pi)$ with spectral gap $g_h/2$ by Lemma~\ref{lem:reversible}. Since $\phi_t-1$ is orthogonal to the constants in $L^2(\pi)$, $\|\phi_t-1\|_{L^2(\pi)}\leq e^{-g_ht/2}\|\phi_0-1\|_{L^2(\pi)}$, and $\|\phi_t-1\|_{L^2(\pi)}^2=\chi^2(p(t)\,\|\,\pi)$. The Cauchy--Schwarz inequality gives $\|p(t)-\pi\|_{\mathrm{TV}}=\frac12\sum_x\pi(x)|\phi_t(x)-1|\leq\frac12\|\phi_t-1\|_{L^2(\pi)}$. For uniform $u$,
\begin{align}
    \chi^2(u\,\|\,\pi)=\Big(\frac1{N^d}\sum_xe^{-\beta V(x)}\Big)\Big(\frac1{N^d}\sum_xe^{\beta V(x)}\Big)-1\leq e^{\beta\Delta_h}-1.
\end{align}
For general $p$, $\chi^2(p\,\|\,\pi)=\sum_xp(x)^2/\pi(x)-1\leq1/\pi_{\min}-1$, and $1/\pi_{\min}=\sum_ye^{-\beta(V(y)-\max_{\Omega_h}V)}\leq N^de^{\beta\Delta_h}$.
\end{proof}
Thus, the position distribution converges to grid Gibbs distribution from any initial state, with a convergence rate determined by spectral gap $g_h$. We next derive an explicit bound on $g_h$.

\subsection{Success guarantee}
\label{sec:success}

Having established convergence to the grid Gibbs distribution, we now investigate how to obtain an approximate global minima. We choose the spacing $h$ small enough so that the grid contains a point close to the global minimizer. And we choose the inverse temperature $\beta$ large enough that the Gibbs state concentrates well around the global minima.

\begin{lemma}[Gibbs concentration on the grid]
\label{lem:gibbs-concentration}
If $h\leq\varepsilon/(2G_V\sqrt d)$ and $\beta\geq\frac2\varepsilon(d\log N+\log6)$, then $\min_{x\in\Omega_h}V(x)\leq V^\star+\varepsilon/4$ and $\pi_{\beta,h}(\Omega_h\setminus A_\varepsilon)\leq1/6$.
\end{lemma}

\begin{proof}
Let $x^\star$ be a global minimizer. Each coordinate of $x^\star$ lies within $h/2$ of a grid coordinate, so some $y\in\Omega_h$ has $\operatorname{dist}(y,x^\star)\leq h\sqrt d/2$, and~\eqref{eq:lipschitz} gives $V(y)\leq V^\star+G_Vh\sqrt d/2\leq V^\star+\varepsilon/4$. Every $x\in\Omega_h\setminus A_\varepsilon$ has weight $e^{-\beta V(x)}<e^{-\beta(V^\star+\varepsilon)}$, whereas $Z_{\beta,h}\geq e^{-\beta V(y)}\geq e^{-\beta(V^\star+\varepsilon/4)}$. Hence $\pi_{\beta,h}(\Omega_h\setminus A_\varepsilon)\leq N^de^{-3\beta\varepsilon/4}\leq N^de^{-\beta\varepsilon/2}\leq1/6$.
\end{proof}

We can now determined the evolution time required to obtain a $\varepsilon$-approximate global minima with high probability.  
\begin{theorem}[Success guarantee]
\label{thm:fitted-success}
Let $h$ and $\beta$ satisfy the conditions of Lemma~\ref{lem:gibbs-concentration}, let $\rho_0$ have uniform populations, for instance the uniform superposition over $\Omega_h$, and let
\begin{align}
    T\geq\frac2{g_h}\Big(\frac{\beta\Delta_V}2+\log6\Big).
    \label{eq:fitted-time}
\end{align}
Then the measured distribution of $\rho_T:=e^{T\mathcal D_h}(\rho_0)$ is within total-variation distance $1/12$ of $\pi_{\beta,h}$, and $p_\varepsilon(\rho_T)\geq3/4$. Moreover,
\begin{align}
    p_\varepsilon\big(\widetilde{\mathcal E}(\rho_0)\big)\geq\frac23
    \qquad\text{for every channel $\widetilde{\mathcal E}$ with}\qquad
    \frac12\big\|\widetilde{\mathcal E}-e^{T\mathcal D_h}\big\|_\diamond\leq\frac1{12}.
\end{align}
By Proposition~\ref{prop:gap}, condition~\eqref{eq:fitted-time} holds for
\begin{align}
    T=\frac{\beta\ell^2}{8}\,e^{\beta\Delta_V}\Big(\frac{\beta\Delta_V}2+\log6\Big).
    \label{eq:fitted-time-explicit}
\end{align}
\end{theorem}

\begin{proof}
By Lemma~\ref{lem:chi2} and $\Delta_h\leq\Delta_V$, the distance is at most $\frac12e^{\beta\Delta_V/2}e^{-g_hT/2}\leq\frac1{12}$. With Lemma~\ref{lem:gibbs-concentration}, $p_\varepsilon(\rho_T)\geq1-\frac16-\frac1{12}=\frac34$. Since $\frac12\|\widetilde{\mathcal E}(\rho_0)-\rho_T\|_1\leq\frac1{12}$ and $p_\varepsilon(\rho)=\Tr(\Pi_\varepsilon\rho)$ with $0\leq\Pi_\varepsilon\leq I$, the implementation changes $p_\varepsilon$ by at most $\frac1{12}$. For~\eqref{eq:fitted-time-explicit}, Proposition~\ref{prop:gap} gives $2/g_h\leq\beta\ell^2e^{\beta\Delta_V}/8$.
\end{proof}

\begin{remark}
\label{rem:success-variants}
(a) \emph{Smoother objective functions.} If $V$ is twice differentiable with $\|\nabla^2V\|\leq M$, the grid point $y$ nearest to a minimizer satisfies $V(y)\leq V^\star+Mdh^2/8$, because $\nabla V(x^\star)=0$. The grid condition can then be relaxed to $h\leq\sqrt{2\varepsilon/(Md)}$.

(b) \emph{Non-periodic objective functions.} The construction, Lemmas~\ref{lem:population}, \ref{lem:reversible}, and~\ref{lem:chi2}, Proposition~\ref{prop:gap}, and parts~(i) and~(ii) of Lemma~\ref{lem:fitted-properties} use only the values of $V$ on $\Omega_h$. Theorem~\ref{thm:fitted-success} therefore also holds for a function on the box $[0,\ell]^d$ whose grid is indexed periodically, with $G_V$ its Lipschitz constant on the box and $\Delta_V=G_V\ell\sqrt d$. Periodicity is used in Sections~\ref{sec:minibatch} and~\ref{sec:implementation}, where the differences across wrap-around edges must be of order $h$.

(c) \emph{Relation to the Langevin diffusion.} By Lemma~\ref{lem:fitted-properties}(iii), $L_{j,\mathrm f}$ is a consistent discretization of $L_j$, so $K_h$ discretizes $K$, whose spectral gap equals that of the Langevin diffusion. The bound~\eqref{eq:gap-bound} is a worst-case estimate in terms of the range of $V$; on landscapes with several wells, the gap is governed by the barrier heights instead (Section~\ref{sec:notes-discretization}).
\end{remark}

\subsection{Role of the Hamiltonian}
\label{sec:hamiltonian-role}
On the grid, the Hamiltonian stage uses $H_{0,h}:=-\frac1{2m}\Delta_h+V_h$, where $V_h:=\operatorname{diag}_x(V(x))$ and $\Delta_h$ is the periodic finite-difference Laplacian, $(\Delta_hu)_x:=h^{-2}\sum_j(u_{x+he_j}-2u_x+u_{x-he_j})$. The full dynamics is
\begin{align}
    \dot\rho(t)=-i\,a(t)[H_{0,h},\rho(t)]+\mathcal D_h(\rho(t)),
    \qquad
    a(t)\geq0,
    \qquad
    a(t)=0\ \text{for}\ t\geq\tau.
    \label{eq:scheduled-dynamics}
\end{align}
Since $\mathcal D_h(\rho_{\beta,h})=0$, the generator at time $t$ maps $\rho_{\beta,h}$ to $-ia(t)[H_{0,h},\rho_{\beta,h}]$. For $a(t)\neq0$, this vanishes if and only if $[H_{0,h},\rho_{\beta,h}]=0$, that is, if and only if $\psi_{\beta,h}$ is an eigenvector of $H_{0,h}$. This fails in general, so a Hamiltonian with a fixed nonzero coefficient moves the stationary state away from $\rho_{\beta,h}$. In our experiments (Section~\ref{sec:notes-scheduling}), a constant Hamiltonian accelerates convergence but lowers the stationary success probability, which motivates switching it off at time $\tau$. Whatever state the Hamiltonian stage produces, the populations evolve autonomously after $\tau$ by Lemma~\ref{lem:population}, which gives the following guarantee.

\begin{corollary}[Guarantee after an arbitrary Hamiltonian stage]
\label{cor:any-schedule}
Let $h$ and $\beta$ satisfy the conditions of Lemma~\ref{lem:gibbs-concentration}, let $\sigma$ be an arbitrary state on $\mathbb C^{\Omega_h}$, for instance the output of an exact or approximate implementation of the Hamiltonian stage, and let
\begin{align}
    s\geq\frac1{g_h}\big(d\log N+\beta\Delta_V+2\log6\big).
\end{align}
Then the measured distribution of $e^{s\mathcal D_h}(\sigma)$ is within total-variation distance $1/12$ of $\pi_{\beta,h}$, and every channel $\widetilde{\mathcal E}$ with $\frac12\|\widetilde{\mathcal E}-e^{s\mathcal D_h}\|_\diamond\leq1/12$ satisfies $p_\varepsilon(\widetilde{\mathcal E}(\sigma))\geq2/3$.
\end{corollary}

\begin{proof}
By Lemma~\ref{lem:chi2}, $\chi^2(p_\sigma\,\|\,\pi_{\beta,h})\leq N^de^{\beta\Delta_V}$, so the distance is at most $\frac12N^{d/2}e^{\beta\Delta_V/2}e^{-g_hs/2}\leq\frac1{12}$. The rest of the argument is that of Theorem~\ref{thm:fitted-success}.
\end{proof}

The schedule can therefore be chosen freely, and errors in the Hamiltonian stage do not affect the guarantee. Whether the Hamiltonian stage shortens the time to success is examined numerically in Section~\ref{sec:numerical-experiments-notes}. A Hamiltonian with $\psi_{\beta,h}$ as an eigenvector would keep $\rho_{\beta,h}$ stationary at all times; finding such Hamiltonians that also accelerate convergence is an open problem.

\section{Mini-Batch Evaluations}
\label{sec:minibatch}
In the finite-sum setting of Section~\ref{sec:problem-setup}, the algorithm evaluates mini-batch averages $V_S$ instead of $V$. Let $z^S_{x,j}$, $\Sigma_j^{S,\pm}$, $L^S_{j,\mathrm f}$, $L^S_{j,\mathrm b}$, and $\mathcal D_h^{(S)}$ denote the objects of Section~\ref{sec:fitted} with $V$ replaced by $V_S$. If the mini-batch is redrawn independently and rapidly during the evolution, the dynamics is generated by the average
\begin{align}
    \overline{\mathcal D}_{h,B}:=\mathbb E_S\,\mathcal D_h^{(S)}=\sum_Sp_S\,\mathcal D_h^{(S)},
    \label{eq:averaged-generator}
\end{align}
which is itself a Lindblad generator, with jump operators $\sqrt{p_S/2}\,L^S_{j,\mathrm f}$ and $\sqrt{p_S/2}\,L^S_{j,\mathrm b}$. This is the generator that the implementation in Section~\ref{sec:implementation} simulates. Because each $\mathcal D_h^{(S)}$ has autonomous population dynamics, so does $\overline{\mathcal D}_{h,B}$, with rates averaged over $S$. Its stationary distribution, however, need not be $\pi_{\beta,h}$, because $\mathcal D_h^{(S)}$ annihilates the encoding of the Gibbs distribution of $V_S$ rather than of $V$. We therefore compare the two evolutions for a finite time. Throughout, let
\begin{align}
    q_B:=\frac{n-B}{B(n-1)}\leq\frac1B.
\end{align}

\begin{lemma}[Mini-batch differences]
\label{lem:minibatch-differences}
For $x\in\Omega_h$ and $j\in[d]$, let $\delta^S_{x,j}:=z^S_{x,j}-z_{x,j}$. Then $\mathbb E_S\delta^S_{x,j}=0$ and
\begin{align}
    \mathbb E_S\big(\delta^S_{x,j}\big)^2\leq q_B\Big(\frac{\beta h}2\Big)^2\Gamma_j^2,
    \qquad
    \Gamma_j^2:=\frac1n\sum_{i=1}^n\Gamma_{i,j}^2.
\end{align}
\end{lemma}

\begin{proof}
Let $\gamma_i:=\frac\beta2\big[(V_i-V)(x+he_j)-(V_i-V)(x)\big]$, so that $\sum_i\gamma_i=0$ and $\delta^S_{x,j}=\frac1B\sum_{i\in S}\gamma_i$. By~\eqref{eq:gamma-def} and periodicity, $|\gamma_i|\leq\frac{\beta h}2\Gamma_{i,j}$, also across wrap-around edges. The mean vanishes because $\Pr(i\in S)=B/n$. For sampling without replacement, $\Pr(i,k\in S)=\frac{B(B-1)}{n(n-1)}$ for $i\neq k$, and $\sum_{i\neq k}\gamma_i\gamma_k=-\sum_i\gamma_i^2$, so
\begin{align}
    \mathbb E_S\big(\delta^S_{x,j}\big)^2=\frac1{B^2}\Big[\frac Bn-\frac{B(B-1)}{n(n-1)}\Big]\sum_i\gamma_i^2=\frac{q_B}n\sum_i\gamma_i^2.
\end{align}
\end{proof}

\begin{theorem}[Mini-batch error]
\label{thm:minibatch-error}
In the mini-batch model,
\begin{align}
    \big\|\overline{\mathcal D}_{h,B}-\mathcal D_h\big\|_\diamond\leq\Big(\frac12+\frac{2\sqrt6}9\Big)\beta q_B\Gamma_V^2,
\end{align}
and, for every $T\geq0$,
\begin{align}
    \frac12\big\|e^{T\overline{\mathcal D}_{h,B}}-e^{T\mathcal D_h}\big\|_\diamond\leq\Big(\frac14+\frac{\sqrt6}9\Big)\beta Tq_B\Gamma_V^2\leq0.53\,\beta Tq_B\Gamma_V^2.
    \label{eq:minibatch-error}
\end{align}
\end{theorem}

\begin{proof}
For operators $L$ and $E$, expanding the dissipator gives $\mathcal D_{L+E}=\mathcal D_L+\mathcal C_{L,E}+\mathcal D_E$, where
\begin{align}
    \mathcal C_{L,E}(\rho):=L\rho E^\dagger+E\rho L^\dagger-\frac12\{L^\dagger E+E^\dagger L,\rho\}
\end{align}
is real-linear in $E$. Two estimates control these terms. First, $\|\mathcal C_{L,E}\|_\diamond\leq4\|L\|\|E\|$, by $\|AXB\|_1\leq\|A\|\|X\|_1\|B\|$. Second, for operators $E_k$ and weights $p_k\geq0$, the map $\sum_kp_k\mathcal D_{E_k}$ is the sum of the completely positive map $\rho\mapsto\sum_kp_kE_k\rho E_k^\dagger$, whose diamond norm is $\|M\|$ with $M:=\sum_kp_kE_k^\dagger E_k$, and of $\rho\mapsto-\frac12\{M,\rho\}$, whose diamond norm is at most $\|M\|$. Hence
\begin{align}
    \Big\|\sum_kp_k\mathcal D_{E_k}\Big\|_\diamond\leq2\Big\|\sum_kp_kE_k^\dagger E_k\Big\|.
    \label{eq:dissipator-family-bound}
\end{align}

Fix $j$, and let $E_S:=L^S_{j,\mathrm f}-L_{j,\mathrm f}$. Since $\Sigma_j^{S,+}+\Sigma_j^{S,-}=I=\Sigma_j^++\Sigma_j^-$, \eqref{eq:fitted-jumps-matrix} gives
\begin{align}
    E_S=c_h\Lambda_S(U_j+I),
    \qquad
    \Lambda_S:=\operatorname{diag}_x\big(s(z^S_{x,j})-s(z_{x,j})\big),
    \qquad
    L^S_{j,\mathrm b}-L_{j,\mathrm b}=U_j^\dagger E_S.
\end{align}
Taking expectations and writing $\overline E:=\mathbb E_SE_S$,
\begin{align}
    \mathbb E_S\big[\mathcal D_{L^S_{j,\mathrm f}}+\mathcal D_{L^S_{j,\mathrm b}}\big]-\mathcal D_{L_{j,\mathrm f}}-\mathcal D_{L_{j,\mathrm b}}
    =\mathcal C_{L_{j,\mathrm f},\overline E}+\mathcal C_{L_{j,\mathrm b},U_j^\dagger\overline E}+\sum_Sp_S\big(\mathcal D_{E_S}+\mathcal D_{U_j^\dagger E_S}\big).
\end{align}
The logistic function satisfies $|s'|\leq\frac14$ and $|s''|\leq\frac{\sqrt3}{18}$. Since $\mathbb E_S\delta^S_{x,j}=0$, Taylor's theorem gives $|\mathbb E_Ss(z^S_{x,j})-s(z_{x,j})|\leq\frac{\sqrt3}{36}\mathbb E_S(\delta^S_{x,j})^2$, so Lemma~\ref{lem:minibatch-differences} and $\|U_j+I\|\leq2$ give
\begin{align}
    \|\overline E\|\leq\frac{\sqrt3}{18}\,c_h\,q_B\,\frac{\beta^2h^2}4\,\Gamma_j^2.
\end{align}
With $\|L_{j,\mathrm b}\|=\|L_{j,\mathrm f}\|\leq\sqrt2c_h$ from Lemma~\ref{lem:fitted-properties}, both cross terms have diamond norm at most $4\sqrt2c_h\|\overline E\|\leq\frac{2\sqrt6}9\beta q_B\Gamma_j^2$. For the last two terms, $\sum_Sp_SE_S^\dagger E_S=c_h^2(U_j+I)^\dagger\,\mathbb E_S[\Lambda_S^2]\,(U_j+I)$, and $|s(z^S_{x,j})-s(z_{x,j})|\leq\frac14|\delta^S_{x,j}|$ gives $\mathbb E_S[\Lambda_S^2]\leq\frac1{16}q_B\frac{\beta^2h^2}4\Gamma_j^2\,I$. Hence $\|\sum_Sp_SE_S^\dagger E_S\|\leq\frac\beta4q_B\Gamma_j^2$, and the same holds for $U_j^\dagger E_S$, since $(U_j^\dagger E_S)^\dagger U_j^\dagger E_S=E_S^\dagger E_S$. By~\eqref{eq:dissipator-family-bound}, each of the two sums has diamond norm at most $\frac\beta2q_B\Gamma_j^2$. Collecting the four terms with the prefactor $\frac12$ of~\eqref{eq:fitted-dissipator} and summing over $j$ proves the first bound. The second follows from Duhamel's formula $e^{T\overline{\mathcal D}_{h,B}}-e^{T\mathcal D_h}=\int_0^Te^{(T-t)\overline{\mathcal D}_{h,B}}(\overline{\mathcal D}_{h,B}-\mathcal D_h)e^{t\mathcal D_h}\,\mathrm dt$, because quantum channels have diamond norm one.
\end{proof}

\begin{corollary}[Success with mini-batches]
\label{cor:minibatch-success}
Let $h$, $\beta$, $\rho_0$, and $T$ be as in Theorem~\ref{thm:fitted-success}, and let $B=n$ or $B\geq13\beta T\Gamma_V^2$. Then every channel $\widetilde{\mathcal E}$ with $\frac12\|\widetilde{\mathcal E}-e^{T\overline{\mathcal D}_{h,B}}\|_\diamond\leq1/24$ satisfies $p_\varepsilon(\widetilde{\mathcal E}(\rho_0))\geq2/3$.
\end{corollary}

\begin{proof}
If $B=n$, then $q_B=0$ and $\overline{\mathcal D}_{h,B}=\mathcal D_h$. Otherwise, $q_B\leq1/B$, and~\eqref{eq:minibatch-error} gives $\frac12\|e^{T\overline{\mathcal D}_{h,B}}-e^{T\mathcal D_h}\|_\diamond\leq(\frac14+\frac{\sqrt6}9)/13<\frac1{24}$. By Theorem~\ref{thm:fitted-success}, $p_\varepsilon(e^{T\mathcal D_h}(\rho_0))\geq\frac34$, and the two approximation steps reduce it by at most $\frac1{24}+\frac1{24}$.
\end{proof}

The bound~\eqref{eq:minibatch-error} has the same form, up to the constant, as the bound $\frac14\beta Tq_B\Gamma_V^2$ for the centered-difference discretization (Proposition~\ref{prop:minibatch-finite-time-approximation} in Appendix~\ref{app:centered}). Since the condition on $B$ grows linearly with $T$, mini-batches reduce the cost mainly when $T$ is moderate, for example when a lower bound on $g_h$ much better than~\eqref{eq:gap-bound} is available.

\section{Quantum Implementation and Oracle Complexity}
\label{sec:implementation}
This section implements the dissipative stage, $e^{T\mathcal D_h}$ or $e^{T\overline{\mathcal D}_{h,B}}$, on a quantum computer and counts oracle queries. We do not analyze the cost of the Hamiltonian stage; by Corollary~\ref{cor:any-schedule}, errors in that stage do not affect the success guarantee.

\subsection{Block encodings and Lindblad simulation}
A unitary $W$ acting on $a$ ancilla qubits and the system is an $(\alpha,a,\epsilon)$-block-encoding of an operator $A$ if $\|A-\alpha(\langle0^a\rvert\otimes I)W(\lvert0^a\rangle\otimes I)\|\leq\epsilon$~\cite{gilyen2019qsvt}. For rectangular operators, we use the more general definition
of block encoding in~\cite[Definition~2]
{wang2026queryoptimalquantumsimulationlindblad}. Linear combinations and products of block-encoded operators are block-encoded, with normalizations given by the weighted sums and the products of the normalizations, respectively~\cite[Lemmas~52 and~53]{gilyen2019qsvt}. We use the Lindblad simulation algorithm of Wang and Ye in the following form.

\begin{lemma}[Lindblad simulation~{\cite[Theorem~19]{wang2026queryoptimalquantumsimulationlindblad}}]
\label{lem:liwang}
Let $\mathcal L=\sum_{k=1}^m\mathcal D_{J_k}$, and suppose that $(\alpha_k,a_k,0)$-block-encodings of the $J_k$ are available.
Let $\alpha:=\sqrt{\sum_{k=1}^m\alpha_k^2}$,
suppose that controlled access to a block encoding of the
normalized stacked jump operator
\begin{align}
    \mathcal{J}:=\frac{1}{\alpha}
    \sum_{k=1}^m \lvert k\rangle\otimes J_k
\end{align}
and its adjoint is available.
Let $\tau:=T\sum_k\alpha_k^2$. For every $\eta\in(0,1)$, there is a quantum algorithm that implements a channel $\widetilde{\mathcal E}$ with $\frac12\|\widetilde{\mathcal E}-e^{T\mathcal L}\|_\diamond\leq\eta$ using $O\big(1+\tau+\log\frac{1}{\eta}\big)$ applications of the stacked block encoding and its adjoint.
\end{lemma}

\begin{lemma}[Perturbation of jump operators]
\label{lem:jump-perturbation}
Let $\mathcal L=\sum_k\mathcal D_{J_k}$ and $\widehat{\mathcal L}=\sum_k\mathcal D_{\widehat J_k}$. For every $T\geq0$,
\begin{align}
    \frac12\big\|e^{T\widehat{\mathcal L}}-e^{T\mathcal L}\big\|_\diamond\leq T\sum_k\big(\|\widehat J_k\|+\|J_k\|\big)\|\widehat J_k-J_k\|.
\end{align}
\end{lemma}

\begin{proof}
With $E:=\widehat J-J$, we have $\mathcal D_{\widehat J}(X)-\mathcal D_J(X)=EX\widehat J^\dagger+JXE^\dagger-\frac12\{E^\dagger\widehat J+J^\dagger E,X\}$, so $\|\mathcal D_{\widehat J}-\mathcal D_J\|_\diamond\leq2(\|\widehat J\|+\|J\|)\|E\|$. Duhamel's formula, as in the proof of Theorem~\ref{thm:minibatch-error}, completes the proof.
\end{proof}

\subsection{Exact evaluations}

We first consider the implementation of the fitted jump operators with function value access. We found that we can construct the block-encodings of the fitted jump operators with constant number of queries to $O_V$.
\begin{lemma}[Block encodings of the fitted jump operators]
\label{lem:fitted-block-encoding}
For every $j\in[d]$ and $\epsilon_{\mathrm a}\in(0,1)$, there are $(2c_h,O(1),2c_h\epsilon_{\mathrm a})$-block-encodings of $L_{j,\mathrm f}$ and of $L_{j,\mathrm b}$, each using four queries to controlled $O_V$ or its inverse and $\operatorname{polylog}(N,1/\epsilon_{\mathrm a})$ further gates.
\end{lemma}

\begin{proof}
By~\eqref{eq:fitted-jumps-matrix}, $L_{j,\mathrm f}/c_h=\Sigma_j^+U_j-\Sigma_j^-$, so it suffices to block-encode $\Sigma_j^+U_j$ and $\Sigma_j^-$ with normalization $1$ and to take their linear combination with coefficients $1$ and $-1$ through a select qubit, which gives normalization $2$. Controlled on the select qubit being $\lvert0\rangle$, apply $U_j$. Then compute $z_{y,j}$ for the current position $y$ into a work register, using the two queries $V(y)$ and $V(y+he_j)$; compute, to precision $\epsilon_{\mathrm a}$, an angle $\theta$ with $\cos\theta=s(z_{y,j})$ if the select qubit is $\lvert0\rangle$ and $\cos\theta=s(-z_{y,j})$ otherwise; rotate a fresh ancilla by $\lvert0\rangle\mapsto\cos\theta\lvert0\rangle+\sin\theta\lvert1\rangle$; and uncompute the work registers with two further queries. Projecting the ancilla onto $\lvert0\rangle$ multiplies the amplitude at $y$ by $s(\pm z_{y,j})$ up to $\epsilon_{\mathrm a}$, which gives the two blocks. A block encoding of $L_{j,\mathrm b}=U_j^\dagger L_{j,\mathrm f}$ is obtained by applying $U_j^\dagger$ afterwards. The shifts $U_j$ are modular increments on a coordinate register.
\end{proof}
Now we can give the overall query complexity for our evolution implementation.
\begin{theorem}[Query complexity with exact evaluations]
\label{thm:exact-queries}
Let $h$, $\beta$, and $T$ be as in Theorem~\ref{thm:fitted-success}. There is a quantum algorithm that prepares the uniform superposition over $\Omega_h$, implements a channel $\widetilde{\mathcal E}$ with $\frac12\|\widetilde{\mathcal E}-e^{T\mathcal D_h}\|_\diamond\leq\frac1{12}$, and measures the position. It returns a point $\widehat x$ with $V(\widehat x)-V^\star\leq\varepsilon$ with probability at least $2/3$, and it uses
\begin{align}
    O\Big(1+\frac{dT}{\beta h^2}\Big)
\end{align}
queries to $O_V$.
\end{theorem}

\begin{proof}
The generator $\mathcal D_h$ has the $2d$ jump operators $J_k\in\{L_{j,\mathrm f}/\sqrt2,L_{j,\mathrm b}/\sqrt2\}$. Lemma~\ref{lem:fitted-block-encoding} gives block encodings of operators $\widehat J_k$ with normalization $\alpha_k=\sqrt2c_h$ and $\|\widehat J_k-J_k\|\leq\sqrt2c_h\epsilon_{\mathrm a}$, so $\tau=T\sum_k\alpha_k^2=16dT/(\beta h^2)$. 
Since all physical jump operators have the same normalization, we prepare the uniform superposition $\frac{1}{\sqrt{2d}}\sum_{j,o}\lvert j,o\rangle$ over $j\in[d]$ and $o\in\{\mathrm f,\mathrm b\}$, and coherently apply the corresponding block encoding. We include the index register in the output to obtain a block encoding of the normalized stacked jump operator. This construction uses four queries to $O_V$ or its inverse.
Lemma~\ref{lem:liwang} with $\eta=\frac1{24}$ simulates the generator defined by the $\widehat J_k$ with $O(1+\tau)$ applications of the block encodings, each costing four queries. Since $\|J_k\|\leq c_h$ by Lemma~\ref{lem:fitted-properties} and $\|\widehat J_k\|\leq\sqrt2c_h$, Lemma~\ref{lem:jump-perturbation} bounds the remaining error by $2dT(1+\sqrt2)\sqrt2c_h^2\epsilon_{\mathrm a}\leq28dT\epsilon_{\mathrm a}/(\beta h^2)$, which is at most $\frac1{24}$ for $\epsilon_{\mathrm a}=\beta h^2/(672\,dT)$; this choice affects only the gate count. Theorem~\ref{thm:fitted-success} completes the proof.
\end{proof}

\subsection{Mini-batch evaluations}

We can now extend the implementation to the minibatch setting. We assumed the access to the minibatch query oracle $O_{\mathrm{mb}}$. As a result, we obtain the same asymptotic query complexity as in the exact evaluation case.
\begin{theorem}[Query complexity with mini-batch evaluations]
\label{thm:minibatch-queries}
Let $h$, $\beta$, $T$, and $B$ be as in Corollary~\ref{cor:minibatch-success}. There is a quantum algorithm that uses $O_{\mathrm{mb}}$ and the preparation of $\sum_S\sqrt{p_S}\lvert S\rangle$, returns a point $\widehat x$ with $V(\widehat x)-V^\star\leq\varepsilon$ with probability at least $2/3$, and uses $O(1+dT/(\beta h^2))$ queries to $O_{\mathrm{mb}}$, and hence $O(B)$ times as many queries to the component oracles.
\end{theorem}

\begin{proof}
The averaged generator~\eqref{eq:averaged-generator} has the jump operators $\sqrt{p_S/2}\,L^S_{j,\mathrm f}$ and $\sqrt{p_S/2}\,L^S_{j,\mathrm b}$. 
We prepare the superposition
\begin{align}
    \frac{1}{\sqrt{2d}}\sum_{j,o,S}
    \sqrt{p_S}\lvert j,o,S\rangle
\end{align}
and coherently apply the block encoding from Lemma~\ref{lem:fitted-block-encoding} for $V_S$, controlled on $(j,o,S)$. As in the exact case, we include the index register in the output. This gives a block encoding of the normalized stacked jump operator using four queries to $O_{\mathrm{mb}}$ or its inverse.
Since $\alpha_{j,o,S}=\sqrt{2p_S}c_h$, we have
\begin{align}
    \tau=T\sum_{j,o,S}\alpha_{j,o,S}^2
    =\frac{16dT}{\beta h^2},
\end{align}
exactly as in the proof of Theorem~\ref{thm:exact-queries}.
The same simulation and error analysis therefore apply,
allocating error $\frac1{48}$ each to Lindblad simulation
and jump-operator approximation, with total implementation
error at most $\frac1{24}$.
Corollary~\ref{cor:minibatch-success} completes the proof.
\end{proof}

\subsection{Noisy function values}
The fitted coefficients depend on $V$ only through the grid differences $V(x+he_j)-V(x)$. With noisy evaluations, we estimate these differences coherently from same-seed finite differences. Unlike the gradient-based construction of Appendix~\ref{app:cd-noisy}, this incurs no finite-difference bias, because the mean of a same-seed difference is exactly the grid difference.

\begin{lemma}[Phases of noisy differences]
\label{lem:noisy-phase}
Let $\alpha_s:=\beta hG_s/2$ and $Z_j:=\operatorname{diag}_x(z_{x,j})$. For every $t\in\mathbb R$ and $\delta\in(0,1)$, there is a unitary $\widetilde P_j(t)$ with $\|\widetilde P_j(t)-e^{itZ_j}\|\leq\delta$ that uses $\widetilde O(1+|t|\alpha_s\log(1/\delta))$ queries to $O_{\mathrm{eval}}$.
\end{lemma}

\begin{proof}
With the same seed in both evaluations, $X(x;\xi):=\frac\beta2\big(V(x+he_j;\xi)-V(x;\xi)\big)$ is computed with two queries. It is unbiased, $\mathbb E_\xi X(x;\xi)=z_{x,j}$, because $\mathbb E_\xi V(\cdot\,;\xi)=V$, and it is bounded, $|X(x;\xi)|\leq\alpha_s$, because $V(\cdot\,;\xi)$ is $\ell$-periodic and $G_s$-Lipschitz; in particular, $\operatorname{Var}_\xi X(x;\xi)\leq\alpha_s^2$. Coherent quantum mean estimation~\cite[Proposition~3.5]{ozgul2026stochastic} implements the phase $e^{it\,\mathbb E_\xi X(x;\xi)}$ to accuracy $\delta$ with the stated number of queries.
\end{proof}

\begin{lemma}[Fitted jump operators from phase oracles]
\label{lem:phase-to-jump}
Let $\alpha\geq\max\{1,\max_x|z_{x,j}|\}$, and suppose that a unitary $\widetilde P$ satisfies $\|\widetilde P-e^{iZ_j/(2\alpha)}\|\leq\delta$. For every $\epsilon\in(0,\frac12)$, there are block encodings of $L_{j,\mathrm f}$ and of $L_{j,\mathrm b}$ with normalization $2c_h$ and error at most $2c_h(\epsilon+m\delta)$, each using $m=O(\alpha\log^2(\alpha/\epsilon))$ controlled applications of $\widetilde P$ and $\widetilde P^\dagger$.
\end{lemma}

\begin{proof}
First let $\delta=0$. Since $\|Z_j/(2\alpha)\|\leq\frac12$, the logarithm construction of~\cite[Corollary~71]{gilyen2019qsvt} gives, for every $\epsilon_1\in(0,\frac12]$, a unitary whose block $Y$ satisfies $\|Y-\frac\pi{4\alpha}Z_j\|\leq\epsilon_1$, using $O(\log(1/\epsilon_1))$ controlled applications of $e^{\pm iZ_j/(2\alpha)}$; replacing $Y$ by $\frac12(Y+Y^\dagger)$ through a linear combination with the inverse unitary, we may assume that $Y$ is Hermitian. Since $s(z)=\frac12(1+\tanh\frac z2)$, we have $\Sigma_j^\pm=\frac12\big(I\pm g(\frac\pi{4\alpha}Z_j)\big)$ for the odd function $g(y):=\tanh(2\alpha y/\pi)$. On the Bernstein ellipse of $[-1,1]$ with semi-minor axis $\pi^2/(8\alpha)$, the imaginary part of $2\alpha y/\pi$ is at most $\pi/4$, where $|\tanh|\leq1$. Chebyshev truncation~\cite[Theorem~8.2]{trefethen2013approximation} therefore gives an odd polynomial of degree $n=O(\alpha\log(\alpha/\epsilon))$ within $\epsilon/2$ of $g$ on $[-1,1]$; dividing it by $1+\epsilon/2$ yields an odd polynomial $P$ with $|P|\leq1$ and $|P-g|\leq\epsilon$ on $[-1,1]$. Quantum eigenvalue transformation~\cite{gilyen2019qsvt} block-encodes $P(Y)$ with $n$ applications of the block encoding of $Y$. The eigenvalues of $Y$ and of $\frac\pi{4\alpha}Z_j$ lie in $[-\frac\pi4-\epsilon_1,\frac\pi4+\epsilon_1]$, so the robustness of eigenvalue transformations~\cite{gilyen2019qsvt} gives $\|P(Y)-P(\frac\pi{4\alpha}Z_j)\|=O(n\epsilon_1)$, which is at most $\epsilon$ for $\epsilon_1=\Theta(\epsilon/n)$. Linear combinations with $I$ then block-encode $\frac12(I\pm P(Y))$ with normalization $1$ and error at most $\epsilon$, and the construction of Lemma~\ref{lem:fitted-block-encoding}, with these block encodings in place of the rotations, gives block encodings of $L_{j,\mathrm f}$ and $L_{j,\mathrm b}$ with normalization $2c_h$ and error $2c_h\epsilon$. Each uses $m=O(n\log(n/\epsilon))=O(\alpha\log^2(\alpha/\epsilon))$ controlled applications of $e^{\pm iZ_j/(2\alpha)}$. For $\delta>0$, replacing these by $\widetilde P$ and $\widetilde P^\dagger$ changes the circuit, and hence its block, by at most $m\delta$ in operator norm.
\end{proof}

\begin{theorem}[Query complexity with noisy function values]
\label{thm:noisy-queries}
Let $h$, $\beta$, and $T$ be as in Theorem~\ref{thm:fitted-success}, and assume the stochastic evaluation model of Section~\ref{sec:problem-setup}. There is a quantum algorithm with access only to $O_{\mathrm{eval}}$ and the seed preparation that returns a point $\widehat x$ with $V(\widehat x)-V^\star\leq\varepsilon$ with probability at least $2/3$, using
\begin{align}
    \widetilde O\Big[\Big(1+\frac{dT}{\beta h^2}\Big)\big(1+\beta hG_s\big)\Big]
\end{align}
queries to $O_{\mathrm{eval}}$, where $\widetilde O$ hides factors polylogarithmic in $dT/(\beta h^2)$ and $\beta hG_s$.
\end{theorem}

\begin{proof}
Let $\alpha:=\max\{1,\alpha_s\}$ with $\alpha_s=\beta hG_s/2$; then $\alpha\geq\max_{x,j}|z_{x,j}|$, because $G_V\leq G_s$. Run the algorithm of Theorem~\ref{thm:exact-queries}, with simulation error $\frac1{24}$ and $q=O(1+\tau)$ applications of block encodings, $\tau=16dT/(\beta h^2)$, but take the block encodings from Lemma~\ref{lem:phase-to-jump} with $\widetilde P=\widetilde P_j(1/(2\alpha))$ from Lemma~\ref{lem:noisy-phase}. As in the proof of Theorem~\ref{thm:exact-queries}, Lemma~\ref{lem:jump-perturbation} bounds the additional error by $\frac1{24}$ provided $\epsilon+m\delta\leq\beta h^2/(672\,dT)$, which holds for $\epsilon=\beta h^2/(1344\,dT)$ and $\delta=\epsilon/m$. Each block encoding uses $m=O(\alpha\log^2(\alpha dT/(\beta h^2)))$ phase oracles, and since $\alpha_s/(2\alpha)\leq\frac12$, each phase oracle costs $\widetilde O(1)$ queries by Lemma~\ref{lem:noisy-phase}. The total is $\widetilde O(q\alpha)=\widetilde O\big((1+dT/(\beta h^2))(1+\beta hG_s)\big)$ queries, and the total implementation error is at most $\frac1{12}$, so Theorem~\ref{thm:fitted-success} gives the success probability.
\end{proof}

For the largest grid spacing and the smallest inverse temperature allowed by Theorem~\ref{thm:fitted-success}, $\beta hG_s=\frac{d\log N+\log6}{\sqrt d}\frac{G_s}{G_V}=\widetilde O(\sqrt d\,G_s/G_V)$. For comparison, Theorem~\ref{thm:cd-noisy} in Appendix~\ref{app:centered} implements the centered-difference dynamics with $\widetilde O[(1+dT\Lambda_h^2)(1+\sqrt\beta\,\sigma/\Lambda_h)]$ queries, where $\Lambda_h=1/(\sqrt\beta h)+\sqrt\beta G_V/2$ and $\sigma^2$ bounds the variance of the stochastic gradients. That result needs only a variance bound, but its normalization contains gradient-dependent terms that the fitted operators avoid, and the centered-difference dynamics is biased (Proposition~\ref{prop:centered-bias}).

\section{Numerical Experiments}
\label{sec:numerical-experiments-notes}
We study five aspects of quantum Lindbladian descent: the discretization of the jump operators and the resulting convergence, slow relaxation in a non-convex landscape, Hamiltonian assistance and its effect on the final distribution, sensitivity to mini-batching, and performance across optimization benchmarks. We also examine early stopping. The experiments compare specified finite numerical models; they do not establish a general quantum computational advantage.

\subsection{Models and observables}
\label{sec:notes-experimental-setup}
The simulated dynamics is the grid version of~\eqref{eq:scheduled-dynamics},
\begin{align}
    \dot\rho_t=-ia(t)[H,\rho_t]+\sum_j\mathcal D_{J_j}(\rho_t),
\end{align}
with $H=-\Delta_h/2+V_h$ by default, $H_m=-\Delta_h/(2m)+V_h$ in the mass sweep, and $a=0$ for the reference without Hamiltonian. The jump operators $J_j$ come from one of three discretizations of $L_j$: the paired Gibbs-fitted jumps $L_{j,\mathrm f}/\sqrt2$ and $L_{j,\mathrm b}/\sqrt2$ of Section~\ref{sec:fitted}, which our analysis covers; the forward fitted jump $L_{j,\mathrm f}$ alone, which also annihilates $\psi_{\beta,h}$ but does not yield the closed population dynamics of Lemma~\ref{lem:population}; and the centered difference~\eqref{eq:centered-jump}. Section~\ref{sec:notes-discretization} compares these discretizations, together with the Fourier discretization of~\cite{leng2026operator}, on the domains stated there. The other experiments use the periodic midpoint grid on $[-2,2]$ in each coordinate: the relaxation, mass-sweep, and mini-batch experiments use the centered difference, and the benchmark, schedule-shortening, refined-screen, and early-stopping experiments use the forward fitted jump.

We define different metrics for spatial accuracy and objective accuracy. With $\mathcal X^\star=\arg\min V$ and $V^\star=\min V$, define
\begin{align}
 P_r(t)=\Pr\{\operatorname{dist}(X_t,\mathcal X^\star)\leq r\},
 \qquad p_\varepsilon(t)=\Pr\{V(X_t)-V^\star\leq\varepsilon\},
 \qquad g(t)=\mathbb E[V(X_t)-V^\star].
\end{align}
The Hamiltonian scheduling and benchmark tables use $P_{0.1}$, and the mini-batch experiment uses $p_1$. {The paired mini-batch and six-dimensional kinetic experiments report position total variation distance.} Probabilities $P_r$ are computed with fractional grid-cell overlaps.

\subsection{Discretization and convergence diagnostics}
\label{sec:notes-discretization}
\begin{figure}[!htbp]
\centering
\includegraphics[width=\linewidth]{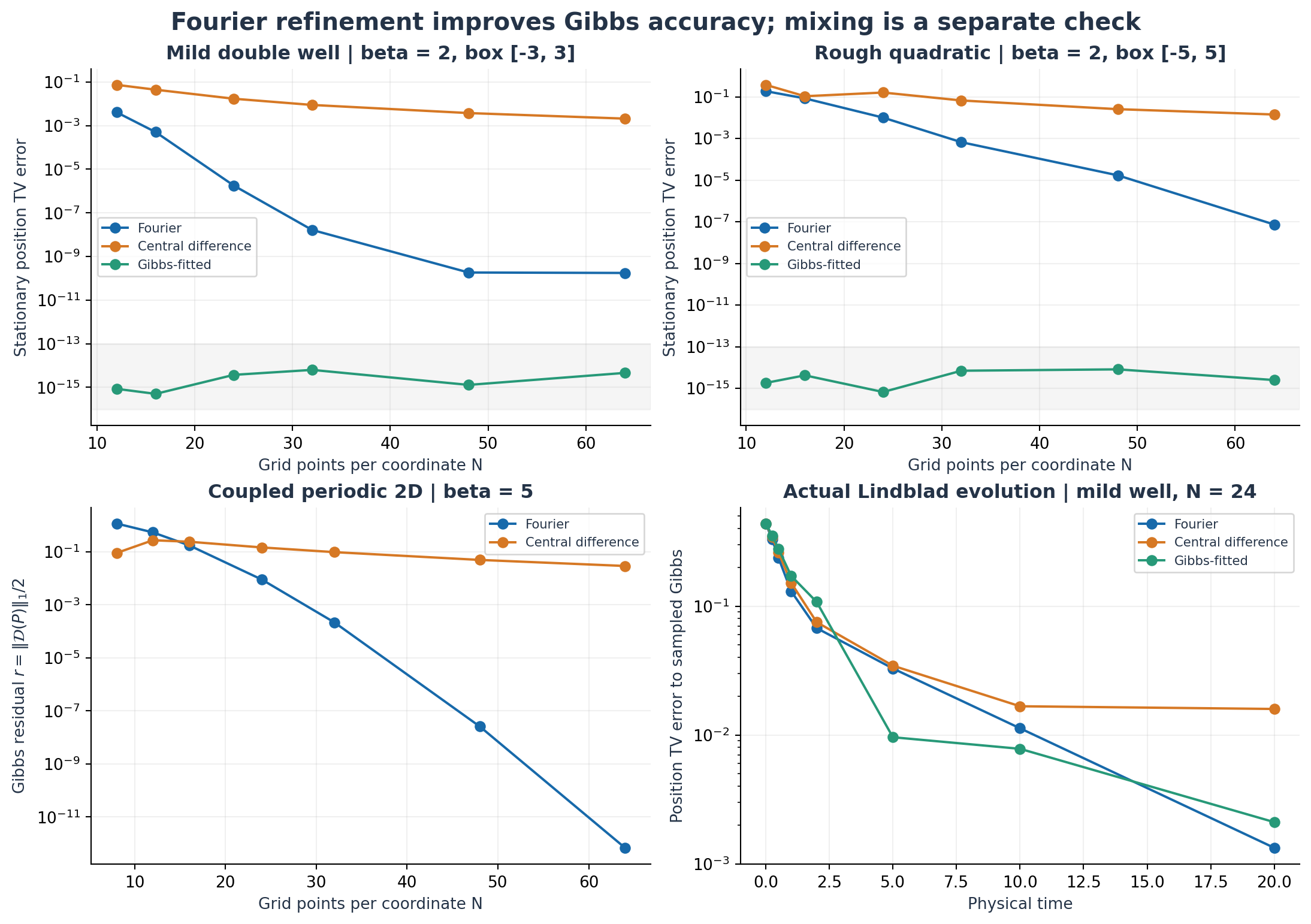}
\caption{Stationary accuracy of three discretizations with $H=0$. Top: total-variation distance between the stationary measured distribution and $\pi_{\beta,h}$ for a mild double well ($\beta=2$, box $[-3,3]$) and a rough quadratic ($\beta=2$, box $[-5,5]$); values of order $10^{-15}$ are round-off. Bottom left: residual $\frac12\|\mathcal D(\rho_{\beta,h})\|_1$ of the encoded Gibbs state for a coupled two-dimensional periodic objective at $\beta=5$; the fitted jumps have zero residual by Lemma~\ref{lem:fitted-properties} and are not shown. Bottom right: total-variation distance during the evolution for the mild double well with $N=24$.}
\label{fig:notes-stationary-bias}
\end{figure}

\paragraph{Stationary bias.}
Figure~\ref{fig:notes-stationary-bias} compares the stationary distributions of the Gibbs-fitted jumps, the centered difference, and the Fourier discretization, with $H=0$. The fitted dynamics reproduces $\pi_{\beta,h}$ to machine precision on every grid, as Lemma~\ref{lem:fitted-properties}(i) predicts. The bias of the centered difference decreases only slowly and is still of order $10^{-3}$ to $10^{-2}$ in total-variation distance at $N=64$, whereas the Fourier discretization converges rapidly in $N$. The lower-right panel follows the actual evolution with $N=24$: the centered difference stalls at its stationary bias, while the fitted dynamics keeps converging.

\begin{figure}[!htbp]
\centering
\includegraphics[width=0.9\linewidth]{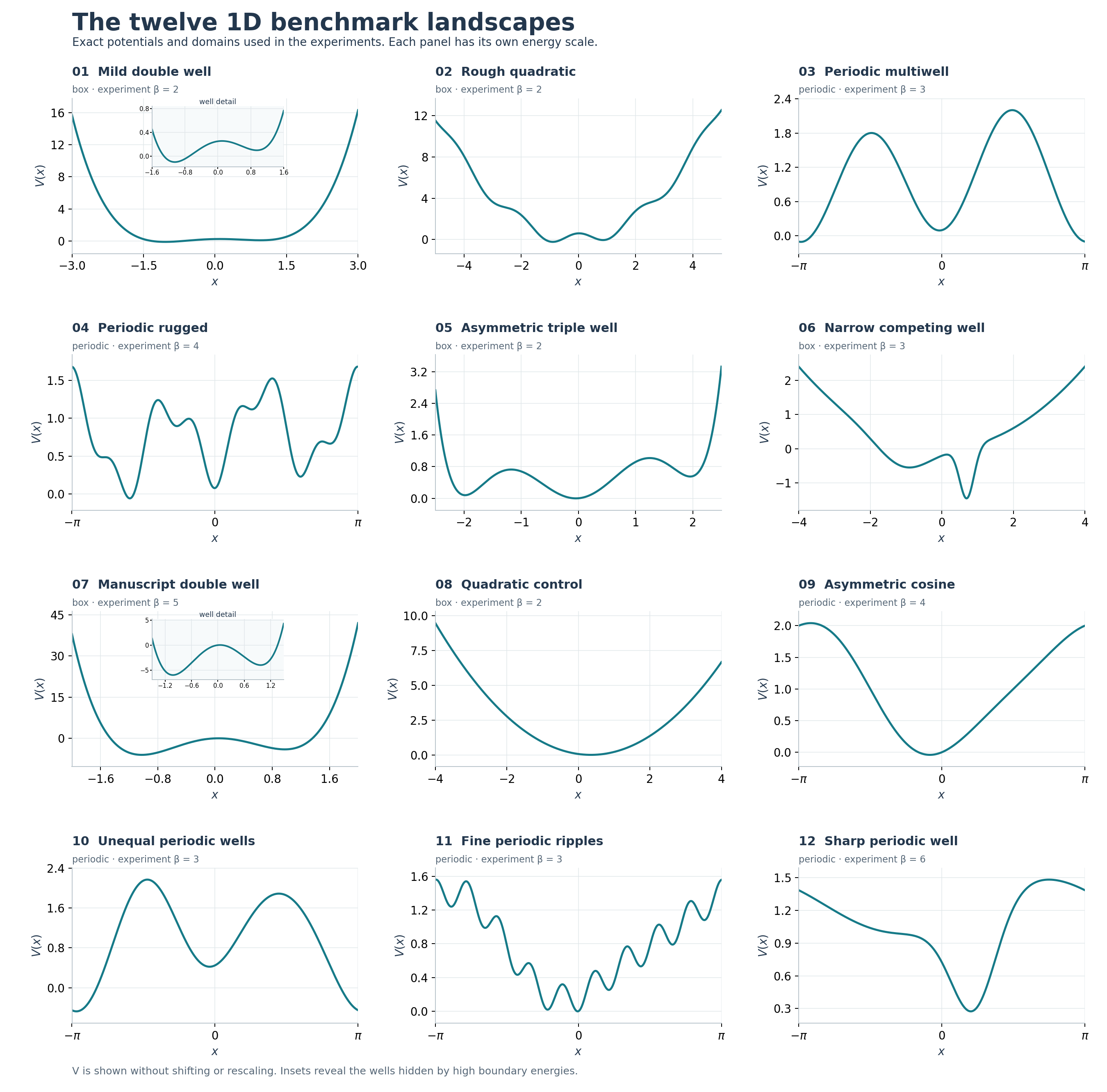}
\caption{The twelve one-dimensional landscapes of Figures~\ref{fig:notes-paired-grid} and~\ref{fig:notes-paired-time}, with their domains and inverse temperatures.}
\label{fig:notes-landscapes}
\end{figure}

\begin{figure}[!htbp]
\centering
\includegraphics[width=\linewidth]{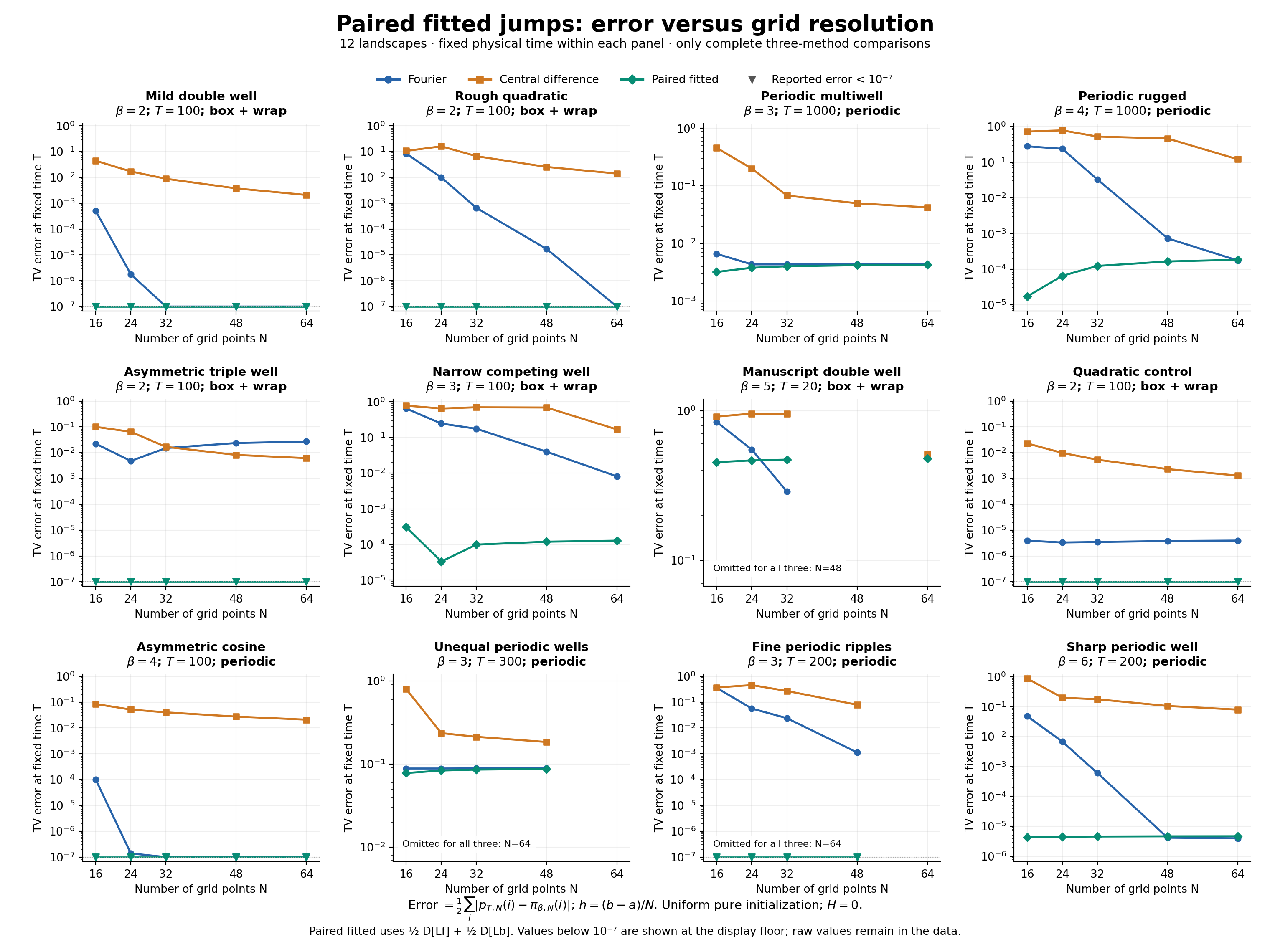}
\caption{Total-variation distance from $\pi_{\beta,h}$ at a fixed time $T$, given in each panel, versus the number of grid points, for the Fourier, centered-difference, and paired fitted discretizations, starting from the uniform pure state with $H=0$. Values below $10^{-7}$ are shown at $10^{-7}$; grid sizes not computed for all three methods are omitted.}
\label{fig:notes-paired-grid}
\end{figure}

\begin{figure}[!htbp]
\centering
\includegraphics[width=\linewidth]{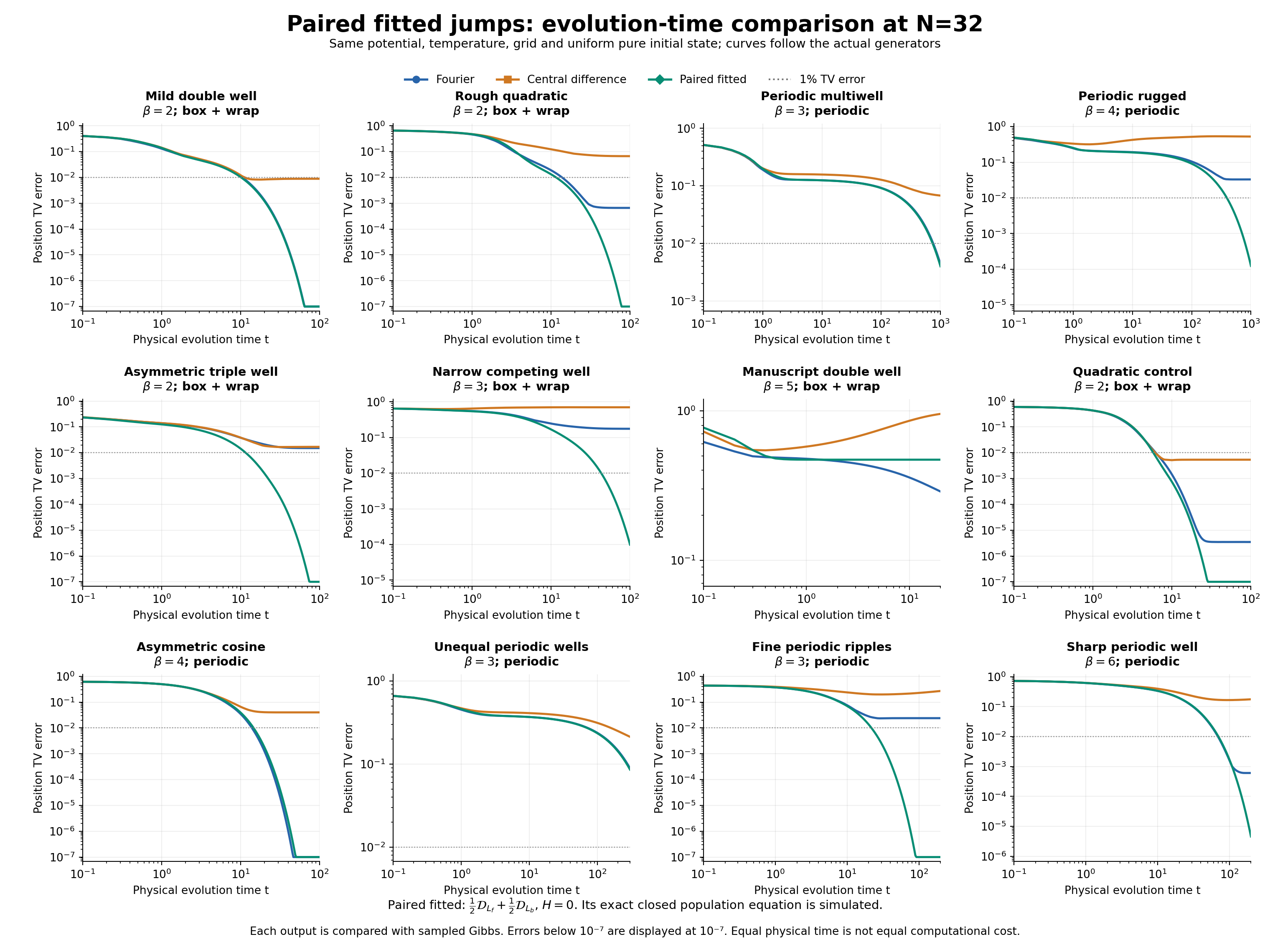}
\caption{Total-variation distance from $\pi_{\beta,h}$ during the evolution at $N=32$, for the landscapes and discretizations of Figure~\ref{fig:notes-paired-grid}. Equal evolution time does not mean equal computational cost.}
\label{fig:notes-paired-time}
\end{figure}

\paragraph{Fixed-time error.}
Figure~\ref{fig:notes-landscapes} shows twelve one-dimensional test landscapes, each defined either on a box whose grid is indexed periodically (``box + wrap''; see Remark~\ref{rem:success-variants}(b)) or on a periodic interval. Figure~\ref{fig:notes-paired-grid} reports the total-variation distance from $\pi_{\beta,h}$ at a fixed evolution time, starting from the uniform pure state with $H=0$, and Figure~\ref{fig:notes-paired-time} shows the corresponding evolution at $N=32$. On eleven landscapes, the paired fitted dynamics has the smallest error of the three discretizations, or an error comparable to that of the Fourier discretization, at every tested grid size. On the tilted double well, at $\beta=5$ and $T=20$, none of the three has mixed, in agreement with the metastability discussed in Section~\ref{sec:notes-metastability}.

\begin{figure}[!htbp]
\centering
\includegraphics[width=\linewidth]{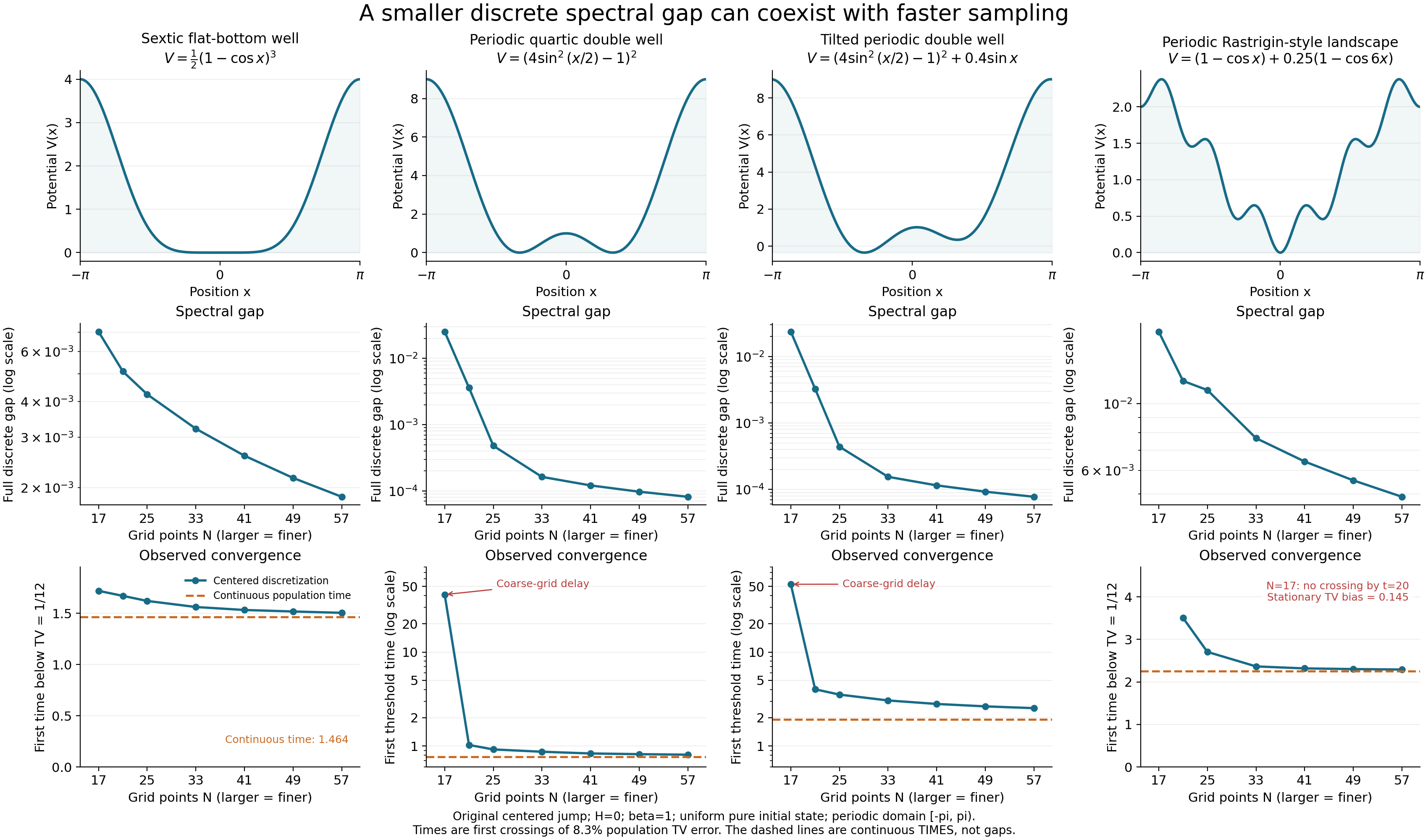}
\caption{Grid refinement for the centered difference ($H=0$, $\beta=1$, uniform pure initial state, periodic interval $[-\pi,\pi]$). Top: potentials. Middle: spectral gap of the full Lindbladian. Bottom: sampling time $T_{1/12}$, with the continuum population time dashed. For the Rastrigin-style landscape at $N=17$, the threshold is not reached by $t=20$ because the stationary bias is $0.145$.}
\label{fig:notes-gap-grid}
\end{figure}

\paragraph{Spectral gap and sampling time.}
Table~\ref{tab:notes-gap-grid} and Figure~\ref{fig:notes-gap-grid} refine the grid for the centered difference with $H=0$, $\beta=1$, and a uniform pure initial state on the periodic interval $[-\pi,\pi]$. The spectral gap of the full Lindbladian decreases under refinement, by a factor of $44$ for the periodic double well between $N=21$ and $N=57$, whereas the first time at which the measured distribution comes within total-variation distance $1/12$ of $\pi_{\beta,h}$ converges to the time of the continuum population dynamics. A spectral gap of the full dynamics therefore does not predict the sampling time, which is why our analysis works with the measured distribution, whose decay for the fitted jumps is governed by $g_h$ (Lemma~\ref{lem:chi2}).

\begin{table}[!htbp]
\centering
\caption{Spectral gaps and sampling times under grid refinement for the centered difference with $H=0$, $\beta=1$, and a uniform pure initial state. Each arrow compares $N=21$ with $N=57$ grid points. The sampling time $T_{1/12}$ is the first time at which the measured distribution is within total-variation distance $1/12$ of $\pi_{\beta,h}$; the continuum time is computed from the corresponding population dynamics.}
\label{tab:notes-gap-grid}
\small
\begin{tabular}{@{}lccc@{}}
\toprule
Landscape
& \shortstack{Full gap $\Delta_N$\\$(N=21\to57)$}
& \shortstack{Sampling time $T_{1/12}$\\$(N=21\to57)$}
& Continuum time\\
\midrule
Sextic bowl & $0.00511\to0.00186$ & $1.670\to1.504$ & $1.464$\\
Periodic quartic double well & $0.00360\to0.0000817$ & $1.028\to0.810$ & $0.767$\\
Tilted periodic double well & $0.00326\to0.0000775$ & $4.019\to2.532$ & $1.912$\\
Rastrigin-style landscape & $0.01191\to0.00490$ & $3.505\to2.291$ & $2.253$\\
\bottomrule
\end{tabular}
\end{table}

\paragraph{Dependence on the inverse temperature.}
Table~\ref{tab:notes-gap-beta} lists the large-$\beta$ behavior of the population spectral gap $\lambda(\beta)$, with $H=0$, for one-dimensional potentials. The gap stays bounded away from zero for single-well potentials with a nondegenerate minimizer, decays polynomially in $\beta$ for degenerate minimizers, and decays exponentially, at a rate set by the barrier height, for potentials with several wells. Since Theorem~\ref{thm:fitted-success} takes $\beta$ proportional to $d/\varepsilon$ up to a logarithm, for separable objective functions, whose population chain is a product of one-dimensional chains, these three classes give relaxation times $1/\lambda(\beta)$ that are independent of $d$, polynomial in $d$, and exponential in $d$, respectively.

\begin{table}[!htbp]
\centering
\caption{Large-$\beta$ behavior of the population spectral gap $\lambda(\beta)$ and of the relaxation time $\tau_{\mathrm{rel}}(\beta)=1/\lambda(\beta)$ for $H=0$. The barrier heights are $\Delta_1\approx0.117509$ and $\Delta_2\approx4.037861$.}
\label{tab:notes-gap-beta}
\small
\begin{tabular}{@{}lll@{}}
\toprule
Potential $V(x)$ & Spectral gap $\lambda(\beta)$ & Relaxation time $\tau_{\mathrm{rel}}(\beta)$\\
\midrule
\multicolumn{3}{@{}l}{\textbf{Constant relaxation time}}\\[2pt]
$x^2/2$ & $\lambda(\beta)\to0.5$ & $\Theta(1)$\\
$0.05x^2/2$ & $\lambda(\beta)\to0.025$ & $\Theta(1)$\\
$x^2/2+x^4/4$ & $\lambda(\beta)\to0.5$ & $\Theta(1)$\\
$\sqrt{x^2+0.01}-0.1$ & $\lambda(\beta)\to5$ & $\Theta(1)$\\
$1-\cos x$ & $\lambda(\beta)\to0.5$ & $\Theta(1)$\\
\midrule
\multicolumn{3}{@{}l}{\textbf{Polynomial relaxation time}}\\[2pt]
$x^4/4$ & $\Theta(\beta^{-1/2})$ & $\Theta(\beta^{1/2})$\\
$x^6/6$ & $\Theta(\beta^{-2/3})$ & $\Theta(\beta^{2/3})$\\
$0$ & $\Theta(\beta^{-1})$ & $\Theta(\beta)$\\
\midrule
\multicolumn{3}{@{}l}{\textbf{Exponential relaxation time}}\\[2pt]
$(x^2-1)^2/4$ & $\Theta(e^{-\beta/4})$ & $\Theta(e^{\beta/4})$\\
$(x^2-1)^2/4+0.15x$ & $\Theta(e^{-\Delta_1\beta})$ & $\Theta(e^{\Delta_1\beta})$\\
$5x^4-10x^2+x$ & $\Theta(e^{-\Delta_2\beta})$ & $\Theta(e^{\Delta_2\beta})$\\
$1-\cos(2x)$ ($2\pi$-periodic domain) & $\Theta(e^{-2\beta})$ & $\Theta(e^{2\beta})$\\
$1-\cos(2x)+0.3(1-\cos x)$ & $\Theta(e^{-1.71125\beta})$ & $\Theta(e^{1.71125\beta})$\\
$x^2(x^2-1)^2+0.04x$ & $\Theta(e^{-c\beta})$, $c>0$ & $\Theta(e^{c\beta})$\\
\bottomrule
\end{tabular}
\end{table}

\subsection{Gibbs relaxation and metastability}
\label{sec:notes-metastability}
The initialization experiments contrast a parabolic potential with the tilted double well
\begin{align}
    V(x)=5x^4-10x^2+x.
\end{align}
The parabolic runs approach the Gibbs density from the tested initial states. In the double well, the position distribution quickly approaches the Gibbs distribution when the system starts in the lower left well. For a uniform initial state, two distinct peaks emerge and persist over short observation times.

For the longer study, we use the centered difference, $H=0$, $\beta=5$, $N=128$ on $[-2,2]$, and a uniform initial state. The vectorized generator has dimension $16384\times16384$. Its smallest nonzero decay rate is $\gamma=2.2648\times10^{-9}$, corresponding to the characteristic time $\gamma^{-1}\simeq4.42\times10^8$. Long-time evolution is computed with backward Euler on the vectorized system.

\begin{table}[!htbp]
\centering
\caption{No-Hamiltonian double-well relaxation from the uniform initial state, at $\beta=5$ and $N=128$, with the centered difference. The second row measures mass in the lower left well.}
\label{tab:notes-longtime}
\small
\begin{tabular}{@{}lrrrrrrr@{}}
\toprule
$t$ & $1$ & $10^2$ & $10^8$ & $5\times10^8$ & $10^9$ & $2\times10^9$ & $5\times10^9$\\
\midrule
$\mathrm{TV}(p_t,\pi_\beta)$ & 0.4997 & 0.4997 & 0.3642 & 0.1408 & 0.0454 & 0.0110 & 0.00938\\
$\Pr(X_t<-0.5)$ & 0.500 & 0.500 & 0.636 & 0.859 & 0.955 & 0.995 & 0.99988\\
\bottomrule
\end{tabular}

\end{table}

\begin{figure}[!htbp]
\centering
\includegraphics[width=\linewidth]{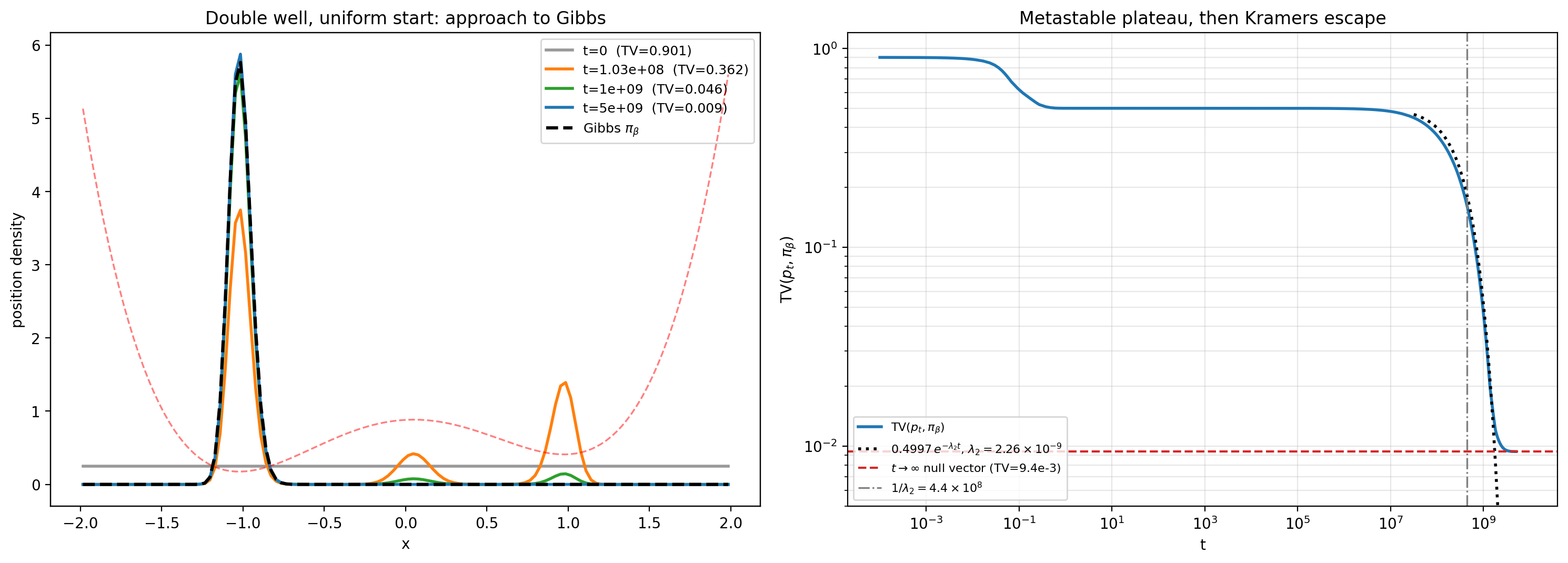}
\caption{Long-time double-well diagnostic. Left: position densities and the Gibbs reference. Right: rapid initial relaxation, a long metastable plateau, and eventual transfer toward the global well. The figure illustrates metastability; it is not a proof of convergence or a spatial-error certificate.}
\label{fig:notes-metastability}
\end{figure}

At $t=1$ and $100$, the total-variation distance remains $0.4997$, with approximately half the mass in each well. By $t=10^9$, it decreases to $0.0454$; at $5\times10^9$, it is $0.00938$, with left-well mass $0.99988$. Thus short-time failure to approach the Gibbs distribution can reflect very slow transport rather than the absence of eventual relaxation. These observations illustrate the metastability discussed in Section~\ref{sec:intro-overview}: on this landscape, the population gap is exponentially small in $\beta$.

\subsection{Hamiltonian assistance: stationary bias and scheduling}
\label{sec:notes-scheduling}
\paragraph{Mass sweep.}
We first vary the mass $m$ in $H_m=-\Delta_h/(2m)+V_h$, with $\beta=5$, $N=192$, the domain $[-2,2]$, and the centered difference, and compare $m\in[1,16]$ with the dynamics without Hamiltonian. The stationary state is obtained from a null eigenvector of the vectorized Liouvillian, and the reported gap from its nearest nonzero eigenvalue. These are spectral calculations rather than time-to-success measurements.

\begin{table}[!htbp]
\centering
\caption{Stationary mass sweep. Lower mass increases the kinetic term and the reported gap, while reducing the stationary probability near the global minimum.}
\label{tab:notes-mass}
\small
\begin{tabular}{@{}lrrrrr@{}}
\toprule
Hamiltonian & Gap & $P_{0.3}$ & $P_{0.1}$ & Mean gap & Purity\\
\midrule
$H=0$ & $2.10\times10^{-9}$ & 0.9998 & 0.872 & 0.100 & 1.000\\
$m=16$ & $5.61\times10^{-9}$ & 0.9995 & 0.862 & 0.107 & 0.998\\
$m=8$ & $3.31\times10^{-7}$ & 0.9950 & 0.829 & 0.139 & 0.930\\
$m=4$ & $8.53\times10^{-4}$ & 0.9053 & 0.660 & 0.374 & 0.650\\
$m=2$ & $1.39\times10^{-1}$ & 0.5585 & 0.299 & 1.405 & 0.260\\
$m=1$ & $1.148$ & 0.3353 & 0.140 & 2.475 & 0.147\\
\bottomrule
\end{tabular}

\end{table}

The gap rises from $2.10\times10^{-9}$ without Hamiltonian to $1.148$ at $m=1$, but $P_{0.1}$ falls from $0.872$ to $0.140$ and the purity from $1$ to $0.147$. This demonstrates a speed--accuracy trade-off in the tested finite model.

\paragraph{Comparison of Hamiltonian schedules.}
This experiment uses $\beta=5$, $m=1$, $N=192$, and a normalized Gaussian initial wave packet of width $0.15$ centered at the higher local minimizer $x_{\mathrm R}\approx0.974$; the global minimizer is $x^\star\approx-1.024$. All protocols run for $T=1020$. The decreasing schedule holds $a=1$ for $10$ time units, decreases $a$ to $0$ along a cosine over $1000$ units, and ends with $10$ units without Hamiltonian; the fixed-then-off control holds $a=510/1010$ until $t=1010$; and the sudden quench holds $a=1$ until $t=510$. The three assisted protocols therefore have the same integrated Hamiltonian strength $\int_0^Ta(t)\,\mathrm dt=510$. Because the run starts in the higher well and $T\ll\gamma^{-1}$, the purely dissipative evolution stays in that well, which explains its small success probability.

\begin{table}[!htbp]
\centering
\caption{Controlled scheduling experiment: identical final time $T=1020$, initial state, and numerical time step. The three assisted protocols also have equal integrated Hamiltonian strength. The fixed-then-off control is not a persistent constant Hamiltonian over the entire run.}
\label{tab:notes-controlled}
\small
\begin{tabular}{@{}lrr@{}}
\toprule
Protocol & $\int_0^T a(t)\,dt$ & Final $P_{0.1}$\\
\midrule
Cosine removal & 510 & 0.739866\\
Fixed-then-off & 510 & 0.535422\\
Sudden quench & 510 & 0.448567\\
No Hamiltonian & 0 & $2.96\times10^{-6}$\\
Uniform reference & --- & 0.050000\\
No-H equilibrium reference & --- & 0.853290\\
\bottomrule
\end{tabular}

\end{table}

\begin{figure}[!htbp]
\centering
\includegraphics[width=\linewidth]{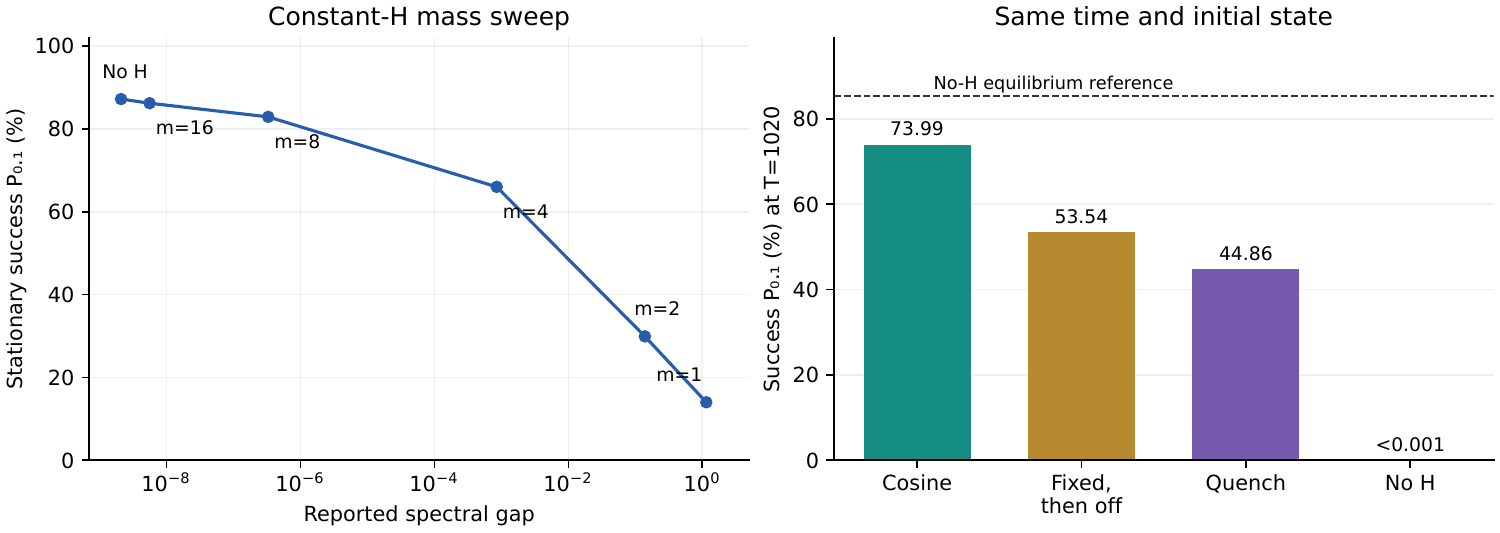}
\caption{Two Hamiltonian experiments. Left: stationary success versus the reported gap in the mass sweep. Right: the scheduling comparison at $T=1020$, including the reference without Hamiltonian. The three assisted bars have equal integrated Hamiltonian strength.}
\label{fig:notes-H-summary}
\end{figure}

\begin{table}[!htbp]
\centering
\caption{Schedule shortening, with the forward fitted jump. Success is $P_{0.1}$ in percent, and the schedule names denote the variants tested. This is a duration--accuracy comparison, not an equal-time comparison between rows.}
\label{tab:notes-shortening}
\small
\begin{tabular}{@{}llrrrr@{}}
\toprule
Landscape & Schedule & $T$ & $P_{0.1}$ (\%) & Mean gap & $A_1$\\
\midrule
Tilted double well & Original linear & 1020 & 84.752 & 0.1108 & 510\\
 & Start 0.5 & 510 & 84.755 & 0.1107 & 125\\
 & Start 0.3 & 310 & 83.089 & 0.1499 & 45\\
 & Short linear & 110 & 81.536 & 0.1863 & 50\\
Schwefel (rescaled) & Original linear & 1020 & 69.625 & 0.4679 & 510\\
 & Start 0.5 & 510 & 69.631 & 0.4677 & 125\\
 & Start 0.3 & 310 & 69.633 & 0.4677 & 45\\
 & Short linear & 110 & 69.663 & 0.4791 & 15\\
\bottomrule
\end{tabular}

\end{table}

\subsection{Mini-batch robustness}
\label{sec:notes-minibatch}
We use $V$ in the finite-sum form $V=n^{-1}\sum_iV_i$ with
\begin{align}
     V_i(x)=-a_ix^2+b_ix^4+c_ix,
 \qquad \frac1n\sum_i(a_i,b_i,c_i)=(10,5,1),
\end{align}
where the $n=64$ component coefficients have relative spread $0.003$ around their mean, and we take $N=64$, $\beta=1$, and the centered difference. The rapid-resampling averaged generator is
\begin{align}
     \overline{\mathcal L}_B=\mathcal D_L+q_B\frac1n\sum_i\mathcal D_{K_i},
 \qquad q_B=\frac{n-B}{B(n-1)},
\end{align}
with $K_i=\frac{\sqrt\beta}{2}(V_i'-V')(X)$; see Lemma~\ref{lem:cd-minibatch-generator} in Appendix~\ref{app:centered}. We test the batch sizes $1$, $2$, $4$, $8$, $16$, $24$, $32$, $48$, $56$, $60$, and $64$. Across them, the stationary trace distance $\frac12\|\rho_{B,*}-\rho_*\|_1$ scales as $q_B^{0.9988}$, in line with the dependence on $q_B$ in Theorem~\ref{thm:cd-stationary-response} for the centered difference and in Theorem~\ref{thm:minibatch-error} for the fitted jumps. Table~\ref{tab:notes-minibatch} reports the event-specific comparison for $B=1$, where $q_1=1$.

\begin{table}[!htbp]
\centering
\caption{Mini-batch comparison at $B=1$ for the centered difference. All entries are probabilities or absolute probability differences, not percentages. The reference is the full-batch stationary state of the grid model, and the bound $q_1C_1$ is that of Theorem~\ref{thm:cd-stationary-response}.}
\label{tab:notes-minibatch}
\begin{tabular}{@{}lr@{}}
\toprule
Quantity & Value\\\midrule
Full-batch success $p_{\mathrm{full},*}$ & $0.759775$\\
Batch-one success $p_{1,*}$ & $0.752378$\\
Measured absolute change & $0.007396$\\
Numerically evaluated bound $q_1C_1$ & $0.01824$\\
\bottomrule
\end{tabular}
\end{table}

\subsection{Comparison across optimization landscapes}
\label{sec:notes-benchmarks}
We compare cosine and linear removal of the Hamiltonian with QHD, gradient-QHD, and SQHD on eight landscapes, four of which are two-dimensional and separable; for those, the success region is a union of disks. We use $\beta=5$ and the forward fitted jump, with dissipation on throughout. The Hamiltonian is held at full strength for ten time units, decreased to zero along a linear or a cosine profile over $R\in\{100,300,1000\}$ units, and removed for the final ten units. Every method starts from the uniform pure state, except on the double well, where every method starts from the right-well Gaussian described above. Each QHD-family method uses $4{,}000$ updates with step sizes $\eta\in\{0.005,0.01,0.02\}$, and SQHD uses $64$ trajectories for selection and $256$ fresh trajectories for evaluation. For each landscape and method, the setting with the largest $P_{0.1}$ on the primary grid is evaluated on the finer grid. The selected runs have different durations, so these comparisons are neither equal-time nor equal-cost.

\begin{table}[!htbp]
\centering
\caption{Finer-grid success $P_{0.1}$ (percent). Each column uses its selected setting and duration. Small differences between cosine and linear removal are not established as resolved rankings.}
\label{tab:notes-eight-success}
\small
\begin{tabular}{@{}lrrrrr@{}}
\toprule
Landscape & Cosine & Linear & QHD & Gradient-QHD & SQHD\\
\midrule
Tilted double well & 84.60 & 84.75 & 65.03 & 25.00 & 69.27\\
Styblinski--Tang & 28.35 & 28.51 & 21.78 & 31.77 & 22.98\\
Michalewicz & 23.44 & 20.44 & 18.43 & 34.70 & 22.28\\
Cube--Wave & 34.96 & 34.94 & 77.86 & 97.92 & 86.33\\
Rastrigin & 4.06 & 4.08 & 4.81 & 0.66 & 6.33\\
Schwefel (rescaled) & 69.64 & 69.63 & 31.77 & 40.22 & 33.41\\
Quadratic & 24.81 & 24.81 & 97.27 & 99.89 & 99.21\\
Absolute value & 30.40 & 30.61 & 82.00 & 99.01 & 81.64\\
\bottomrule
\end{tabular}

\end{table}
\begin{table}[!htbp]
\centering
\caption{Mean objective gap for the same runs as Table~\ref{tab:notes-eight-success}. Runs are selected for success, without retuning for mean gap. Objective scales differ between landscapes.}
\label{tab:notes-eight-gap}
\small
\begin{tabular}{@{}lrrrrr@{}}
\toprule
Landscape & Cosine & Linear & QHD & Gradient-QHD & SQHD\\
\midrule
Tilted double well & 0.1144 & 0.1108 & 0.6917 & 5.7910 & 0.6114\\
Styblinski--Tang & 0.3119 & 0.2803 & 5.7634 & 4.9530 & 5.4736\\
Michalewicz & 0.7816 & 0.8405 & 0.9165 & 0.6272 & 0.8403\\
Cube--Wave & 0.2455 & 0.2459 & 0.2406 & 0.0205 & 0.1477\\
Rastrigin & 4.2333 & 4.2178 & 4.6645 & 24.5474 & 4.0849\\
Schwefel (rescaled) & 0.4685 & 0.4679 & 1.5709 & 1.3106 & 1.5318\\
Quadratic & 0.1002 & 0.1003 & 0.0013 & 0.0007 & 0.0007\\
Absolute value & 0.4076 & 0.4032 & 0.0626 & 0.0180 & 0.0648\\
\bottomrule
\end{tabular}

\end{table}
The decreasing schedules have the largest success point estimates on the double well and Schwefel, gradient-QHD on five landscapes, and SQHD on Rastrigin.

\subsection{Early stopping under a resource proxy}
\label{sec:notes-earlystop}
If a run that succeeds with probability $p$ costs $C$ per attempt and success can be recognized, the number of attempts until the first success is geometric, so the expected cost is $C/p$. We use the per-attempt resource proxy
\begin{align}
    \widehat C(t)=1+8S(t),
    \qquad
    S(t)=F\int_0^ta(s)\,\mathrm ds+\frac{4t}{\beta h^2},
    \qquad
    F=\frac12\Big(\max_xV(x)-\min_xV(x)\Big),
\end{align}
which counts block-encoding queries in the interaction picture of the kinetic term and omits logarithmic factors. Here $F$ normalizes the shifted potential, and $4/(\beta h^2)=\frac12\alpha_L^2$ with $\alpha_L=2\sqrt2/(\sqrt\beta h)$, the norm bound of Lemma~\ref{lem:fitted-properties}(ii) in one dimension. For a run of length $T$, we choose $\tau$ as the earliest recorded time at which the success probability reaches about $10\%$ and report the reduction factor
\begin{align}
    G_{\mathrm{exp}}=\frac{\widehat C(T)/p(T)}{\widehat C(\tau)/p(\tau)}.
\end{align}
The probabilities are computed from the density matrix and carry no sampling error, but $\tau$ is selected after the fact from the computed success curve, and grid and time-step errors are not quantified.

\begin{table}[!htbp]
\centering
\caption{Selected refined records from the later landscape screen. Success is in percent. Only the Lindblad final time is recorded in this table, so it is not an equal-time comparison.}
\label{tab:notes-refined}
\small
\begin{tabular}{@{}lrrrrr@{}}
\toprule
Landscape & $N$ & Lindblad $T$ & Lindblad & QHD & Gradient-QHD\\
\midrule
Needle on a plateau & 384 & 50 & 99.82 & 45.29 & 70.94\\
Ackley (rescaled 1D) & 384 & 110 & 99.53 & 74.77 & 95.51\\
Narrow deep / broad shallow & 512 & 20 & 82.60 & 33.34 & 50.45\\
\bottomrule
\end{tabular}

\end{table}

\begin{table}[!htbp]
\centering
\caption{Early-stopping postprocessing. Success columns are percentages. The reduction compares the original endpoint with a prefix using $\widehat C/p$, not with another algorithm. The narrow-deep row uses its own recorded $74.29\%$ endpoint and is not the $82.60\%$ refined record in Table~\ref{tab:notes-refined}.}
\label{tab:notes-earlystop}
\small
\begin{tabular}{@{}lrrrrr@{}}
\toprule
Landscape & $T$ & $p(T)$ (\%) & $\tau$ & $p(\tau)$ (\%) & $G_{\mathrm{exp}}$\\
\midrule
Needle on a plateau & 50 & 99.82 & 0.007685 & 10.040 & 653$\times$\\
Ackley (rescaled 1D) & 110 & 99.53 & 0.13991 & 10.036 & 79.3$\times$\\
Tilted double well & 110 & 81.54 & 0.32614 & 11.135 & 45.9$\times$\\
Schwefel (rescaled) & 110 & 69.66 & 0.011045 & 10.342 & 1469$\times$\\
Narrow deep / broad shallow & 20 & 74.29 & 0.002589 & 7.673 & 792$\times$\\
\bottomrule
\end{tabular}

\end{table}

\section{Discussion and Conclusion}
\label{sec:discussion}
We introduced quantum Lindbladian descent, which combines an initial Hamiltonian contribution with a final stage of purely dissipative evolution. For every objective function, the Gibbs-fitted jump operators make the pure state encoding the grid Gibbs distribution an exact stationary state of the dissipative dynamics.

\paragraph{What is proved.}
Pairing each fitted jump operator with its shifted copy closes the population dynamics: the measured distribution evolves as a reversible Markov chain whose generator is similar to $-\frac12K_h$ (Lemmas~\ref{lem:population} and~\ref{lem:reversible}). Its gap $g_h/2$ has an explicit lower bound (Proposition~\ref{prop:gap}), which yields the success guarantee of Theorem~\ref{thm:fitted-success} without any spectral-gap assumption, and the guarantee persists after an arbitrary Hamiltonian stage (Corollary~\ref{cor:any-schedule}). Mini-batches change the finite-time evolution by at most $0.53\,\beta Tq_B\Gamma_V^2$ (Theorem~\ref{thm:minibatch-error}). The dissipative stage can be simulated with $O(1+dT/(\beta h^2))$ queries to exact or mini-batch function values and with $\widetilde O[(1+dT/(\beta h^2))(1+\beta hG_s)]$ queries to noisy function values (Theorems~\ref{thm:exact-queries}, \ref{thm:minibatch-queries}, and~\ref{thm:noisy-queries}). The direct centered-difference discretization, by contrast, can remain biased under arbitrary refinement (Proposition~\ref{prop:centered-bias}).

\paragraph{Limitations.}
The evolution time is governed by $g_h$, and the explicit bound~\eqref{eq:gap-bound} is exponential in $\beta\Delta_V$. On landscapes with barriers, $g_h$ is exponentially small in $\beta$, and hence in $d$, as is the spectral gap of the Langevin diffusion, so the dissipative stage provides a guarantee but no speedup. The benefit of the Hamiltonian stage is supported only numerically, in one and two dimensions, and we do not analyze its circuit cost. The mini-batch condition $B\geq13\beta T\Gamma_V^2$ grows with $T$. The noisy bound requires uniformly Lipschitz stochastic function values, a stronger assumption than the variance bound that suffices for the centered-difference construction, and its overhead factor is of order $\sqrt d$ at our parameters. Finally, some of the experiments of Section~\ref{sec:numerical-experiments-notes} use the centered or the unpaired forward discretization rather than the paired fitted jumps analyzed here.

\paragraph{Open problems.}
First, a lower bound on $g_h$ in terms of barrier heights rather than the range of $V$, in the spirit of Eyring--Kramers estimates for the Langevin diffusion~\cite{bovier2005metastability}, would make the evolution time reflect the landscape. Second, Hamiltonians that have $\psi_{\beta,h}$ as an eigenvector, and therefore preserve stationarity, may accelerate convergence. Third, a two-timescale analysis that tracks only the probabilities of the wells after fast local relaxation could show when the Hamiltonian stage provably shortens the time to success. Fourth, a noisy-oracle bound for the fitted operators under a variance assumption, and a mini-batch analysis whose batch-size condition does not grow with $T$, would strengthen the stochastic results.

\clearpage
\bibliographystyle{alpha}
\bibliography{references}

\appendix
\section{Analysis of the Centered-Difference Discretization}
\label{app:centered}
This appendix analyzes the centered-difference jump operators~\eqref{eq:centered-jump}. We use the results for comparison in Sections~\ref{sec:minibatch} and~\ref{sec:implementation} and for the mini-batch experiment of Section~\ref{sec:notes-minibatch}. They compare finite-time and stationary evolutions and bound implementation costs; they contain no convergence guarantee, which fails in general by Proposition~\ref{prop:centered-bias}. We write the full-batch generator as \(\mathcal L:=\mathcal D_L\) for the centered-difference jump \(L\) in one dimension; in \(d\) dimensions, the same arguments apply to each coordinate.

\subsection{Mini-batch generator and stationary response}
\label{app:cd-minibatch}
\paragraph{Mini-batch gradients.}
Throughout this subsection, \(\beta\) is fixed and \(H=0\).
We first define the finite-sum objectives as
\begin{align}
V(x)=\frac1n\sum_{i=1}^{n}V_i(x),
\qquad n\ge2,
\end{align}
where each component function is differentiable.
Evaluating the full gradient requires averaging all component gradients. We ask whether the Lindblad optimizer achieves approximately the same success probability when it uses a small random mini-batch in place of the full gradient.
Now suppose \(S\subseteq\{1,\ldots,n\}\) is sampled uniformly without replacement, with \(|S|=B\) and \(1\le B\le n\). Define
\begin{align}
    V'_S(X):=\frac1B\sum_{i\in S}V_i'(X).
\end{align}
Here \(V_i'(X)\) is the diagonal matrix containing the gradient values at the grid points. These minibatch objectives are unbiased
\begin{align}
\mathbb E_S[V'_S(X)]=V'(X).
\end{align}
Write the centered component deviations as
\begin{align}
    A_i=V_i'(X)-V'(X),
\qquad
\frac1n\sum_iA_i=0,
\end{align}
and the minibatch gradient error as
\begin{align}
    \Delta_S
=
V'_S(X)-V'(X)
=
\frac1B\sum_{i\in S}A_i.
\end{align}
Then
\begin{align}
    \mathbb E_S[\Delta_S]=0.
\end{align}
Minibatching leaves the differential operator $\partial_x$
unchanged and replaces only the gradient-dependent
multiplication term. The resulting jump operator is
\begin{align}
    L_S
    &=
    \frac{1}{\sqrt{\beta}}\partial_x
    +\frac{\sqrt{\beta}}{2}V'_S(X)
    =L+K_S,
    \qquad
    K_S:=\frac{\sqrt{\beta}}{2}\Delta_S.
\end{align}
Since $\mathbb E_S[\Delta_S]=0$, the jump perturbation
also satisfies $\mathbb E_S[K_S]=0$. This decomposition
isolates the stochastic contribution that we analyze
in the averaged dissipator.
We also define the following notation for following analysis,
\begin{align}
    \mathcal L:=\mathcal D_L,
\qquad
\mathcal L_S:=\mathcal D_{L_S},
\qquad
\overline{\mathcal L}_B
:=
\mathbb E_S[\mathcal L_S].
\end{align}
Although the minibatch gradient is unbiased, but both exponentiation and the dissipator are nonlinear in the gradient \(\mathbb E_S[e^{-iaV'_S(X)}]
\neq
e^{-iaV'(X)}\), the next subsection characterizes the difference between \(\overline{\mathcal L}_B\) and \(\mathcal L\).

\paragraph{Averaged generator.}
The following lemma gives the difference between \(\overline{\mathcal L}_B\) and \(\mathcal L\) explicitly.
\begin{lemma}
\label{lem:cd-minibatch-generator}
    Define
\begin{align}
    q_B=\frac{n-B}{B(n-1)},
\end{align}
with \(A_i\) and \(\overline{\mathcal L}_B\) defined in previous subsection, we have
\begin{align}
\overline{\mathcal L}_B
:=
\mathbb E_S[\mathcal D_{L_S}]
=
\mathcal L+q_B\mathcal R_0,
\end{align}
where
\begin{align}
    \mathcal R_0
=
\frac{\beta}{4n}\sum_{i=1}^n\mathcal D_{A_i}.
\end{align}
\end{lemma}
\begin{proof}
        For sampling without replacement,
    \begin{align}
        \Pr(i\in S)=\frac Bn,
\qquad
\Pr(i,j\in S)
=
\frac{B(B-1)}{n(n-1)}
\quad(i\neq j).
    \end{align}
Because \(\sum_iA_i=0\), for any matrix \(Y\),
\begin{align}
    \sum_{i\neq j}A_iYA_j=-\sum_iA_iYA_i.
\end{align}
Then
\begin{align}
    \mathbb E_S[\Delta_SY\Delta_S]
    &=\frac1{B^2}
\left[
\mathbb E_S\sum_{i\in S}A_iYA_i
+
\mathbb E_S\sum_{\substack{i,j\in S\\i\neq j}}A_iYA_j
\right].\\
&=
\frac1{B^2}
\left[
\frac Bn\sum_iA_iYA_i
+
\frac{B(B-1)}{n(n-1)}
\sum_{i\neq j}A_iYA_j
\right]\\
&=
\frac{q_B}{n}\sum_iA_iYA_i.
\end{align}
setting \(Y=I\) gives
\begin{align}
    \mathbb E_S[\Delta_S^2]
=\frac{q_B}{n}\sum_iA_i^2.
\end{align}
Now average the whole dissipator:
\begin{align}
    \mathbb E_S[\mathcal D_{\Delta_S}(\rho)]
&=
\mathbb E_S[\Delta_S\rho\Delta_S]
-\frac12
\left(
\mathbb E_S[\Delta_S^2]\rho
+
\rho\,\mathbb E_S[\Delta_S^2]
\right).
\end{align}
Substitute the two identities:
\begin{align}
    \mathbb E_S[\mathcal D_{\Delta_S}(\rho)]
&=
\frac{q_B}{n}\sum_i A_i\rho A_i
-
\frac12\frac{q_B}{n}
\sum_i
\left(
A_i^2\rho+\rho A_i^2
\right).\\
&= 
\frac{q_B}{n}
\sum_i
\left[
A_i\rho A_i
-\frac12
\left(A_i^2\rho+\rho A_i^2\right)
\right].
\end{align}
So
\begin{align}
    \mathbb E_S[\mathcal D_{\Delta_S}]
=
\frac{q_B}{n}\sum_i\mathcal D_{A_i}.
\end{align}
Now
\begin{align}
    \mathcal D_{L+K_S}(\rho)
={}&
\underbrace{
L\rho L^\dagger
-\frac12\{L^\dagger L,\rho\}
}_{\mathcal D_L(\rho)}
\\
&+
\underbrace{
L\rho K_S^\dagger
+
K_S\rho L^\dagger
-
\frac12
\{
L^\dagger K_S+K_S^\dagger L,\rho
\}
}_{\mathcal C_{L,K_S}(\rho)}
\\
&+
\underbrace{
K_S\rho K_S^\dagger
-\frac12
\{K_S^\dagger K_S,\rho\}
}_{\mathcal D_{K_S}(\rho)}.
\end{align}
Now take expectation over the random minibatch \(S\), for the second group:
\begin{align}
    \mathbb E_S[
\mathcal C_{L,K_S}(\rho)
].
\end{align}
Expanding,
\begin{align}
    \mathbb E_S[
\mathcal C_{L,K_S}(\rho)
]
&=
L\rho\,\mathbb E_S[K_S^\dagger]
+
\mathbb E_S[K_S]\rho L^\dagger -
\frac12
\left\{
L^\dagger\mathbb E_S[K_S]
+
\mathbb E_S[K_S^\dagger]L,
\rho
\right\}.\\
& = 0.
\end{align}
Therefore,
\begin{align}
\mathbb E_S[
\mathcal D_{L_S}
]
=
\mathcal D_L
+
\mathbb E_S[
\mathcal D_{K_S}
].
\end{align}
Recall
\begin{align}
    K_S
=
\frac{\sqrt\beta}{2}\Delta_S.
\end{align}
One can notice that for all $A$, one has
\begin{align}
\mathcal D_{cA}
=
|c|^2\mathcal D_A.
\end{align}
Therefore
\begin{align}
    \mathcal D_{K_S}
=
\frac{\beta}{4}
\mathcal D_{\Delta_S}.
\end{align}
Combining all, we have
\begin{align}
    \mathbb E_S[\mathcal D_{L_S}]
&=
\mathcal D_L+\mathbb E_S[\mathcal D_{K_S}]\\
&=
\mathcal D_L+\frac{\beta}{4}\mathbb E_S[\mathcal D_{\Delta_S}]\\
&=\mathcal L + \frac{\beta}{4} \frac{q_B}{n}\sum_i\mathcal D_{A_i}\\
&=
\mathcal L+q_B\mathcal R_0.
\end{align}
\end{proof}
Here the Lindblad dissipator generated by an operator \(A\) is
\begin{align}
    \mathcal D_A(\rho)
=
A\rho A^\dagger
-\frac12\left(A^\dagger A\,\rho+\rho\,A^\dagger A\right)
=
A\rho A^\dagger-\frac12\{A^\dagger A,\rho\}.
\end{align}
Especially, for our case each
\(
    A_i=V_i'(X)-V'(X)
\)
is diagonal and Hermitian, so \(A_i^\dagger=A_i\). Therefore,
\begin{align}
    \mathcal D_{A_i}(\rho)
=
A_i\rho A_i
-\frac12\left(A_i^2\rho+\rho A_i^2\right)=
-\frac12[A_i,[A_i,\rho]].
\end{align}
This explains the dephasing effect of this dynamics. By looking at entry-wise change, write \(A_i=\operatorname{diag}(a_{i1},\ldots,a_{iN})\). Then
\begin{align}
    [\mathcal D_{A_i}(\rho)]_{k\ell}
=-\frac12(a_{ik}-a_{i\ell})^2\rho_{k\ell}.
\end{align}
Therefore, for diagonal entries, where \(k = l\), the correction is 0; for off-diagonal entries, coherences are damped whenever \(a_{ik} \neq a_{i\ell}\).

\paragraph{Stationary response.}
Recall the success set
\begin{align}
    A_\varepsilon
:=
\{x\in\mathbb R^d:V(x)-V^\star\le\varepsilon\}.
\end{align}
Now we introduce its corresponding observable
\begin{align}
\Pi_\varepsilon
=\sum_{k:\,x_k\in A_\varepsilon}|k\rangle\langle k|.
\end{align}
Then \(\operatorname{Tr}(\Pi_\varepsilon\rho)\) is the probability of obtaining an \(\varepsilon\)-approximate minimizer. The following theorem compares the stationary success probabilities.
\begin{theorem}[Stationary response]
\label{thm:cd-stationary-response}
    Define
\begin{align}
    F_\varepsilon
=
\Pi_\varepsilon-p_{\mathrm{full},*}I.
\end{align}
Let \(h_\varepsilon\) solve
\begin{align}
    \mathcal L^\dagger h_\varepsilon
=
F_\varepsilon,
\qquad
\operatorname{Tr}(\rho_*h_\varepsilon)=0.
\end{align}
Here \(\rho_*\) is the stationary density matrix under full gradient oracle dynamics and \(p_{\mathrm{full}, *}\) is the success probability. We have 
\begin{align}
    \left|p_{B,*}-p_*\right|
    \leq
    q_B C_\varepsilon,
    \qquad
    C_\varepsilon
    :=
    \left\|
        \mathcal R_0^\dagger(h_\varepsilon)
    \right\|.
\end{align}
Here \(p_{B, *}\) is the success probability under minibatch approximate gradient.
\end{theorem}
\begin{proof}
    By the definition of \(F_{\epsilon}\),
    it is centered under the full stationary state:
\begin{align}
    \operatorname{Tr}(\rho_*F_\varepsilon)=0.
\end{align}
\(p_*\) now is 
\begin{align}
    p_* = \operatorname{Tr}(\Pi_\varepsilon\rho_*).
\end{align}
Let
\begin{align}
    \Delta\rho_B
    :=
    \rho_{B,*}-\rho_*.
\end{align}
Recall that our averaged minibatch dynamics is

\begin{align}
     \overline{\mathcal L}_B = {\mathcal L} + {q_B\mathcal R_0}, \qquad q_B=\frac{n-B}{B(n-1)}. 
\end{align}
Concretely, define each component’s gradient deviation:
\begin{align}
    A_i:=V_i'(X)-V'(X).
\end{align}
Then
\begin{align}
    \mathcal R_0(\rho) = \frac{\beta}{4n}\sum_{i=1}^n \left( A_i\rho A_i -\frac12 A_i^2\rho -\frac12\rho A_i^2 \right).
\end{align}

Like \(\mathcal L\), it is a linear map acting on matrices. Its adjoint \(\mathcal R_0^\dagger\) acts on observables.
Using the stationary-state equations
\begin{align}
    &\mathcal L(\rho_*)=0,\\
    &(\mathcal L+q_B\mathcal R_0)(\rho_{B,*})=0,
\end{align}
we obtain
\begin{align}
    \mathcal L(\Delta\rho_B)
    =
    -q_B\mathcal R_0(\rho_{B,*}).
\end{align}
Therefore,
\begin{align}
    p_{B,*}-p_*
    &=
    \Tr(F_\varepsilon\Delta\rho_B)\\
    &=
    \Tr\!\left[
        \mathcal L^\dagger(h_\varepsilon)\Delta\rho_B
    \right]\\
    &=
    \Tr\!\left[
        h_\varepsilon\mathcal L(\Delta\rho_B)
    \right]\\
    &=
    -q_B\Tr\!\left[
        \mathcal R_0^\dagger(h_\varepsilon)\rho_{B,*}
    \right].
\end{align}
Since \(\rho_{B,*}\) is a density matrix,
\begin{align}
    \left|
    \Tr\!\left[
        \mathcal R_0^\dagger(h_\varepsilon)\rho_{B,*}
    \right]
    \right|
    \leq
    \left\|
        \mathcal R_0^\dagger(h_\varepsilon)
    \right\|.
\end{align}
Hence,
\begin{align}
    \left|p_{B,*}-p_*\right|
    \leq
    q_B C_\varepsilon,
    \qquad
    C_\varepsilon
    :=
    \left\|
        \mathcal R_0^\dagger(h_\varepsilon)
    \right\|.
    \label{eq:minibatch-stationary-success-bias}
\end{align}
\end{proof}
Here \(C_\varepsilon\) is independent of \(B\) because both \(\mathcal R_0\) and \(h_\varepsilon\) are determined by the fixed full-gradient problem. We also note that the bound vanishes at \(B = n\) and scales approximately as \(1/B\) when \(B\ll n\). Also this bound controls stationary success bias. It does not establish convergence time or guarantee that the actual bias decreases monotonically with \(B\).

The generator identity used in equation~\eqref{eq:minibatch-stationary-success-bias} also gives the finite-time comparison needed for an implementation theorem, without introducing a contraction rate for the mini-batch dynamics.

\begin{proposition}[Finite-time mini-batch approximation]
\label{prop:minibatch-finite-time-approximation}
For \(i\in[n]\) and \(j\in[d]\), let
\begin{align}
    A_{i,j}
    :=
    \bigl(\partial_jV_i-\partial_jV\bigr)(X),
    \qquad
    \Gamma_V^2
    :=
    \frac1n\sum_{i=1}^n\sum_{j=1}^d\|A_{i,j}\|^2.
\end{align}
For the full-gradient generator \(\mathcal L\) and the averaged mini-batch generator
\begin{align}
    \overline{\mathcal L}_B
    =
    \mathcal L+q_B\mathcal R_0,
    \qquad
    \mathcal R_0
    =
    \frac{\beta}{4n}
    \sum_{i=1}^n\sum_{j=1}^d\mathcal D_{A_{i,j}},
\end{align}
one has, for every \(t\geq0\),
\begin{align}
    \frac12
    \left\|
        e^{t\overline{\mathcal L}_B}
        -e^{t\mathcal L}
    \right\|_\diamond
    \leq
    \frac{q_Bt\beta\Gamma_V^2}{4}.
    \label{eq:minibatch-finite-time-channel-bound}
\end{align}
\end{proposition}

\begin{proof}
For a Hermitian operator \(A\), the definition of the dissipator and submultiplicativity of the trace norm give
\begin{align}
    \|\mathcal D_A\|_\diamond
    \leq
    2\|A\|^2.
\end{align}
Consequently,
\begin{align}
    \|\mathcal R_0\|_\diamond
    \leq
    \frac{\beta\Gamma_V^2}{2}.
\end{align}
Duhamel's formula yields
\begin{align}
    e^{t\overline{\mathcal L}_B}-e^{t\mathcal L}
    =
    q_B\int_0^t
    e^{(t-s)\overline{\mathcal L}_B}
    \mathcal R_0
    e^{s\mathcal L}\,\mathrm ds.
\end{align}
Both surrounding evolution maps are quantum channels and therefore have diamond norm one. Taking diamond norms and using the preceding bound proves~\eqref{eq:minibatch-finite-time-channel-bound}.
\end{proof}

\subsection{Block encoding and simulation}
\label{app:cd-implementation}
\paragraph{Centered-difference operators.}
We fix the grid, the boundary condition, and the spatial spacing:
function domain length \(\ell\), grid size and existing periodic midpoint grid,
\begin{align}
    \ell=x_{\max}-x_{\min},\qquad h=\frac{\ell}{N},
\end{align}
\begin{align}
    x_k=x_{\min}+\left(k+\frac12\right)h,
\qquad k=0,\ldots,N-1,
\end{align}
and
\begin{align}
    \mathcal G_h=\{x_0,\ldots,x_{N-1}\}.
\end{align}
Here \(N\) is the number of grid points, while \(h\) is the spatial spacing.
Also we use periodic indexing, so indices wrap modulo \(N\). Define
\begin{align}
    (D_h\psi)_k
=\frac{\psi_{k+1}-\psi_{k-1}}{2h}.
\end{align}
Based on these, we define the objective function and gradient as
\begin{align}
V_h=\operatorname{diag}\bigl(V(x_0),\ldots,V(x_{N-1})\bigr), \qquad
G_h=\operatorname{diag}\bigl(V'(x_0),\ldots,V'(x_{N-1})\bigr).
\end{align}
And further the jump operator as
\begin{align}
   L_h=\frac1{\sqrt\beta}D_h+\frac{\sqrt\beta}{2}G_h.
\end{align}
For \(d\) dimensions, we define multidimensional grid as
\begin{align}
    \mathcal G_h^{(d)}=\underbrace{\mathcal G_h\times\cdots\times\mathcal G_h}_{d\text{ factors}}.
\end{align}
A grid point is now a vector
\begin{align}
    \mathbf x_{\mathbf k}=(x_{k_1},\ldots,x_{k_d}).
\end{align}
Differentiation along coordinate \(j\) now becomes
\begin{align}
    (D_{j,h}\psi)_{\mathbf k}
=
\frac{\psi_{\mathbf k+\mathbf e_j}-\psi_{\mathbf k-\mathbf e_j}}{2h},
\end{align}
where \(\mathbf e_j\) changes only the \(j\)-th index. Each index wraps modulo \(N\).
The potential on that grid is now
\begin{align}
    V_h=\operatorname{diag}_{\mathbf x\in\mathcal G_h^{(d)}}V(\mathbf x).
\end{align}
Now given the definition of these grid and boundary condition and spatial spacing, now we can define
\begin{align}
G_{j,h}
:=\operatorname{diag}_{x\in\mathcal G_h}\bigl(\partial_jV(x)\bigr),
\qquad
L_{j,h}
:=\frac{D_{j,h}}{\sqrt\beta}
+\frac{\sqrt\beta}{2}G_{j,h}.
\end{align}
Our target evolution is now
\begin{align}
    \mathcal L_{h,t}(\rho)
=
-i[H_h(t),\rho]
+\sum_j\mathcal D_{L_{j,h}}(\rho),
\qquad
H_h(t)=a(t)(K^{\mathrm{kin}}_h+V_h).
\end{align}
Here
\begin{align}
    K^{\mathrm{kin}}_h=-\frac{1}{2m}\Delta_h^{\mathrm{disc}},
\end{align}
where \(\Delta_h^{\mathrm{disc}}\) is the standard discrete Laplacian. In one dimension,
\begin{align}
    (\Delta_h^{\mathrm{disc}}\psi)_k
=\frac{\psi_{k+1}-2\psi_k+\psi_{k-1}}{h^2}.
\end{align}
Let \(\mathcal E_{T,h}\) denote the channel generated by this equation over time \(T\):
\begin{align}
    \rho_h(T)=\mathcal E_{T,h}(\rho_0).
\end{align}
This is the finite-time evolution of the chosen grid model. In this section we are focusing on the implementation, which is a separate question from how close our final state is to Gibbs state. 
During implementation, an important operator relating to gradient oracle is gradient-phase operator:
\begin{align}
    P_{j,h}(s)=e^{-isG_{j,h}},
\end{align}
whose action is
\begin{align}
    P_{j,h}(s)|x\rangle
=e^{-is\partial_jV(x)}|x\rangle.
\end{align}
Next, we block-encode the jump operator using this phase operator; its realization with noisy oracles is discussed in Appendix~\ref{app:cd-noisy}.
The target is the exact full-gradient evolution on the chosen grid, run for time \(T\) from the same initial state \(\rho_0\), and our implementation goal is
\begin{align}
\frac12
\left\|
\widetilde{\mathcal E}_{T,h}(\rho_0)
-
\mathcal E_{T,h}(\rho_0)
\right\|_1
\le \eta_{\mathrm{impl}}
\end{align}
for every allowed input state. Here \(\mathcal E_{T,h}(\rho_0)\) is the mathematically exact solution of our discrete Lindblad equation, using exact gradient values and 
\(\widetilde{\mathcal E}_{T,h}(\rho_0)\) is the output produced by the quantum implementation, which uses approximate simulation and approximate oracle operations. This is an implementation guarantee to be established later.

\paragraph{Block encoding and simulation.}
We now assemble the phase operators into an approximation of the evolution.

We start with \(H = 0\) and one dimensional case. For higher dimension, it is a linear combination of multiple one dimensional solution. 

Now we assume \(V\) is \(M\)-smooth on \(\Omega=[x_{\min},x_{\max}]\) and the interval contains \(x_*\) satisfying \(V'(x_*)=0\). 
Then 
\begin{align}
    |V'(x)|
=|V'(x)-V'(x_*)|
\le M|x-x_*|
\le M\ell,
\end{align}
so
\begin{align}
    \|G_h\|\le M\ell.
\end{align}
Define the two scales
\begin{align}
    \alpha_D:=\frac1{\sqrt\beta h},
\qquad
\alpha_G:=\frac{\sqrt\beta}{2}M\ell,
\end{align}
consequently
\begin{align}
    \|L_h\|\le\Lambda_h:=\alpha_D+\alpha_G.
\end{align}
Our next goal is to construct a unitary block-encoding for our jump operator \(L_h\) so that we can implement the Lindblad simulation algorithm from Lemma~\ref{lem:liwang}.
However, by methods introduced in QSVT paper, all matrices must be Hermitian, therefore, our construction strategy is first constructing a block-encoding for each part and then apply linear combination. 
\begin{lemma}[Block encoding of the centered-difference jump]
\label{lem:cd-block-encoding}
    Write
    \begin{align}
        L_h=A_h+B_h,
\qquad
A_h=\frac{D_h}{\sqrt\beta},
\qquad
B_h=\frac{\sqrt{\beta}}{2} G_h,
    \end{align}
and
\begin{align}
    \Lambda_h=\frac1{\sqrt\beta h}+\frac{\sqrt{\beta}}{2} M\ell,
\qquad \|G_h\|\le M\ell.
\end{align}
Assume access to gradient phase operator \(P_{j, h}\)
for every \(0<\delta_{\mathrm{BE}}<1\), there is a unitary \(U_{L,h}\) satisfying
\begin{align}
    \left\|
L_h-\Gamma_h(\langle0^a|\otimes I)
U_{L,h}(|0^a\rangle\otimes I)
\right\|
\le\delta_{\mathrm{BE}}\Lambda_h,
\end{align}
where
\begin{align}
    \Gamma_h=O(\Lambda_h),
\qquad a=O(1),
\end{align}
using
\begin{align}
    O\!\left(\log\frac{2}{\delta_{\mathrm{BE}}}\right)
\end{align}
controlled gradient-phase queries per application.
\end{lemma}

\begin{proof}
    Let \(S\) be the periodic shift defined by
    \begin{align}
        (S\psi)_k=\psi_{k+1}.
    \end{align}
Then
\begin{align}
    D_h=\frac{S-S^\dagger}{2h},
\qquad
D_h^\dagger=-D_h,
\end{align}
and
\begin{align}
    A_h=\alpha_D\frac{S-S^\dagger}{2},
\qquad
\alpha_D=\frac1{\sqrt\beta h}.
\end{align}
Let 
\begin{align}
    U_D=
(\mathsf H\otimes I)
\left(
|0\rangle\langle0|\otimes S
-
|1\rangle\langle1|\otimes S^\dagger
\right)
(\mathsf H\otimes I),
\end{align}
then 
\begin{align}
(\langle0|\otimes I)U_D(|0\rangle\otimes I)
=\frac{A_h}{\alpha_D}.
\end{align}
Then by using \cite[Corollary~71]{gilyen2019qsvt} 
For our gradient operator, substitute
\begin{align}
    X=\frac{B_h}{2\Lambda_h},
\qquad
U=P_h\!\left(-\frac{\sqrt{\beta}}{4\Lambda_h}\right),
\qquad
\epsilon=\frac{\delta_{\mathrm{BE}}}{2}.
\end{align}
Using the normalization stated in
\cite[Corollary~71]{gilyen2019qsvt}, define
\begin{align}
    \gamma_G:=\frac{4\Lambda_h}{\pi}.
\end{align}
The resulting unitary \(U_G\) encodes an operator
\(\widehat B_h\) satisfying
\begin{align}
    (\langle0^{a_G}|\otimes I)U_G
    (|0^{a_G}\rangle\otimes I)
    =\frac{\widehat B_h}{\gamma_G},
\end{align}
with
\begin{align}
    \|\widehat B_h-B_h\|
    \leq 2\Lambda_h\epsilon
    =\delta_{\mathrm{BE}}\Lambda_h.
\end{align}

Then we apply \cite[Lemma~52]{gilyen2019qsvt}
combine the two encodings with
\begin{align}
    \Gamma_h=\alpha_D+\gamma_G,
\qquad
\widehat L_h=A_h+\widehat B_h,
\end{align}
by preparing selection ancilla as
\begin{align}
    \sqrt{\frac{\alpha_D}{\Gamma_h}}\,|0\rangle
+
\sqrt{\frac{\gamma_G}{\Gamma_h}}\,|1\rangle.
\end{align}
This produces the block
\begin{align}
    (\langle0^a|\otimes I)U_{L,h}(|0^a\rangle\otimes I)
=\frac{\widehat L_h}{\Gamma_h}.
\end{align}
Therefore, 
\begin{align}
\|\widehat L_h-L_h\|
=\|\widehat B_h-B_h\|
\le\delta_{\mathrm{BE}}\Lambda_h,
\qquad
\Gamma_h=\alpha_D+\gamma_G \leq \left(1 + \frac{4}{\pi}\right)\Lambda_h=O(\Lambda_h).
\end{align}
\(U_D\) uses no gradient-phase queries, and the combination uses only a constant number of controlled constituent operations. Therefore the total cost remains
\begin{align}
    O\!\left(
        \log\frac{2}{\delta_{\mathrm{BE}}}
    \right).
\end{align}

\end{proof}
To make the final block-encoding error at most \(\epsilon\), one can set
\(\delta_{\mathrm{BE}}=\epsilon/\Lambda_h\); the query cost is then
\(O\!\left(\log \frac{\Lambda_h}{\epsilon}\right)\).
Now we are ready to apply this to Lemma~\ref{lem:liwang}.
\begin{theorem}[Finite-grid simulation of the centered-difference dynamics]
\label{thm:cd-simulation}

    There exists an algorithm approximates the original target
    \begin{align}
        \mathcal E_{T,h}=e^{T\mathcal D_{L_h}}
    \end{align}
with
\begin{align}
    \frac12\left\|
\widetilde{\mathcal E}_{T,h}-\mathcal E_{T,h}
\right\|_\diamond
\le\eta_{\mathrm{impl}},
\end{align}
using
\begin{align}
    O\!\left(
   \left(1+T\Lambda_h^2 + \log \frac{1}{\eta_{\mathrm{impl}}}\right)
   \log\frac{2+T\Lambda_h^2}{\eta_{\mathrm{impl}}}
   \right).
\end{align}
controlled gradient-phase queries.
\end{theorem}
\begin{proof}
    Define
    \begin{align}
        \widehat{\mathcal L}_h=\mathcal D_{\widehat L_h}.
    \end{align}
For one jump and \(H=0\), their block-encoding normalization is
\begin{align}
    \|\widehat{\mathcal L}_h\|_{\mathrm{be}}
=\Gamma_h^2.
\end{align}
Thus their scaled evolution time is
\begin{align}
    \tau_h=T\Gamma_h^2.
\end{align}
Apply Lemma~\ref{lem:liwang} with the exact block encoding of \(\widehat L_h\). For a chosen simulation tolerance \(\eta_{\mathrm{sim}}\), obtain a channel satisfying
\begin{align}
    \frac12
\left\|
\widetilde{\mathcal E}_{T,h}
-e^{T\widehat{\mathcal L}_h}
\right\|_\diamond
\le\eta_{\mathrm{sim}},
\end{align}
with the upper bound
\begin{align}
    Q_{\mathrm{block}}
=
O\!\left(
1+\tau_h+
\log\frac{1}{\eta_{\mathrm{sim}}}
\right).
\end{align}
Let
\begin{align}
    E_h=\widehat L_h-L_h,
\qquad
F_h=\widehat L_h^\dagger\widehat L_h-L_h^\dagger L_h.
\end{align}
The norm of \(\widehat L_h\) satisfies
\begin{align}
    \|\widehat L_h\|
    \le
    (1+\delta_{\mathrm{BE}})\Lambda_h.
\end{align}
Expanding the dissipators gives, for any matrix \(X\),
\begin{align}
    (\mathcal D_{\widehat L_h}-\mathcal D_{L_h})(X)
={}&
E_hX\widehat L_h^\dagger
+L_hXE_h^\dagger\\
&-\frac12(F_hX+XF_h).
\end{align}
To bound the last two terms, observe that
\begin{align}
    F_h=E_h^\dagger\widehat L_h+L_h^\dagger E_h,
\end{align}
so
\begin{align}
    \|F_h\|
\le
(\|\widehat L_h\|+\|L_h\|)\|E_h\|.
\end{align}
Using \(\|AXB\|_1\le\|A\|\|X\|_1\|B\|\), including when an identity acts on a reference register, yields
\begin{align}
    \|\mathcal D_{\widehat L_h}-\mathcal D_{L_h}\|_\diamond
\le
2(\|\widehat L_h\|+\|L_h\|)\|E_h\|.
\end{align}
Next, turn this generator difference into an evolution difference. Write
\begin{align}
    \mathcal L_h=\mathcal D_{L_h}.
\end{align}
Duhamel’s formula gives
\begin{align}
    e^{T\widehat{\mathcal L}_h}-e^{T\mathcal L_h}
=
\int_0^T
e^{(T-s)\widehat{\mathcal L}_h}
(\widehat{\mathcal L}_h-\mathcal L_h)
e^{s\mathcal L_h}\,ds.
\end{align}
Both evolution maps inside the integral are quantum channels, whose diamond norms equal one. Therefore
\begin{align}
    \frac12
\|e^{T\widehat{\mathcal L}_h}-e^{T\mathcal L_h}\|_\diamond
&\le
\frac T2\|\widehat{\mathcal L}_h-\mathcal L_h\|_\diamond\\
&\le
T(\|\widehat L_h\|+\|L_h\|)\|E_h\|\\
&\le
(2+\delta_{\mathrm{BE}})
T\Lambda_h^2\delta_{\mathrm{BE}}.
\end{align}
Combining this with the simulator error gives
\begin{align}
    \frac 1 2 \|\widetilde{\mathcal E}_{T,h}-e^{T\mathcal L_h}\|_\diamond
\le
\eta_{\mathrm{sim}}
+(2+\delta_{\mathrm{BE}})
T\Lambda_h^2\delta_{\mathrm{BE}}.
\end{align}
Now, for \(0<\eta_{\mathrm{impl}}<1\), choose
\begin{align}
    \eta_{\mathrm{sim}}=\frac{\eta_{\mathrm{impl}}}{2},
\qquad
\delta_{\mathrm{BE}}=
\frac{\eta_{\mathrm{impl}}}{6(1+T\Lambda_h^2)}.
\end{align}
Because \(\delta_{\mathrm{BE}}<1\),
\begin{align}
    (2+\delta_{\mathrm{BE}})
    T\Lambda_h^2\delta_{\mathrm{BE}}
\le
3T\Lambda_h^2\delta_{\mathrm{BE}}
=
\frac{\eta_{\mathrm{impl}}}{2}
\frac{T\Lambda_h^2}{1+T\Lambda_h^2}
\le\frac{\eta_{\mathrm{impl}}}{2}.
\end{align}
Hence the total error is at most \(\eta_{\mathrm{impl}}\).
Since implementing each block-encoding requires
\(O(\log(1/\delta_{\mathrm{BE}}))\) queries,
we multiply the number of block queries by their implementation cost:
\begin{align}
    Q_{\mathrm{phase}}
   =
   O\!\left(
   \left(1+\tau_h+
   \log\frac{1}{\eta_{\mathrm{sim}}}\right)
   \log\frac{2}{\delta_{\mathrm{BE}}}
   \right).
\end{align}
   Now substitute the parameters:
   \begin{align}
       \tau_h=O(T\Lambda_h^2),
   \qquad
   \eta_{\mathrm{sim}}=\frac{\eta_{\mathrm{impl}}}{2},
   \qquad
   \log\frac{2}{\delta_{\mathrm{BE}}}
   =
   \log\frac{12(1+T\Lambda_h^2)}{\eta_{\mathrm{impl}}}.
   \end{align}
   Substituting these parameters gives
   \begin{align}
       Q_{\mathrm{phase}}
   =
   O\!\left(
   \left(1+T\Lambda_h^2 + \log \frac{1}{\eta_{\mathrm{impl}}}\right)
   \log\frac{2+T\Lambda_h^2}{\eta_{\mathrm{impl}}}
   \right).
   \end{align}

\end{proof}

\subsection{Implementation from stochastic evaluations}
\label{app:cd-noisy}
We now replace the gradient phases by phases estimated from stochastic evaluations. The noisy oracle, as defined in~\cite{ozgul2026stochastic}, is
\begin{align}
    O_{\mathrm{eval}}|x\rangle|\xi\rangle|0\rangle = |x\rangle|\xi\rangle|V(x;\xi)\rangle.
\end{align}

Here \(x\) is a position, \(\xi\) is a random seed, and \(V(x;\xi)\) is the stochastic function value associated with that seed. We also assume reversible access, inverse and controlled calls, efficient preparation of
\begin{align}
    \sum_\xi\sqrt{p_\xi}\,|\xi\rangle.
\end{align}
Here $p_{\xi}$ is a probability distribution of our random seed $\xi$. And we assume
\begin{align}
    \mathbb E_\xi V(x;\xi)=V(x), \qquad \mathbb E_\xi\nabla V(x;\xi)=\nabla V(x), \qquad \mathbb E_\xi \left\| \nabla V(x;\xi)-\nabla V(x) \right\|^2 \leq \sigma^2,
\end{align}
and
\begin{align}
    \|\nabla V(x)-\nabla V(y)\| \leq M\|x-y\|.
\end{align}
Then we have the following Lemma to describe the error when we approximate the gradient operator with noisy oracle.
\begin{lemma}[Same-seed finite differences]
\label{lem:cd-noisy-fd}
    Define
\begin{align}
    X_{j,r}(x;\xi) = \frac{V(x+re_j;\xi)-V(x;\xi)}{r},
\end{align}
both function evaluations in \(X_{j,r}\) use the same seed \(\xi\), and let
\begin{align}
    g_{j,r}(x)=\mathbb E_\xi X_{j,r}(x;\xi).
\end{align}
Then:
\begin{align}
    \operatorname{Var}X_{j,r}(x;\xi)\leq\sigma^2,
\end{align}
and
\begin{align}
    |g_{j,r}(x)-\partial_jV(x)| \leq \frac{Mr}{2}.
\end{align}
Here \(r\leq h/2\), where \(h\) is the grid spacing.
\end{lemma}
\begin{proof}
    By the fundamental theorem of calculus,
\begin{align}
    V(x+re_j;\xi)-V(x;\xi) = r\int_0^1 \partial_jV(x+ure_j;\xi)\,du.
\end{align}

Therefore,

\begin{align}
    X_{j,r}(x;\xi) = \int_0^1 \partial_jV(x+ure_j;\xi)\,du.
\end{align}

Introduce the gradient noise

\begin{align}
    Z_j(y;\xi) = \partial_jV(y;\xi)-\partial_jV(y).
\end{align}

Then recall

\begin{align}
    g_{j,r}(x) = \mathbb E_\xi X_{j,r}(x;\xi).
\end{align}

Taking expectation of the previous equation gives

\begin{align}
    g_{j,r}(x) = \int_0^1 \mathbb E_\xi[ \partial_jV(x+ure_j;\xi) ]\,du.
\end{align}

By assumption,

\begin{align}
    \mathbb E_\xi[\nabla V(y;\xi)] = \nabla V(y),
\end{align}

so coordinate by coordinate,

\begin{align}
   \mathbb E_\xi[ \partial_j V(y;\xi) ] = \partial_j V(y).
\end{align}

Therefore,
\begin{align}
    g_{j,r}(x) = \int_0^1 \partial_j V(x+ure_j)\,du.
\end{align}
And
\begin{align}
     X_{j,r}-g_{j,r} = \int_0^1 Z_j(x+ure_j;\xi)\,du.
\end{align}

By definition,

\begin{align}
   \operatorname{Var}(X_{j,r}) = \mathbb E_\xi \left[ |X_{j,r}-\mathbb E_\xi X_{j,r}|^2 \right].
\end{align}

But

\begin{align}
    g_{j,r}=\mathbb E_\xi X_{j,r}.
\end{align}

Therefore

\begin{align}
    \operatorname{Var}(X_{j,r}) = \mathbb E_\xi |X_{j,r}-g_{j,r}|^2.
\end{align}

Substitute the identity we just proved:

\begin{align}
    \operatorname{Var}(X_{j,r}) = \mathbb E_\xi \left| \int_0^1 Z_j(x+ure_j;\xi)\,du \right|^2.
\end{align}
By Jensen's inequality one has
\begin{align}
    \left| \int_0^1Z_j(x+ure_j;\xi)\,du \right|^2 \leq \int_0^1 |Z_j(x+ure_j;\xi)|^2\,du.
\end{align}

Now take expectation over \(\xi\):
\begin{align}
    \mathbb E_\xi \left| \int_0^1Z_j(x+ure_j;\xi)\,du \right|^2 \leq \mathbb E_\xi \int_0^1 |Z_j(x+ure_j;\xi)|^2du.
\end{align}

Then interchange expectation and integration:

\begin{align}
    \mathbb E_\xi \left| \int_0^1Z_j(x+ure_j;\xi)\,du \right|^2 \leq \int_0^1 \mathbb E_\xi |Z_j(x+ure_j;\xi)|^2\,du.
\end{align}

Recall

\begin{align}
    Z_j(y;\xi) = \partial_jV(y;\xi)-\partial_jV(y).
\end{align}

The full stochastic-gradient noise vector is

\begin{align}
     Z(y;\xi) = \nabla V(y;\xi)-\nabla V(y).
\end{align}

Its \(j\)-th component is \(Z_j\).
Therefore,

\begin{align}
    \begin{aligned} \mathbb E_\xi |Z_j(y;\xi)|^2 &\leq \mathbb E_\xi \|Z(y;\xi)\|^2\\ &= \mathbb E_\xi \|\nabla V(y;\xi)-\nabla V(y)\|^2.  \\
    &\leq \sigma^2\end{aligned}
\end{align}

In summary,
\begin{align}
    \operatorname{Var}X_{j,r} &= \mathbb E_\xi \left| \int_0^1 Z_j(x+ure_j;\xi)\,du \right|^2\\ &\leq \int_0^1 \mathbb E_\xi |Z_j(x+ure_j;\xi)|^2\,du\\ &\leq \int_0^1 \sigma^2\,du\\ &=\sigma^2.
\end{align}

This completes the first half.
Next, let us start from the definition
\begin{align}
    g_{j,r}(x) = \mathbb E_\xi X_{j,r}(x;\xi),
\end{align}
with
\begin{align}
    X_{j,r}(x;\xi) = \frac{V(x+re_j;\xi)-V(x;\xi)}{r}.
\end{align}
We already showed
\begin{align}
    X_{j,r}(x;\xi) = \int_0^1 \partial_j V(x+ure_j;\xi)\,du.
\end{align}
Take expectation over \(\xi\):
\begin{align}
    g_{j,r}(x) &= \mathbb E_\xi X_{j,r}(x;\xi) \\
    &= \mathbb E_\xi \left[ \int_0^1 \partial_j V(x+ure_j;\xi)\,du \right].
\end{align}
The assumption is that the stochastic gradient is unbiased:
\begin{align}
    \mathbb E_\xi[\nabla V(y;\xi)] = \nabla V(y).
\end{align}
Therefore,
\begin{align}
    g_{j,r}(x) = \int_0^1 \partial_j V(x+ure_j)\,du.
\end{align}
Now compare that average with the derivative at the starting point:
\begin{align}
    g_{j,r}(x)-\partial_jV(x).
\end{align}
Because
\begin{align}
    \partial_jV(x) = \int_0^1 \partial_jV(x)\,du
\end{align}
 we can write
\begin{align}
    g_{j,r}(x)-\partial_jV(x) = \int_0^1 \left[ \partial_j V(x+ure_j) - \partial_j V(x) \right]du.
\end{align}
Then take absolute values:
\begin{align}
    \left| \int_0^1 \left[ \partial_j V(x+ure_j)-\partial_j V(x) \right]du \right|.
\end{align}
Using the triangle inequality for integrals,
\begin{align}
    \left|\int_0^1 q(u)\,du\right| \leq \int_0^1 |q(u)|\,du,
\end{align}
we obtain
\begin{align}
    |g_{j,r}(x)-\partial_jV(x)| \leq \int_0^1 |\partial_jV(x+ure_j)-\partial_jV(x)| \,du.
\end{align}
Now use the smoothness assumption
\begin{align}
    \|\nabla V(y)-\nabla V(x)\| \leq M\|y-x\|.
\end{align}
Take
\begin{align}
    y=x+ure_j.
\end{align}
Then
\begin{align}
    \|y-x\| = \|ure_j\| = ur,
\end{align}
therefore,
\begin{align}
    \|\nabla V(x+ure_j)-\nabla V(x)\| \leq M\|x+ure_j-x\| \leq Mur.
\end{align}
Also, the difference of one coordinate is no larger than the full vector norm:
\begin{align}
    |\partial_jV(y)-\partial_jV(x)| \leq \|\nabla V(y)-\nabla V(x)\|.
\end{align}
Therefore,
\begin{align}
    |\partial_jV(x+ure_j)-\partial_jV(x)|\leq  \|\nabla V(x+ure_j)-\nabla V(x)\| \leq Mur,
\end{align}
and
\begin{align}
|g_{j,r}(x)-\partial_jV(x)|
\le
\int_0^1 Mur\,du
=
\frac{Mr}{2}.
\end{align}
This completes the proof of the second half.
\end{proof}
Now take \(d=1\) and write \(g_r=g_{1,r}\). For the midpoint grid, choosing \(0<r\le h/2\) keeps these forward evaluations inside the interval.
Define
\begin{align}
    P_{h,r}(s)
=
\operatorname{diag}_{x\in\mathcal G_h}e^{-isg_r(x)}.
\end{align}
The finite-difference lemma immediately gives
\begin{align}
    \|P_{h,r}(s)-P_h(s)\|\le\frac{|s|Mr}{2}.
\end{align}
The remaining task is to implement \(P_{h,r}(s)\) coherently with error \(\delta\).

By \cite[Proposition~3.5]{ozgul2026stochastic}, substitute \(X\) with \(X_{j,r}\), with the properties we proved in previous lemma, one can implement $e^{is \mathbb{E}_{\xi}X_{j, r}(x;\xi)}$ with query complexity
\begin{align}
    Q_{\mathrm{eval}} = \widetilde O\!\left( 1+|s|\sigma\log\frac1\delta \right).
\end{align}
We also have
\begin{align}
    \mathbb E_\xi X_{j,r}(x;\xi) = g_{j,r}(x).
\end{align}
So we are able to implement
\begin{align}
    e^{-is g_{j, r}(x)}.
\end{align}
And we also define
\begin{align}
    G_j = \operatorname{diag}_x \bigl(\partial_j V(x)\bigr).
\end{align}
And we already know
\begin{align}
    \|G_{j,r}-G_j\| \leq \frac{Mr}{2},
\end{align}
by our previous bound. Therefore,
\begin{align}
    \|e^{isG_{j,r}}-e^{isG_j}\| \leq |s|\frac{Mr}{2}
\end{align}
The construction of~\cite[Proposition~3.5]{ozgul2026stochastic} gives an implemented unitary \(\widetilde U_{j,r}(s)\) such that
\begin{align}
     \|\widetilde U_{j,r}(s)-e^{isG_{j,r}}\| \le \delta.
\end{align}

Then by the triangle inequality,
\begin{align}
    \|\widetilde U_{j,r}(s)-e^{isG_j}\| &\le \|\widetilde U_{j,r}(s)-e^{isG_{j,r}}\| + \|e^{isG_{j,r}}-e^{isG_j}\|\\ &\le \delta+\frac{|s|Mr}{2}.
\end{align}

Combining these constructions gives the total query complexity with stochastic evaluations.
\begin{theorem}[Stochastic evaluations]
\label{thm:cd-noisy}
    Let \(\widetilde{\mathcal E}^{\,\mathrm{noisy}}_{T,h}\) is the noisy channel we are implementing, and \(\mathcal E_{T,h}\) is the target channel. To make the final implementation error to be within \(\eta_{\mathrm{impl}}\), that is
    \begin{align}
        \frac12
\left\|
\widetilde{\mathcal E}^{\,\mathrm{noisy}}_{T,h}
-
\mathcal E_{T,h}
\right\|_\diamond
\le
{\eta_{\mathrm{impl}}},
    \end{align}
    there exists an algorithm that takes
    \begin{align}
           Q_{\mathrm{noisy}}
=
\widetilde O\!\left(
(1+T\Lambda_h^2)
\left(
1+\frac{\sqrt\beta\,\sigma}{\Lambda_h}
\right)
\right)
    \end{align}
    queries to the stochastic evaluation oracle to implement such a channel.
\end{theorem}
\begin{proof}
By Theorem~\ref{thm:cd-simulation}, to make the total implementation error to be within \(\eta_{\mathrm{impl}}/2\), the total query cost is
\begin{align}
q=
O\!\left(
\left(1+T\Lambda_h^2 + \log \frac{1}{\eta_{\mathrm{impl}}}\right)
\log\frac{2+T\Lambda_h^2}{\eta_{\mathrm{impl}}}
\right).
\end{align}
Now to construct the block-encoding required by Lindblad algorithm in Lemma~\ref{lem:liwang}, one needs \cite{gilyen2019qsvt}
\begin{align}
    U=P_h\!\left(-\frac{\sqrt{\beta}}{4\Lambda_h}\right)
\end{align}
to construct the final target block-encodings. Now let \(s_0 = -\frac{\sqrt{\beta}}{4\Lambda_h}\), by our noisy oracle construction discussed in previous subsection, the total replacement error for \(P_h\!\left(-\frac{\sqrt{\beta}}{4\Lambda_h}\right)\) can be bounded by
\begin{align}
\epsilon_P
\le
\delta+\frac{|s_0|Mr}{2}.
\end{align}
For each query brings error \(\epsilon_P\) and there are \(q\) queries in total, combining with \(\eta_{\mathrm{impl}}/2\) implementation error, the worst case error accumulation is then
\begin{align}
\frac12
\left\|
\widetilde{\mathcal E}^{\,\mathrm{noisy}}_{T,h}
-
\mathcal E_{T,h}
\right\|_\diamond
\le
\frac{\eta_{\mathrm{impl}}}{2}
+
q\left(\delta+\frac{|s_0|Mr}{2}\right).
\end{align}
For \(M>0\), choose
\begin{align}
    \delta=\frac{\eta_{\mathrm{impl}}}{4q},
\qquad
0<r\le
\min\!\left\{
\frac h2,\,
\frac{\eta_{\mathrm{impl}}}{2q|s_0|M}
\right\}.
\end{align}
Then
\begin{align}
    q\delta\le\frac{\eta_{\mathrm{impl}}}{4},
\qquad
q\frac{|s_0|Mr}{2}\le\frac{\eta_{\mathrm{impl}}}{4},
\end{align}
so the total error is within \(\eta_{\mathrm{impl}}\), that is
\begin{align}
\frac12
\left\|
\widetilde{\mathcal E}^{\,\mathrm{noisy}}_{T,h}
-
\mathcal E_{T,h}
\right\|_\diamond
\le
{\eta_{\mathrm{impl}}}
\end{align}
With the phase construction above,
\begin{align}
    Q_{\mathrm{noisy}}
=
\widetilde O\!\left(
q\left(
1+|s_0|\sigma
\log\frac{4q}{\eta_{\mathrm{impl}}}
\right)
\right).
\end{align}
Substituting \(q\) and \(s_0\), the compact bound is
\begin{align}
    Q_{\mathrm{noisy}}
=
\widetilde O\!\left(
(1+T\Lambda_h^2)
\left(
1+\frac{\sqrt\beta\,\sigma}{\Lambda_h}
\right)
\right).
\end{align}
This completes the proof.
\end{proof}

\end{document}